\documentclass[sn-nature]{sn-jnl}

\usepackage{graphicx}%
\usepackage{multirow}%
\usepackage{hhline}
\usepackage{booktabs}
\usepackage{amsmath,amssymb,amsfonts}%
\usepackage{amsthm}%
\usepackage{mathrsfs}%
\usepackage[title]{appendix}%
\usepackage{xcolor}%
\usepackage{textcomp}%
\usepackage{manyfoot}%
\usepackage{booktabs}%
\usepackage{algorithm}%
\usepackage{algorithmicx}%
\usepackage{algpseudocode}%
\usepackage{listings}%
\usepackage{comment}%
\usepackage{chemformula}%
\usepackage{multirow}
\usepackage{mhchem}
\usepackage{makecell}
\usepackage[normalem]{ulem}
\usepackage{hyperref}
\usepackage{placeins}
\usepackage{tabulary}

\theoremstyle{thmstyleone}%
\theoremstyle{thmstyletwo}%
\newtheorem{dfn}{Definition}[section]

\newtheorem{pro}[dfn]{Problem}

\counterwithin{dfn}{section}
\counterwithin{algorithm}{section}
\renewcommand{\arraystretch}{1.2}
\newcommand{\R}{\mathbb R}

\newcommand{\al}{\alpha}
\newcommand{\be}{\beta}
\newcommand{\ga}{\gamma}

\newcommand{\de}{\delta}

\newcommand{\la}{\lambda}

\newcommand{\ov}{\theta}
\newcommand{\si}{\sigma}
\newcommand{\ti}{\tilde}
\newcommand{\ep}{\varepsilon}

\newcommand{\ang}{\textup{\AA}}

\newcommand{\TM}{\mathrm{TM}}

\newcommand{\vdw}{\rho_{\mathrm{vdW}}}

\newcommand{\MBZ}{\mathrm{MBZ}}

\newcommand{\MSZ}{\mathrm{MSZ}}

\newcommand{\RMSD}{\mathrm{RMSD}}

\newcommand{\BRI}{\mathrm{BRI}}

\newcommand{\vl}{\, |\,}

\newcolumntype{R}[1]{>{\raggedleft\let\newline\\\arraybackslash\hspace{0pt}}m{#1}}
\newcolumntype{L}[1]{>{\raggedright\let\newline\\\arraybackslash\hspace{0pt}}m{#1}}
\newcolumntype{C}[1]{>{\centering\let\newline\\\arraybackslash\hspace{0pt}}m{#1}}

\date{22 December 2026}

\title[]{Are protein structures predicted by AlphaFold2 physically realistic or artificial?} 

\author[1,2]{\fnm{Ziqiu} \sur{Jiang}}

\author[2]{\fnm{Olga D} \sur{Anosova}}

\author[1,2]{\fnm{Vitaliy A} \sur{Kurlin}}\email{vitaliy.kurlin@liverpool.ac.uk}

\affil[1]{\orgdiv{Materials Innovation Factory}, \orgname{University of Liverpool}, \orgaddress{\street{51 Oxford Street}, \city{Liverpool}, \postcode{ L69 7ZD}, \state{Merseyside}, \country{UK}}}

\affil[2]{\orgdiv{School of Computer Science and Informatics}, \orgname{University of Liverpool}, \orgaddress{\street{Ashton Street}, \city{Liverpool}, \postcode{L69 3DR}, \state{Merseyside}, \country{UK}}}

\abstract{
The Protein Data Bank (PDB) is the world's largest archive of protein structures derived from experimental data and provides important validation reports for new deposits.
The validation of the latest version of AlphaFold2 
with the same highly permissive thresholds as in commonly used MolProbity software detected deviations in bond lengths and angles from expected values, and serious atomic clashes with van der Waals overlaps of at least 0.4 Angstroms in almost all predictions. 
\medskip

These reality checks bring structural biology back to science and motivate new experimental methods for determining physically realistic structures. 
We state new open problems with verifiable conditions for protein folding prediction and invite big companies to make meaningful contributions to sustainable research.
\medskip

The latest version is maintained at \href{http://kurlin.org/AlphaFold2-predictions.pdf}{http://kurlin.org/AlphaFold2-predictions.pdf}.
}

\keywords{AlphaFold, protein tertiary structure, protein folding prediction, geometric validation, bond geometry, outlier, atomic clash, van der Waals radius, rigid structure }

\begin{document}

\maketitle

\hfill
\parbox{75mm}{
\emph{``Even proteins cannot defy the laws of physics!!''} \\ Dame Janet M Thornton FRS, director emeritus \\
at the European Bioinformatics Institute, UK.} 
   
\section{Introduction to challenges of structural biology}
\label{sec:intro}

\emph{Proteins} are large biomolecules regulating most biological functions. 
A protein \emph{monomer} is a long chain of amino acid residues, which can have 20+ common types.
A \emph{multimer} consists of several chains. 
The \emph{primary structure} of a protein chain is the sequence of amino acid labels, written as a string over an alphabet of 20 letters. 
\medskip

When two full amino acid molecules join to form a dipeptide of two amino acid residues, they lose one atom H and two atoms \ce{HO}, which form a water molecule \ce{H2O}, explaining why proteins naturally live in aqueous solutions. 
Table~\ref{tab:amino_acid_compositions} lists chemical compositions of amino acid residues after they have donated extra atoms to water.

\begin{table}[h!]
\setlength{\tabcolsep}{5.5pt}
\begin{tabular}{l|lllllll}
amino acid & residue labels & composition & hydrogen atoms 
\\ \hline
glycine &  Gly, G &  \ce{C2H3NO} & 3 of 7 \\ 
alanine & Ala, A & \ce{C3H5NO} & 5 of 10 \\
serine & Ser, S & \ce{C3H5NO2} & 5 of 11 \\
cysteine & Cys, C & \ce{C3H5NOS} & 5 of 11 \\
aspartic acid & Asp, D & \ce{C4H5NO3} & 5 of 13 \\
glutamine & Gln, Q & \ce{C4H6N2O2} & 6 of 14 \\
threonine & Thr, T & \ce{C4H7NO2} & 7 of 14 \\
proline & Pro, P & \ce{C5H8NO} & 8 of 15 \\
glutamic acid & Glu, E & \ce{C5H7NO3} & 7 of 16 \\
valine & Val, V & \ce{C5H9NO} & 9 of 16 \\
asparagine & Asn, N & \ce{C5H8N2O2} & 8 of 17 \\
methionine & Met, M & \ce{C5H9NOS} & 9 of 17 \\
histidine & His, H & \ce{C6H8N3O} & 8 of 18 \\
leucine & Leu, L & \ce{C6H11NO} & 11 of 19 \\
isoleucine & Ile, I &  \ce{C6H11NO} & 11 of 19 \\
phenylalanine & Phe, F & \ce{C6H10NO} & 10 of 21 \\
tyrosine & Tyr, Y & \ce{C9H10NO2} & 10 of 21 \\
lysine & Lys, L & \ce{C6H12N2O} & 12 of 21 \\
tryptophan & Trp, W & \ce{C11H10N2O} & 10 of 24 \\
arginine & Arg, R & \ce{C6H12N4O} & 12 of 23 \\
\end{tabular}
\caption{Chemical compositions of 20 standard amino acid residues, given by 3-letter and 1-letter labels, in real proteins. }
\label{tab:amino_acid_compositions}
\end{table}

The smallest amino acid residue (glycine) has one alpha-carbon CA (also denoted by $C_\al$), one nitrogen N bonded to hydrogen H, another carbonyl carbon C, with a double bond to oxygen O, and two more atoms H (bonded to CA), one of which is considered a 1-atom side chain.
Any larger amino acid residue has the same key atoms and a larger side chain replacing one H bonded to CA in glycine.
In total, 20 amino acids have 161 hydrogen atoms of 327. 
Hence, predictions without hydrogen miss about half of atoms (on average) that appear in real proteins.
In fact, ``AlphaFold Server is not capable of predicting the positions of water molecules or hydrogen atoms'' \cite{alphafold3}.

\subsection{Challenges of rigorous definitions in structural biology}
\label{sub:structure}

The first, but the most important, challenge is to define key objects rigorously.
\medskip

The IUPAC (International Union of Pure and Applied Chemistry) introduces a \emph{tertiary structure} as ``the spatial organization (including conformation) of an entire protein or other macromolecule consisting of a single chain'' \cite[p.~2220]{moss1996basic}.
This ``spatial organization'' refers to a list of atoms and their coordinates in $\R^3$, as in a PDB (Protein Data Bank) file or mmCIF (Macromolecular Crystallographic Information File).
\medskip

Atomic coordinates are written in an arbitrary orthogonal system, usually with 3 decimal places in Angstroms.
Here $1\ang=10^{-10}$ metre is still considered a high resolution in experimental determination of protein structure.
For example, the smallest interatomic distance from a hydrogen atom to a heavier neighbour is about $0.96\ang$.
\medskip

A list of all atoms with chemical labels and coordinates in $\R^3$ is called an \emph{arrangement} or \emph{configuration} (in chemistry and biology) and an \emph{embedding} (in mathematics).
We will distinguish between this arrangement, as represented in PDB/mmCIF, and a higher-level concept of a structure.
Under fixed ambient conditions, any rigid motion preserves some ``intrinsic'' structure of a protein, not an arrangement of atoms.
\medskip

Following the new definition of a \emph{periodic structure} of a solid crystalline material in \cite[Definition~6]{anosova2024importance}, the concept of a \emph{structure} in structural biology also deserves a higher-level meaning beyond a single arrangement (a photographic-style snapshot) of atoms in a protein, which can easily change under translations and rotations in $\R^3$.
\medskip

\begin{dfn}[a \emph{rigid structure} of a protein]
\label{dfn:rigid_structure}
Any configurations (protein tertiary structures) $P,Q\subset\R^3$ are called \emph{rigidly equivalent} (denoted by $P\cong Q$) if there is a global rigid motion of $\R^3$ that exactly superimposes all atoms of $P$ with all atoms of $Q$.
The \emph{rigid structure} of a protein configuration $P\subset\R^3$ is the equivalence class $[P]=\{Q\subset\R^3 \mid Q\cong P\}$ of all configurations $Q$ that are rigidly equivalent to $P$.
\end{dfn}
\medskip

The adjective  \emph{rigid} is justified by the fact that protein structures are determined in a rigid form through diffraction or cryo-EM from crystallised or frozen samples. 
Any rigid structure $[P]$ consists of infinitely many configurations.
They are all rigidly equivalent to $P$, as different 3-dimensional photographs of essentially the same object.
\medskip

We can relax the rigid equivalence to \emph{congruence} (also called \emph{isometry}) by allowing mirror reflections, alternatively defined as any distance-preserving transformation.
\medskip

Structural biologists often split proteins under more flexible deformations into larger classes, such as conformations and folds.
These concepts will be formalised in collaboration with experts studying fold-switching proteins \cite{chakravarty2022alphafold2}.
Any perturbation of atoms produces a new rigid structure, which at least slightly differs from the original, unless the perturbation accidentally is a global rigid motion.
Hence, for a fixed amino acid sequence $S$, the \emph{space of rigid structures} $R(S)$ of all protein chains is continuous.
\medskip

In the photograph analogy, $R(S)$ is the space of objects, each with an infinite photo album of different representations in PDB/mmCIF files. 
In the past, even experts struggled to recognise rigidly equivalent proteins in different files containing thousands of atoms.
This challenge was resolved in
\cite[Theorem~3.5]{anosova2025complete} by a complete invariant that quickly identifies any rigid structure of a protein \emph{backbone} (consisting of three main atoms $N,C_\al,C$ per residue) and can be extended to full chains and multimers.
\medskip

This Backbone Rigid Invariant (BRI) identified nearly 14 thousand pairs of rigidly equivalent backbones in the PDB within a few hours on a modest desktop computer.
More than 9 thousand pairs turned out to have identical $x,y,z$ coordinates of all backbone atoms.
Hundreds of these examples were manually checked 
in \cite{wlodawer2025duplicate}.
This work was first presented in January 2025 at David Baker's Institute for Protein Design. 
\medskip

In the most striking cases, the amino acid sequences differed despite identical backbone geometry.
For the first duplicates in \cite[Table~2]{anosova2025complete}, we sent initial enquiries to authors in December 2022 and discussed them with the PDB validation team in February 2023, which resulted in a few updates of the old deposits in January-March 2023, see \cite[appendix~A]{anosova2025complete}.
Wolfram Welte and Kay Diederichs confirmed the duplication of the entries 1a0t and 1oh2: ``I didn't submit that and don't know how the entry got into the PDB. Apparently, PDB entries can multiply on their own! ... So it seems to me that your geometric comparison method identified an error in the PDB.''

\subsection{Challenges of continuously quantifying protein similarities}
\label{sub:similarities}

Of course, proteins are very dynamic in the sense that the same physical molecule thermodynamically vibrates (even when crystallised) and can substantially change its rigid structure through folding in a living organism.
However, different rigid structures of the same dynamically changing protein can differ in functional properties, such as interactions with drug molecules, and hence are important to reliably identify.
\medskip

In 1894, Emil Fischer proposed the \emph{lock-and-key model} for a geometric complementarity of interacting molecules \cite{fischer1894einfluss} and received the 1902 Nobel Prize in Chemistry.
Relaxations of this rigid model, such as \emph{induced fit} \cite{csermely2010induced}, can still be studied in terms of rigid structures that may evolve into other shapes to fit another molecule better.
\medskip

Since all real data is noisy, it is very tempting to ignore any noise up to a certain threshold.
This artificial ignorance leads to the \emph{sorites paradox}, which has been known since ancient times: ``When does a heap of sand stop being a heap while grains of sand are removed one by one?'' \cite{oms2019introduction}.
If we allow all perturbations of atomic positions up to any small Euclidean distance $\ep>0$ without distinguishing the resulting configurations, sufficiently many perturbations can transform any configuration (for a fixed amino acid sequence) into any other, which makes all configurations indistinguishable.
\medskip

The resulting trivial classification follows from the \emph{transitivity axiom}: if a protein $P$ is equivalent to a protein $Q$, and $Q$ is equivalent to a protein $T$, then $P$ is equivalent to $T$, briefly written as follows: if $P\sim Q\sim T$, then $P\sim T$.
This axiom and two more ($P\sim P$ and if $P\sim Q$ then $Q\sim P$) justify any classification as a splitting into disjoint classes so that each \emph{equivalence class} consists of all objects equivalent to each other.
\medskip

A mathematical way to resolve the sorites paradox to avoid a trivial classification is not to ignore noise, but to measure even tiny differences by a continuous distance \emph{metric} $d$ that should also satisfy three axioms:
(1) $d(P,Q)=0$ if and only if $P\cong Q$;
(2) \emph{symmetry} $d(P,Q)=d(Q,P)$, and
(3) \emph{triangle inequality} $d(P,Q)+d(Q,T)\geq d(P,T)$ for any protein chains $P,Q,T\subset\R^3$.
In applied areas, the word \emph{metric} is often used as a descriptor of a single object, but mathematicians consistently use the original concept of a metric as a distance between two objects, satisfying three axioms.
The first axiom above implies that a metric $d$ is well-defined on rigid structures as equivalence classes $[P]=\{\text{all chains }T\cong P\}$.
In other words, we can justifiably use any representatives of rigid structures (classes $[P],[Q]$) to compute the distance $d([P],[Q])=d(P,Q)$.
\medskip

Geometric configurations of protein chains were traditionally compared by RMSD (Root Mean Square Deviation), which measures differences between corresponding atomic positions in optimally aligned chains \cite{hackett2026investigating}.
This optimal alignment is an example of rigid motion.
Hence, for a long time, structural biologists compared rigid structures (without defining them), not their configurations in arbitrary coordinate systems. 
\medskip

\begin{figure}
\includegraphics[height=36mm]{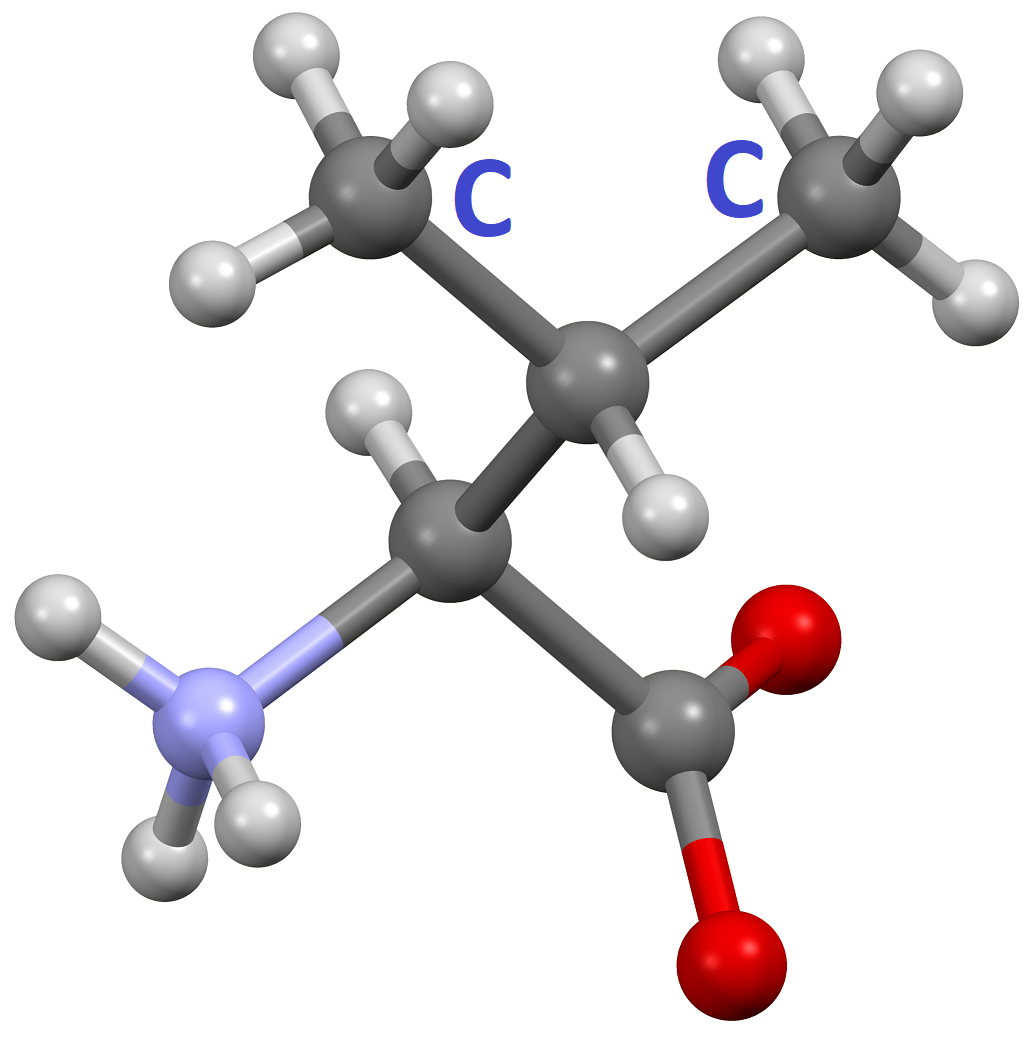}
\includegraphics[height=36mm]{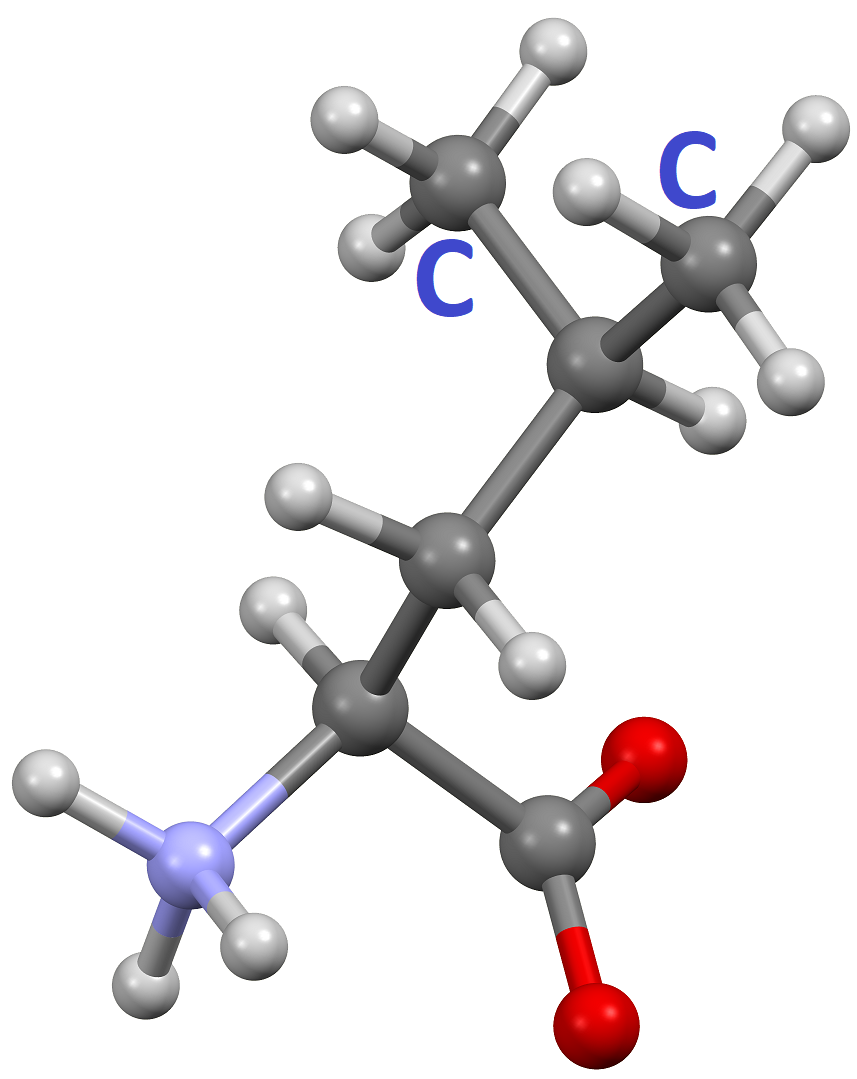}
\includegraphics[height=36mm]{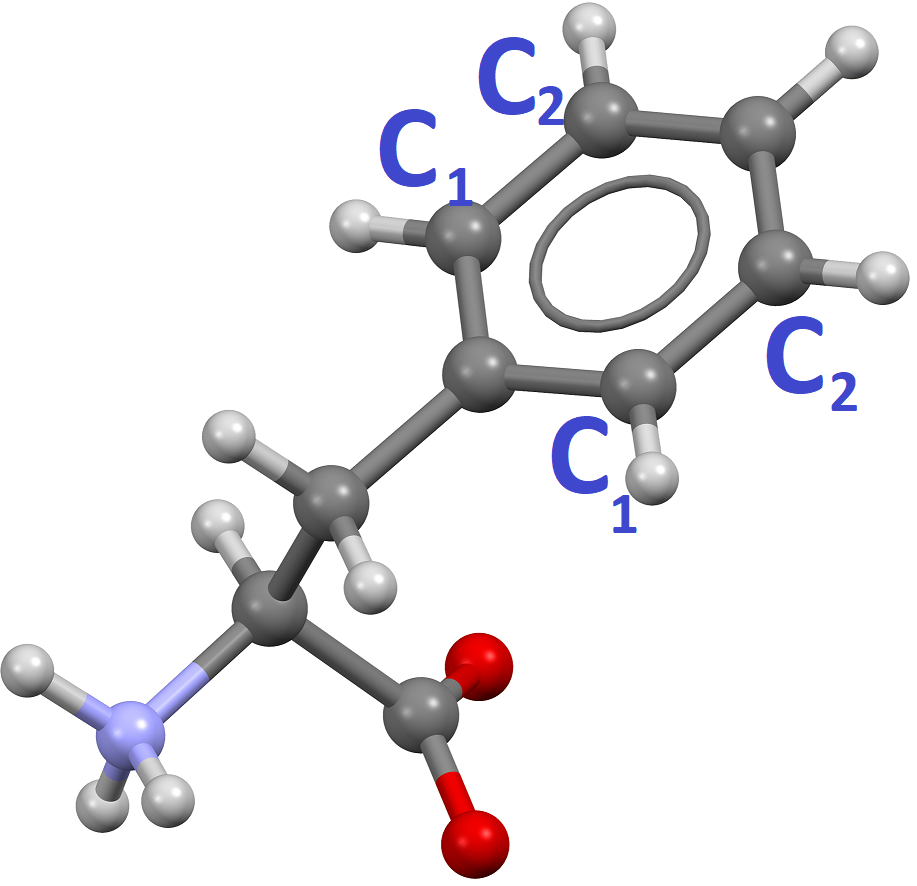}
\includegraphics[height=36mm]{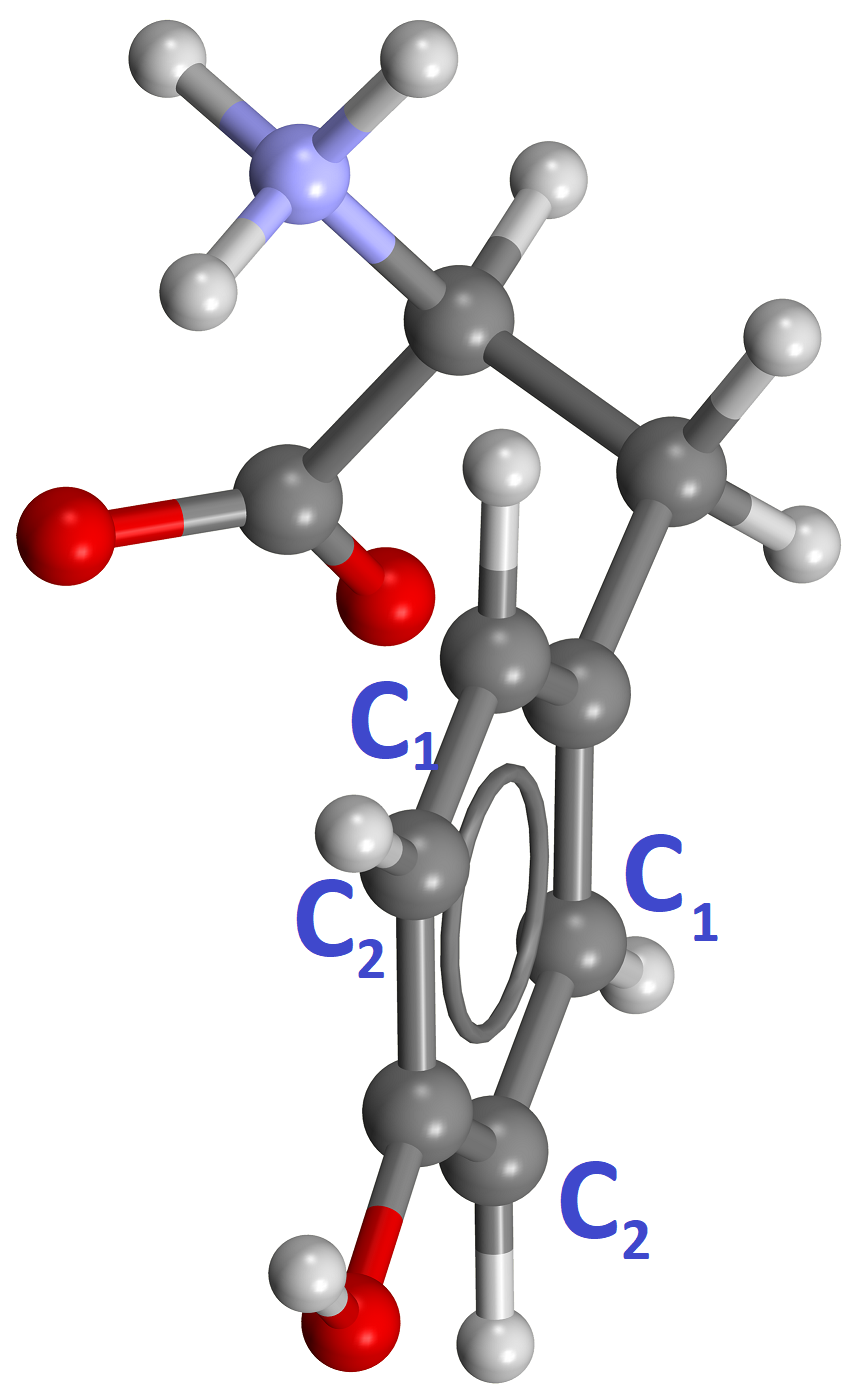}
\caption{
The marked carbons 
in amino acids Val, Leu, Phe, Tyr are swappable by a self-isomorphism of the amino acid graph, which requires extra alignments when comparing 3D chains with all atoms.}
\label{fig:4acids}
\end{figure}

The Kabsch algorithm \cite{kabsch1976solution} for optimally aligning two sequences of points in $\R^3$ requires a bijection between these sequences of points.
Luckily, all atoms in a protein backbone are ordered and hence can be uniquely labelled.
This labelling extends to almost all atoms in side chains, with minor exceptions in Fig.~\ref{fig:4acids}.
A canonical order of all atoms along a protein backbone greatly simplifies the problem of comparisons.
The case of small molecules with indistinguishable atoms is computationally much harder.
For instance, the molecule of benzene \ce{C6H6} has 6 carbon atoms and 6 hydrogen atoms, so the number of their potential permutations is $(6!)^2>500,000$.
This exponential challenge was resolved by complete invariants with polynomial-time metrics in \cite{kurlin2027complete}.
\medskip

The RMSD satisfies all metric axioms and has the same units as original point coordinates, e.g. physically meaningful Angstroms.
The RMSD metric evolved into similarities that are not metrics and take values in the range $(0,1]$ with $1$ (instead of distance 0) for identical rigid structures.
The widely used similarities are the \emph{template modelling} TM-score \cite{zhang2004scoring} and LDDT (\emph{Local Distance Difference Test}).
The original paper \cite[p.~2728]{mariani2013lddt} concluded that  ``One disadvantage of the lDDT score is that it does not fulfill the mathematical criteria to be a metric. However, the same is true for most scores commonly applied for structure comparison such as GDT, or RSMD based on iterative superposition when comparing models with different number of atoms''. 
\medskip

Both TM and LDDT turned out to be non-symmetric, i.e. $\TM(P,Q)\neq\TM(Q,P)$ in general, which will be illustrated by examples in future work.
The natural attempts to convert LDTT and TM from a similarity $s$ into a distance $d=1-s$ or $d=-\ln(s)$ fail the triangle inequality, which is implicitly assumed to speed up many clustering algorithms.
If this triangle inequality is ignored, paper \cite{rass2024metricizing} formally proved that clusters produced by the $k$-means and DBSCAN algorithms can be pre-determined.
\medskip

Even for RMSD, all-vs-all pairwise comparisons for the whole PDB of 250+ thousand entries are computationally unrealistic. 
We developed a different hierarchical approach \cite{anosova2025complete} based on invariant theory, initiated by Emmy Noether back in 1918 \cite{noether1918invariant}.
\medskip

We proved in \cite[Theorem~4.8]{anosova2025complete} that the underlying Backbone Rigid Invariant (BRI) is bi-continuous for the metric that detects any tiny differences between rigid structures as follows.
There is a constant $\la$ such that if every atom of a protein backbone $P\subset\R^3$ is perturbed up to Euclidean distance $\ep>0$, then $\BRI(P)$ changes by at most $\la\ep$.
Conversely, there is a constant $\mu$ such that if $\de$ is a distance between complete invariants $\BRI(P)$ and $\BRI(Q)$, then the backbones $P,Q\subset\R^3$ can be optimally aligned by rigid motion to make all their corresponding atoms close up to Euclidean distance $\mu\de$.
\medskip

Since deriving 3D atomic models from experimental data is challenging, structure reconstructions often start with a model of a similar amino acid sequence whose structure was deposited in the PDB earlier, called a \emph{molecular replacement} \cite{long2008balbes}.
This ``replaced'' structure was expected to be refined according to its own sequence and new experimental data, but remained the same or only slightly perturbed within $0.01\ang$ at the scale of hundreds of thousands in the PDB, also confirmed by RMSD in \cite[Fig.~5]{anosova2025complete}.

\subsection{Challenges of experimentally validating protein structures}
\label{sub:validation}

The 3D structures in the PDB are computationally derived from limited experimental data, such as X-ray diffraction \cite{drenth2007principles}, cryo-EM (electron microscopy) \cite{yip2020atomic}, NMR (nuclear magnetic resonance) \cite{cavanagh1996protein}, and other methods \cite{experimental}. 
Already in 1930, future double Nobel laureate Linus Pauling experimentally reported different crystal structures with identical diffraction patterns \cite{pauling1930crystal}, which were later called \emph{homometric structures} \cite{patterson1939homometric}.
The recent work \cite{zhang2024understanding}
described a simple way to generate homometric structures.
\medskip

The problem is that X-ray diffraction needs phases \cite{taylor2003phase} to calculate electron density as a function $\R^3\to\R$.
Then higher-than-average values of this density roughly show the regions where (electrons around) atoms can be located.
For the same diffraction data, different phases lead to different structure factors and hence density maps.
\medskip

The recent perspective \cite{pietzsch2026perspectives} sheds light on the first attempt at the phase problem, discussing how Max Perutz got the 1962 Nobel Prize in Chemistry for the first structure of haemoglobin, simultaneously with his former student Francis Crick, who got the 1962 Nobel Prize in Physiology or Medicine for the DNA structure.
\medskip

Refining initial phases also has a long history \cite{read1986improved,murshudov2011refmac5,adams2010phenix}, and any iterative approach should be justified by guarantees on a final approximation (closeness to a theoretical optimum).
While mathematician Herbert Hauptman received the 1985 Nobel Prize in Chemistry for direct methods of phase determination in crystallography, the phase problem for proteins remained more challenging \cite{hauptman1997phasing}, see the latest reviews in \cite{afonine2025macromolecular,allain2025phasebook}.
\medskip

Even if phases are correctly chosen, a derived configuration (\emph{atomic model}) should reasonably agree with a density map.
Assuming that a density map is correct, the agreement is measured by an \emph{R-factor} \cite{Rfactor} that is a relative difference between two sets of structure factors, with one set derived from experimental data, e.g., by choosing phases for diffraction, and another set calculated from the predicted configuration.
\medskip

As the PDB director, Stephen K Burley, helpfully clarified, the PDB communicates validation reports to the authors of depositions for extra checks and potential updates, but has a policy, as an archive, to accept all deposits with any R-factor below 0.5. 
\medskip

Going to the roots, after receiving the 1972 Nobel Prize in Chemistry, Christian B Anfinsen stated the \emph{thermodynamic hypothesis} as follows \cite{anfinsen1973principles}: ``the native conformation is determined by the totality of interatomic interactions and hence by the amino acid sequence.''
The adjective \emph{native} referred to the most energetically favourable: ``the one in which the Gibbs free energy of the whole system is lowest'' \cite{anfinsen1973principles}.
Any reasonable energy function likely has a single global minimum, so this hypothesis made sense in the past, especially because the PDB started in 1971 with only 7 structures \cite{burley2022rcsb}.
\medskip

Due to experimental challenges, Anfinsen's hypothesis motivated in silico methods for predicting protein structures. 
These attempts led to AlphaFold2 \cite{jumper2021highly}, whose main authors, John Jumper and Demis Hassabis, were awarded the 2024 Nobel Prize in Chemistry, together with David Baker \cite{baek2021accurate} for ``computational protein design''. 
\medskip

Since 1994, the biannual Critical Assessment of Structure Prediction (CASP) has compared predictions obtained from only sequence inputs with previously unknown models derived from experimental data, which were not yet deposited in the PDB \cite{moult1995large}.
\medskip

In each case, the models are compared by similarities like GDT-TS (Global Distance Test - Total Score), based on (ideas similar to) TM and LDDT, and are also likely to be non-symmetric.
The harder condition is continuity, because GDT-TS scores involve multiple hard thresholds, which create discontinuities under noise.
\medskip

Since AlphaFold2 was trained on the PDB, we first discuss the PDB in section~\ref{sec:PDB}, then Computed Structure Models (CSM) in section~\ref{sec:CSM}, and the latest (6th) version of AlphaFold2 in section~\ref{sec:AF2v6} to motivate new problems and future steps in sections~\ref{sec:problems}. 

\section{A geometric validation of protein structures}
\label{sec:PDB}

Structural biologists have been developing software to validate protein structures for many years.
One of the first examples is the Ramachandran plot \cite{ramachandran1963stereochemistry}, which highlights regions of typical torsion angles around the bonds $N$-$C_{\al}$ and $C_{\al}$-$C$ across all residues.
\medskip

Janet Thornton FRS led the development of the early comprehensive software PROCHECK in 1993 \cite{laskowski1993procheck}, see
the latest efforts in \cite{vcerny2026new}. 
The current PDB validation uses MolProbity \cite{williams2018molprobity} to compute several quality indicators for each entry in the PDB.

\subsection{Typical bond lengths and angles in protein structures}
\label{sub:lengths_angles}

We start with outliers of covalent bond lengths and angles that are commonly checked against their expected values and deviations from \cite[volume~F]{aroyo2013international}, based on high-quality data for small molecules in the Cambridge Structure Database (CSD) \cite{groom2016cambridge}. 
\medskip

MolProbity detects outliers with $4\si$ deviations and adds that ``particularly severe outliers deviate from the expected value by $10\si$ or more''.
Here is the quote from \cite{MolProbity2026validation}: ``The expected values for bond geometry are well-established, and deviations from these expectations are generally serious.'' 
Since real bond lengths and angles may not be normally distributed in practice, our validation also considers deviations up to $10\si$.
\medskip

Recall that a value $v$ sampled from a normal distribution with a mean $\mu$ and standard deviation $\si$ has the (absolute) \emph{$z$-score} $|z|=\dfrac{|v-\mu|}{\si}$.
The probability that $v$ deviates from $\mu$ by at least $z\si$ equals $p(z)=\sqrt{\dfrac{2}{\pi}}\int\limits_{z}^{+\infty} e^{-x^2/2}dx$.
For example, only $p(3)=0.27\%$ of normally distributed values deviate by $3\si$ or more from the mean $\mu$.
\medskip

A score of $z=4$ is a standard threshold in MolProbity \cite{williams2018molprobity} and corresponds to outliers below $p(4)\approx 0.0063\%=6.3\times 10^{-5}$.
This probability decreases exponentially to 0, e.g.  $p(5)\approx 5.7\times 10^{-7}$ and $p(10)$ is below a floating-point error.
Though the protein geometry is not normal, the z-score still quantifies a deviation from the mean. 
\medskip

Tables~\ref{tab:bond_lengths} and \ref{tab:bond_angles} cover the bond lengths and angles mainly along the backbone.
See appendices for larger tables with bond lengths and angles in side chains of amino acids.

\begin{table}[h!]
\setlength{\tabcolsep}{5.5pt}
\begin{tabular}{l|lllllll}
covalent bond & N-C$_\al$ & C$_\al$-C & C-N & C-O & C$_\al$-C$_\be$ & S$_\ga$-S$_\ga$ (cysteines) & C$_\de$-N (prolines) \\
\hline
mean length, $\ang$ & 1.459 & 1.525 & 1.336 & 1.229 & 1.532 & 2.033 & 1.474 \\
deviation $\si$, $\ang$ & 0.020 & 0.026 & 0.023 & 0.019 & 0.031 & 0.016 & 0.014
\end{tabular}
\caption{Averages and standard deviations of bond lengths in $\ang$ \cite[volume~F, Table 18.3.2.1]{aroyo2013international}. }
\label{tab:bond_lengths}
\end{table}

\begin{table}[h!]
\setlength{\tabcolsep}{4.5pt}
\begin{tabular}{l|llllllll}
bond angle & C-C$_\al$-N & C$_\al$-C-N & C$_\al$-C-O & N-C-O & C-N-C$_\al$ & C$_\be$-C$_\al$-N & C-C$_\al$-C$_\be$ &  C$_\be$-S$_\ga$-S$_\ga$ \\
\hline
mean angle & 111 & 117.2 & 120.1 & 122.7 & 121.7 & 110.6 & 110.6 & 104.3\\
deviation $\si$ & 2.7 & 2.2 & 2.1 & 1.6 & 2.5 & 2.1 & 2.3 & 2.3
\end{tabular}
\caption{Averages and standard deviations of bond angles in degrees \cite[volume F, Table 18.3.2.2]{aroyo2013international}. }
\label{tab:bond_angles}
\end{table}

\begin{figure}[h!]
\includegraphics[height=29mm]{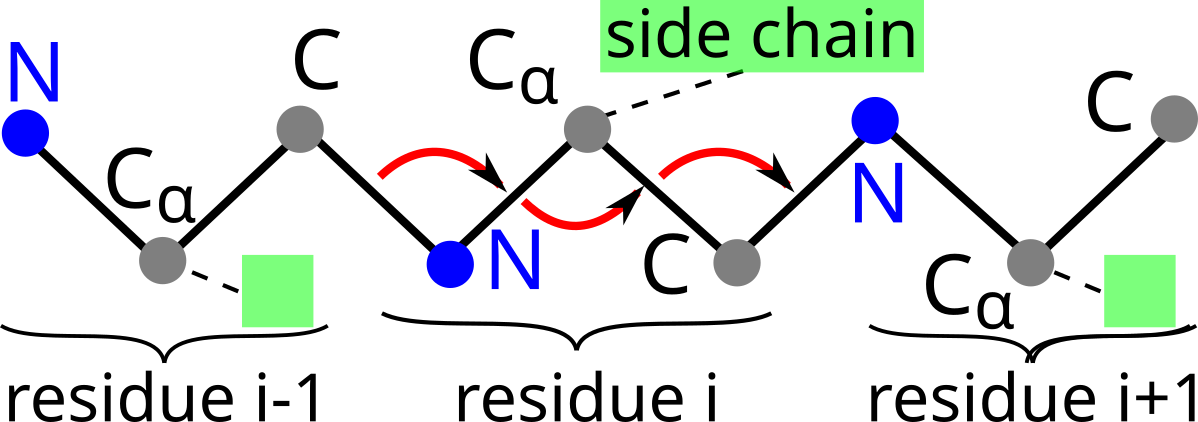}
\hspace*{2mm}
\includegraphics[height=29mm]{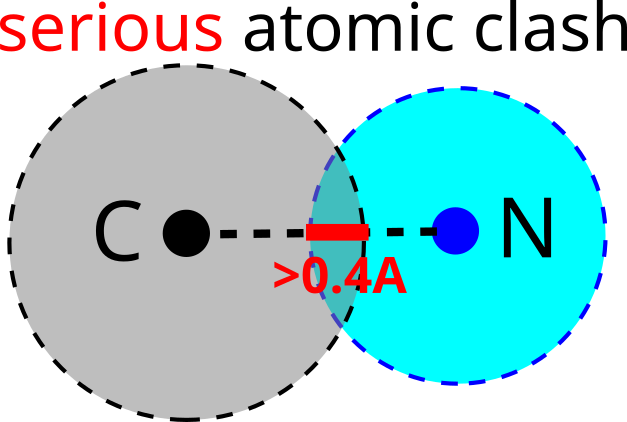}
\caption{\textbf{Left}: a protein graph $G$ of covalent bonds that connect atoms and for bond angles shown in red. 
\textbf{Right}: atoms have a \emph{serious clash} if their van der Waals balls overlap by at least $0.4\ang$ \cite{williams2018molprobity}.
}
\label{fig:bonds_angles_clash}
\end{figure}

The strongest interactions in proteins are covalent bonds.
Any amino acid sequence $S$ defines the \emph{protein graph} $G(S)$ whose vertices are all atoms of amino acid residues from $S$, and edges are covalent bonds inside residues and peptide bonds connecting each carbonyl carbon to the nitrogen atom in the next residue in Fig.~\ref{fig:bonds_angles_clash}~(left).
\medskip

The protein graph $G(S)$ is abstract in the sense that it is not embedded in $\R^3$, so $G(S)$ is fully determined by an amino acid sequence $S$.
A chain configuration is an embedding of $G(S)$ in $\R^3$, where each atom maps to a point (atomic centre) and every edge (covalent bond) to a straight segment between the corresponding atomic centres.
\medskip

More generally, a protein can consist of $n>1$ chains that have the same amino acid sequence $S$.
Then the protein graph $G(S;n)$ is the disjoint union of $n$ copies of $G(S)$.
Hence, any connected components of $G(S;n)$ are \emph{isomorphic}, i.e. related by an \emph{isomorphism} defined as a 1-1 map between vertices that respects all edges.
\medskip

\begin{figure}[h!]
\includegraphics[height=40mm]{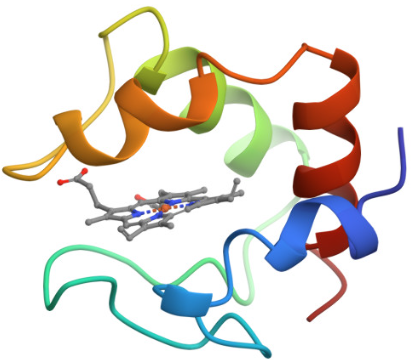}
\hspace*{2mm}
\includegraphics[height=40mm]{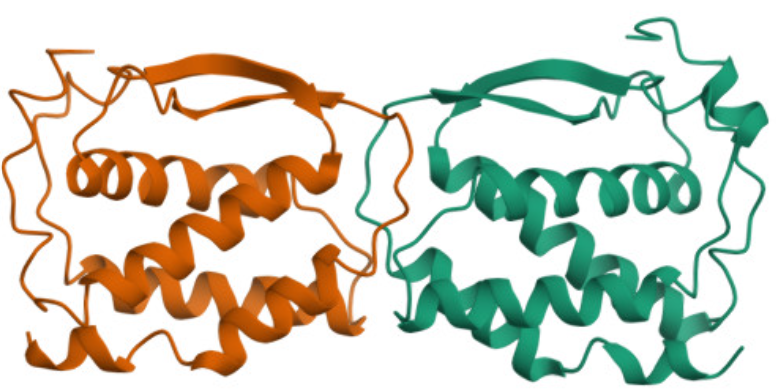}
\caption{Physically realistic protein structures 
in the Protein Data Bank (PDB) contain short $\al$-helices and $\be$-strands, which wrap each other to form an energetically stable shape. 
Helices longer than 35 residues are usually unstable.
\textbf{Left}: 1C53 (79 residues).
\textbf{Right}: 1HMC (291 residues).}
\label{fig:PDBnoclashes}
\end{figure}

For a real protein, each connected component of the graph $G(S;n)$ might be differently embedded in $\R^3$.
Even if some of these embeddings are rigidly equivalent, it makes sense to study interactions between 
different components of a fully embedded graph $G(S;n)\subset\R^3$, see the case of $n=2$ in Fig.~\ref{fig:PDBnoclashes}~(right).
\medskip

\subsection{Backbone and side-chain outliers in the PDB}
\label{sub:PDB_ouitliers}

For this paper, our snapshot of the PDB on 31 July 2026 contained 257,181 entries.
All computations were run on a server with 168 CPUs, each with an AMD EPYC 9634 max 3.7GHz 84-core processor.
\medskip

We complement any standard chemical label, such as $C_\al$ for $\al$-carbons, with the residue index $i$ in round brackets to uniquely encode any atom in the protein graph $G$.
For instance, $C_\al(i)$ is the $\al$-carbon of the $i$-th residue.
A protein graph $G$ can consist of several chains that are isomorphic as graphs, not always rigidly equivalent in $\R^3$.
\medskip

In this case, the PDB identifies any chain (and sometimes all its images under symmetry operations) with an ID of one or two characters, though these IDs can be permuted without changing (the class of) the graph $G$ under isomorphism.
Still, any atom in a PDB entry is uniquely identified by a chain id, a numerical index $i$ of a residue, and a chemical label, such as $C_\al$.
For brevity, all definitions below use only integer indices $i$ for residues of a protein graph $G$.
These indices can be complemented with chain IDs for proteins consisting of several chains.
\medskip
 
\begin{dfn}[backbone z-score {$\MBZ[G]$}]
\label{dfn:backbone_scores}
For any protein configuration (embedded graph) $G\subset\R^3$ of $m$ residues and each $i=1,\dots,m$, the \emph{backbone z-score} $b_i[G]$ of the $i$-th residue is the maximum $z$-score of the three bond lengths N$(i)$-C$_{\al}(i)$, C$_{\al}(i)$-C$(i)$, C$(i)$-N$(i+1)$ and the three bond angles C$(i-1)$-N$(i)$-C$_{\al}(i)$, N$(i)$-C$_{\al}(i)$-C$(i)$, C$_{\al}(i)$-C$(i)$-N$(i+1)$.
The \emph{maximum backbone z-score} is $\MBZ[G]=\max\limits_{i=1,\dots,m} b_i[G]$.
\end{dfn}
\medskip

The maximum z-score of outliers is practically more important than an average over many atoms and residues, because a single physically unrealistic outlier can easily hide within a large sum (or average) of many almost perfect terms.
\medskip

Indeed, if heavy atoms become closer than $1\ang$ (or another reasonable threshold), they should be repelled, physically and hence in simulations that should monitor a maximum outlier, which bounds all others, rather than a single average. 
\medskip

The last $m$-th residue has no peptide bond $C(m)$-$N(m+1)$, so it is skipped in the computation of $b_m[G]$. 
Similarly, the bond angles $C(0)$-$N(1)$-$C_{\al}(1)$ and $C_{\al}(m)$-$C(m)$-$N(m+1)$ are skipped in the first and last residues, respectively.
\medskip
 
\begin{dfn}[side-chain z-score {$\MSZ[G]$}]
\label{dfn:side-chain_scores}
For any protein configuration (embedded graph) $G\subset\R^3$ of $m$ residues and each $i=1,\dots,m$, the \emph{side-chain z-score} $s_i[G]$ of the $i$-th residue is the maximum $z$-score of all bond lengths and angles involving atoms in the $i$-th side chain.
The \emph{maximum side-chain z-score} is $\MSZ[G]=\max\limits_{i=1,\dots,m} s_i[G]$.
\end{dfn}
\medskip

Since the backbone consists of three atoms $N(i),C_\al(i),C(i)$ per residue, for convenience, we associate the always-present oxygen $O(i)$ and hence the lengths and angles of the double bond $C(i)$-$O(i)$ with the $i$-th side chain rather than with the backbone.
\medskip

For disulfide bridges \cite{bulaj2005formation} between sulphur atoms from different residues, say a residue $i$ in a chain $A$ and a residue $j$ in a chain $B$, we associate the bond $S_\ga(A;i)$-$S_\ga(B;j)$ with the lexicographically smaller residue: $(A,i)<(B,j)$ if the chain id of $A$ precedes the chain id of $B$ (as in a dictionary), or if $A=B$ and $i<j$. 

\subsection{Lower bounds of Van der Waals radii of chemical elements}
\label{sub:vdW_radii}

Atomic theory says that any atoms strongly repel each other at short distances \cite{bohr2025quantum}.
When Nobel laureate Richard Feynman was asked about a single message to pass to future generations in case of a global disaster, he chose atomic theory.
In fact, his visual hint in \cite[chapter 1, Fig.1-7]{feynman2011lectures} inspired our Crystal Isometry Principle \cite{widdowson2022average}.
\medskip

Of course, real materials under high pressure or temperature can include unusually close atoms.
During structure determination, many proteins are frozen (for cryo-EM), or crystallised (for diffraction) and then subsequently damaged by X-rays \cite{garman2010radiation}.
\medskip

Here is one more common explanation of atomic clashes in structures derived from experimental data.
Due to protein flexibility, averaging many physically realistic structures can indeed produce unrealistically close atoms.
That is why the PDB allows multiple models of the same protein structure within one entry, without pretending that their average is a real snapshot.
Indeed, it is normal to take and keep several photographs of the same person or object in a photo archive, without averaging them.
\medskip

If we aim for physically realistic structures, we should start from real ``ground truth'' because proteins in living organisms are not expected to be energetically stable in the presence of too-short atomic contacts.
MolProbity \cite{MolProbity2026validation} defines \emph{atomic clashes} as ``steric overlaps of 0.4$\ang$ or greater between non-bonded atoms'' because ``such interactions carry a severe energy penalty and should be avoided'', see Fig.~\ref{fig:bonds_angles_clash}~(right).
\medskip

\emph{Steric overlaps} are intersections of van der Waals balls.
Van der Waals, the 1910 Nobel Prize laureate in Physics, was the first to recognize that atoms are not zero-sized points.
For any chemical element $E$, its \emph{van der Waals radius} $\vdw(E)$ is experimentally defined as the minimum radius such that any overlaps of the resulting \emph{van der Waals balls} imply a chemical interaction between their atoms in real molecules.
\medskip

Many authors \cite{bondi1964van,batsanov2001van,alvarez2013cartography} refined van der Waals radii.
Table~\ref{tab:vdW_radii} lists the lower bounds from the latest update in \cite[Table~1]{alvarez2013cartography}.
For example, nitrogen N has radii $1.55\ang$ \cite{bondi1964van}, $1.6\ang$ \cite{batsanov2001van}, and  $1.66\ang$ \cite{alvarez2013cartography}, so our lower bound is $\vdw(N)=1.55\ang$.
The only exception is a lower radius for hydrogen atoms, justified in \cite{rowland1996intermolecular}: “Our hydrogen vdw radius, 1.1$\ang$, is essentially a weighted average over several different types of H$\cdots$X distribution and is hence shorter than Bondi’s value, which is based on H$\cdots$H contacts only''.
\medskip

\begin{table}[h!]
\setlength{\tabcolsep}{5.5pt}
\begin{tabular}{l|lllllll}
chemical element $E$ & H & O & N & C & S & P & Se \\
\hline
lower bound of the van der Waals radius $\vdw(E)$, $\ang$ & 1.1 & 1.5 & 1.55 & 1.7 & 1.8 & 1.8 & 1.82
\end{tabular}
\caption{We used these lower bounds of the van der Waals radii from \cite{alvarez2013cartography}, which were adopted by the Cambridge Crystallographic Data Centre \cite{CSD2024blog}. }
\label{tab:vdW_radii}
\end{table}

Any larger values than in Table~\ref{tab:vdW_radii} would lead to even more serious clashes.
\medskip

One paradoxical exception is amino acid Proline \cite{lassak2026constant}, whose atom C$_\de$ in the side chain is covalently bonded to nitrogen N (of the same residue) in the backbone.
Our protein graph $G(S)$ includes this covalent bond C$_\de$-N in all prolines, see Table~\ref{tab:bond_lengths}.
\medskip

If a sequence $S$ contains two or more cysteines, sulfur atoms (denoted by S$_\ga$ here) in different cysteine residues can form a covalent bond, called a \emph{disulfide bridge}.
If a PDB/mmCIF file specifies a disulfide bridge, it is validated as a covalent bond with an expected length $\mu=2.033\ang$ and $\si=0.16\ang$, see Table~\ref{tab:bond_lengths}.
Since some disulfide bridges can be missed, we additionally check all S$_\ga$-S$_\ga$ distances, also between sulfur atoms in different chains of the same PDB entry. 
If this distance $d$ is below $2.033-0.16=1.873\ang$ or between $2.033+0.16=2.193\ang$ and $1.8+1.8-0.4=3.2\ang$ according to Table~\ref{tab:bond_lengths}, the pair S$_\ga$-S$_\ga$ is considered a side-chain outlier rather than an atomic clash \cite{dombkowski2014protein}.
\medskip

When detecting atomic clashes, in addition to atomic neighbours joined by a covalent bond, we also exclude \emph{2-hop neighbours} that are connected by two bonds.
These 2-hop neighbours share a common neighbour through covalent bonds, and hence can be rather close, for example, nitrogen N and carbonyl carbon C in the same residue.
\medskip

The MolProbity documentation online \cite{MolProbity2026validation} says that ``van der Waals contacts are close contacts between non-bonding atoms'' and paper \cite{williams2018molprobity} also talks only about ``not-covalently-bonded target atoms''.
We noticed too-close contacts between 2-hop neighbours (also called 1-3 interactions) that are not covalently bonded and excluded them at the start of our study.
Though ``some force fields ignore 1-4 nonbonded interactions'' \cite{vanommeslaeghe2014molecular}, recent work \cite{abdullah2025improved} discussed force-fields for  1-4 interactions (3-hop neighbours) in small molecular fragments.
Digging deeper, the earlier paper of MolProbity \cite[p.1714]{word1999visualizing} in 1999 said that clashes are ``not calculated between atoms connected by two covalent bonds or less. Contacts across dihedral angles (atoms three bonds apart) may profitably be included when analyzing local conformation''. 
\medskip

Many relaxation (molecular dynamics) programs, such as DL\_Software \cite{yong2026dl}, NAMD \cite{phillips2026namd}, and CHARMM \cite{karplus2026charmm}, include scaling factors for van der Waals and electrostatic potentials of 1-4 interactions.
The paper \cite{deka2026geometry} justified lower bounds for 3-hop distances by analysing high-quality peptide structures in the CSD.
Table~\ref{tab:3-hop_distances} lists these bounds in general cases.
Appendix~\ref{sec:CSD_3-hop_neighbours} includes detailed tables with slightly larger bounds in more rigid subcases, for example, involving tryptophan (Trp) and proline (Pro).
\medskip

\begin{table}[h!]
\setlength{\tabcolsep}{5.5pt}
\begin{tabular}{l|l|l|l|l|l|l}
3-hop neighbours $E_1-E_2$ & 
C-C $|$ aromatic ring & C-C $|$ no ring & C-N & C-O & N-N & N-O \\
\hline
$\vdw(E_1)+\vdw(E_2)-0.4$ & 
3.0 & 3.0 & 2.85 & 2.8 & 2.7 & 2.65  \\
lower bound $d_3(E_1,E_2)$, \AA & 
2.55 & 2.7  & 2.7 & 2.6 & 2.6 & 2.5
\end{tabular}
\caption{Definition~\ref{dfn:overlap_clashes} of a serious clash uses lower bounds $d_3(E_1,E_2)$ for distances between 3-hop neighbours and their adjustments in Tables~\ref{tab:CSD_3-hop_C-C_aromatic}-\ref{tab:CSD_3-hop_N-others}, which are slightly smaller than the van der Waals minimum distances $\vdw(E_1)+\vdw(E_2)-0.4\ang$, using a threshold of $0.4\ang$ from MolProbity \cite{MolProbity2026validation}. }
\label{tab:3-hop_distances}
\end{table}

If the lower bounds for distances between 3-hop neighbours in Table~\ref{tab:3-hop_distances} seem too large for real proteins, we are happy to consider more experimental evidence.

\subsection{What are serious atomic clashes in structural biology?}
\label{sub:serious_clashes}
This section defines overlaps and serious clashes of atoms, with 3-hop exceptions.
\medskip

\begin{dfn}[overlaps of atoms]
\label{dfn:overlap_clashes}
We call atoms of a protein chemically \emph{interacting} if they are 2-hop neighbours or covalently bonded, including disulfide bridges. 
For any atom $a$, let $E(a)$ denote its chemical element.
For any atoms $a,b$, let $|a-b|$ be the Euclidean distance between (atomic centres of) $a,b$.
If $a,b$ are 3-hop neighbours with minimum distances $d_3(E(a),E(b))$ in Tables~\ref{tab:3-hop_distances} and \ref{tab:CSD_3-hop_C-C_aromatic}-\ref{tab:CSD_3-hop_N-others}, define their \emph{overlap} as $\ov(a,b)=d_3(E(a),E(b))-|a-b|+0.4$.
For all other non-interacting atoms $a,b$, define  
$$\text{the \emph{overlap} }
\ov(a,b)=\vdw(E(a))+\vdw(E(b))-|a-b|.$$ 
Any non-interacting atoms $a,b$ form a \emph{serious atomic clash} if $\theta(a,b)\geq 0.4\ang$.
\smallskip

For any protein configuration (embedded graph) $G\subset\R^3$, the \emph{maximum overlap} $\theta[G]$ is the maximum of $\ov(a,b)$ over non-interacting atoms (vertices) $a,b\in G\subset\R^3$.
\smallskip

The \emph{4+hop overlap} $\ov_{4+}[G]$ is the maximum overlap $\theta(a,b)$ over only \emph{4+hop neighbours}, i.e. atoms $a,b$ that are separated by at least four covalent bonds.  
\smallskip

The more restrictive \emph{4+noHB overlap} $\ti\ov[G]$ is the maximum of $\theta(a,b)$ over 4+hop neighbours, excluding N-O and O-O, which often form a \emph{hydrogen bond (HB)}.
\end{dfn}
\medskip

The square brackets in $\ov[G]$ emphasize that the overlap is defined for a class $[G]$ of all rigidly equivalent embeddings $G\subset\R^3$ rather than for an abstract graph $G$.
\medskip

MolProbity \cite{williams2018molprobity} uses the same highly permissive threshold of $0.4\ang$ and computes the \emph{clashscore} as the number of serious clashes per 1000 atoms in a protein.
This clashscore is discontinuous because if atoms move away from each other, their overlap can drop below $0.4\ang$, though the division by 1000 slightly mitigates this discontinuity.
\medskip

Geometric Data Science \cite{anosova2025geometric} advocates for continuous invariants and metrics without hard thresholds for real objects.
A negative overlap $\ov(a,b)$ means all non-interacting atoms have disjoint van der Waals balls, but even the threshold of $0$ creates discontinuities.
Hence, we defined only the maximum (not average or median) overlap, which continuously changes under noise.
Briefly, if atoms $a,b$ are perturbed in their $\ep$-neighbourhoods, their distance $|a-b|$ and hence $\ov(a,b)$ change by at most $2\ep$ due to the triangle axiom of the Euclidean metric, see \cite[Lemma 4.4]{widdowson2027higher}.
We took the adjective \emph{serious} and $0.4\ang$ from existing literature \cite{richardson2018model} to focus on the most serious cases first.
\medskip

The clashscore 
includes serious clashes with atoms in \emph{ligands} that are ions or drug molecules, outside the given protein.
In this work, we do not count these clashes, because they should be easier to resolve simply by moving ligands away.
Some metal ions are added to help crystallise protein samples because they can form essential bonds with protein atoms to stabilise the folded structure \cite{snell2026assessing}.
We focus on clashes within a protein, which might be hard to resolve if they appear inside a folded configuration. 
\medskip

The final special case is a hydrogen bond A$\cdots$H-D between an acceptor A and a donor D.
Often, the acceptor A is the oxygen $O(i)$ with double bond to the carbonyl carbon $C(i)$ in the $i$-th residue, while the donor D is the nitrogen $N(i+4)$ in the $(i+4)$-th residue.
According to Table~\ref{tab:vdW_radii}, any hydrogen bond O$\dots$H is not a serious clash because its length is usually larger than $\vdw(O)+\vdw(H)-0.4=1.5+1.1-0.4=2.2\ang$, though all versions of AlphaFold missed all hydrogen atoms anyway \cite{alphafold3}.
\medskip

We have also checked that the distances $|O(i)-N(j)|$ for $i\neq j$ are above $\vdw(O)+\vdw(N)-0.4=1.5+1.55-0.4=2.65\ang$ in almost all PDB entries of resolutions up to $2\ang$.
Hence, such O$\dots$N contacts are not serious clashes because of hydrogen bonds.
\medskip

Referring to the PDB, the authors of MolProbity  \cite[p.~294]{williams2018molprobity} said that ``the goal is few clashes, as in the best reference data, not zero clashes'', but concluded in \cite{richardson2018model} that  ``at least one person should look at the map and at each of the worst outliers.''
\medskip

One common reply to the question about outliers and atomic clashes is to blame a resolution of $3\ang$ or more.
However, low-resolution density maps provide more flexibility for fitting a physically realistic structure.
At the same time, high-resolution data includes more constraints in the resulting density map that are harder to satisfy.
\medskip

Another excuse is to focus on an active site \cite{powers2006comparison} where a protein is expected to interact with a drug molecule.
However, a car with three perfect wheels and a non-round one will not go far.
Ignoring serious clashes outside an active site keeps drug design a trial-and-error process, without a chance to cure cancer with available resources.
\medskip

If some clashes are easy to resolve, we should fix them.
If not, moving too-close atoms apart in a folded configuration can create more clashes and affect the whole structure.
Then a prediction should be improved until it becomes physically realistic.
\medskip

Claiming that real proteins have (many pairs of) atoms with overlaps of $0.4\ang$ or more goes against atomic theory, and hence more evidence is needed to justify such strained configurations.
In the current version of this paper, we have removed the full statistics of outliers and serious clashes for reasons that will be discussed later. 

\section{Reality checks for Computed Structure Models}
\label{sec:CSM}

This section extends the statistics of outliers in the protein geometry to the dataset CSM (Computed Structure Models) of 69,326 predictions from the ModelArchive (all IDs start with ma) and 992,732 predictions from the AlphaFold database AFDB (all IDs start with AF), see \cite{CSM} for details of 1,062,058 predictions in total. 
\medskip

\subsection{CSM entries with the highest ``confidence'' (pLDDT)}
\label{sub:CSM_highest_pLDDT}

\begin{figure}[h!]
\includegraphics[height=23.5mm]{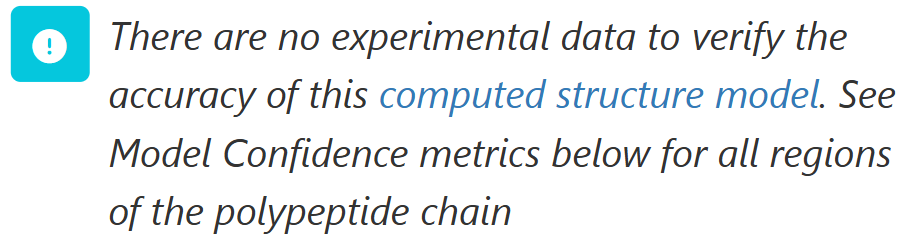}
\includegraphics[height=23.5mm]{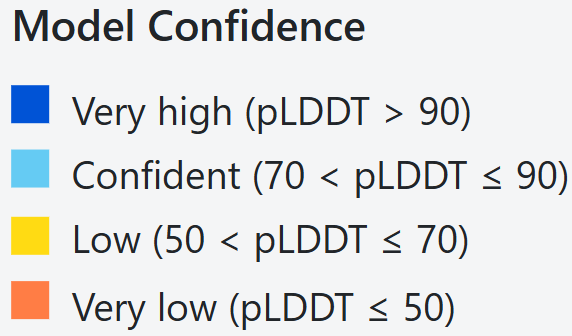}
\caption{The PDB website prominently displays the warning (left) and colour codes (right) for each entry in the CSM.
The colours of residues reflect a predicted ``confidence'' per-residue pLDDT.}
\label{fig:CSM_warning_codes}
\end{figure}

Each predicted structure has a per-residue score pLDDT (predicted local distance difference test) of local confidence in the range $[0,100]$, see  Fig.~\ref{fig:CSM_warning_codes}.
While open-source implementations of the original LDDT \cite{mariani2013lddt} exist, we could not find an explicit formula for pLDDT. 
In all tables, our mean pLDDT is computed as the average of per-residue pLDDT values from mmCIFs and sometimes slightly differs from the pLDDT (global) given at the RCSB PDB \cite{PDB} and EBI websites \cite{AFebi}, though we are unsure why.
\medskip

To find any entry in the AlphaFold database at the EBI website \cite{AFebi}, one can insert the ID like AF-B4SYW3-F1 from our tables in the search box at https://alphafold.ebi.ac.uk and directly go to https://alphafold.ebi.ac.uk/entry/AF-B4SYW3-F1.   
If AlphaFold predictions appear in the CSM, one can find them at the RCSB (Research Collaboratory for Structural Bioinformatics) PDB website \cite{PDB}, insert AF-B4SYW3-F1 and tick the box ``include CSM''  before clicking the search icon.
Alternatively, go to https://www.rcsb.org/structure/AF\_AFB4SYW3F1, where the prefix ``AF-'' and suffix  ``-F1'' are replaced with ``AF\_AF'' and ``F1'', respectively.
\medskip

For any ModelArchive predictions, one can search by ID, such as ma-bak-cepc-1019 at https://modelarchive.org.
If they appear in the CSM, one can find them by ID at the RSCB PDB website \cite{PDB} or go to https://www.rcsb.org/structure/MA\_MABAKCEPC1019, where the URL has the extra prefix ``MA\_'', no hyphens, and only capital letters.
\medskip

Tables~\ref{tab:CSM_largest_mean_pLDDT} and~\ref{tab:CSM_largest_min_pLDDT} list the predictions with the highest ``confidence'' (the mean and minimum of per-residue pLDDT, respectively).
They all have large z-scores $z>4.8$ and several serious atomic clashes, with a maximum overlap $\ov[G]\geq 0.41\ang$.
\medskip

\begin{table}[h!]
\begin{tabular}{clrrrrr}
mean pLDDT & CSM id & \#residues & max z-score & \#clashes & max $\ov$ & 4+noHB $\ti\ov$ \\
\hline
98.75 & AF-B4SYW3-F1 & 401 & 7.37 & 5 & 0.45 $\ang$ & 0.40 $\ang$ \\
98.75 & AF-B5EZH0-F1 & 401 & 7.60 & 6 & 0.45 $\ang$ & 0.41 $\ang$ \\
98.74 & AF-B5FNT1-F1 & 401 & 7.63 & 6 & 0.46 $\ang$ & 0.40 $\ang$ \\
98.74 & AF-B4TPH4-F1 & 401 & 7.60 & 5 & 0.45 $\ang$ & 0.40 $\ang$\\
98.73 & AF-P56588-F1 & 302 & 10.02 & 10 & 0.45 $\ang$ &  0.45 $\ang$
\end{tabular} 
\caption{CSM predictions with the highest ``confidence''  (mean pLDDT).
The z-score is maximised over bond lengths and angles in the backbone and side chains.
The column \#clashes counts serious atomic clashes with overlaps $\ov\geq 0.4 \ang$.
The 4+noHB overlap $\ti\ov$ is maximised over 4+hop neighbours, excluding N-O and O-O, see Definition~\ref{dfn:overlap_clashes}.
}
\label{tab:CSM_largest_mean_pLDDT}
\end{table}


\begin{table}[h!]
\begin{tabular}{clrrcrrr}
min pLDDT & CSM/PDB id & \#residues & max z-score & \#clashes & max $\ov$ & 4+noHB $\ti\ov$ \\
\hline
97.81 & AF-P30820-F1 & 202 & 6.42 & 14 & 0.50 $\ang$ & 0.46 $\ang$ \\
\hline 
97.25 & AF-P50912-F1 & 163 & 5.45 & 1 & 0.41 $\ang$ & 0.38 $\ang$ \\
\hline
96.94 & AF-P81529-F1 & 114 & 4.83 & 2 & 0.45 $\ang$ & 0.43 $\ang$ \\
\end{tabular} 
\caption{Entries in the CSM with the largest value of the minimum pLDDT per residue.
All columns are the same as in Table~\ref{tab:CSM_largest_mean_pLDDT}.
}
\label{tab:CSM_largest_min_pLDDT}
\end{table}

Table~\ref{tab:CSM_statistics} implies that more than 75\% entries in the CSM have high confidence (mean pLDDT $>70$), see the 25\% quartile 
However, more than 75\% of entries have a large overlap $\ov>0.45\ang$ and at least 4 serious atomic clashes of overlaps $\ov\geq 0.4\ang$.
\medskip

\begin{table}[h!]
\setlength{\tabcolsep}{5pt}
\begin{tabular}{l|rrrrrrr}
CSM descriptor & minimum & 25\% quartile & median & mean & 75\% quartile & maximum \\
\hline
mean pLDDT & 23.42 & 71.915 & 85.475 & 80.780 & 92.745 & 98.755 \\
\hline
backbone max z & 1.108 & 2.541 & 3.447 & 4.355 & 5.497 & 597.560 \\
side-chain max z & 1.803 & 6.207 & 7.724 & 8.694 & 9.364 & 642.655 \\
\hline
maximum overlap $\ov$, $\ang$ & 0.243 & 0.451 & 0.478 & 0.524  & 0.508 & 3.392 \\ 
max 4+hop overlap $\ov_{4+}$ & -0.008 & 0.446 & 0.474 & 0.519  & 0.504 & 3.392 \\ 
max 4+noHB overlap $\ti\ov$ & -0.027 & 0.399 & 0.434 & 0.483 & 0.480 & 3.392 \\ 
\hline
\# serious clashes & 0 & 4 & 8 & 13.46 & 14 & 6,046 \\
\# 4+hop clashes & 0 & 3 & 6 & 10.42 & 11 & 5,102 \\
\# 4+noHB clashes & 0 & 0 & 2 & 4.587 & 4 & 4,682 \\
\end{tabular} 
\caption{CSM statistics over all 1,062,058 predictions.
The z-score of backbones and side chains is the maximum over bond lengths and angles.
}
\label{tab:CSM_statistics}
\end{table}

A negative minimum value of $\ti\ov\approx-0.027\ang$ in Table~\ref{tab:CSM_statistics} means that in at least one CSM prediction all van der Waals balls, excluding 3-hop neighbours, N-O and O-O contacts in potential hydrogen bonds, are separated by at least $0.027\ang$.
\medskip

\begin{figure}[h!]
\includegraphics[height=62mm]{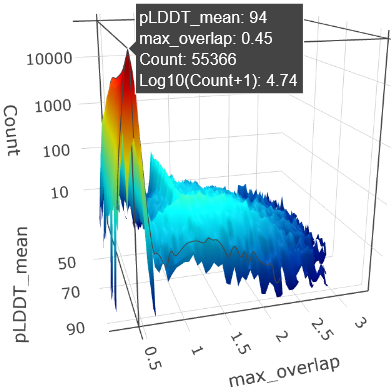}
\includegraphics[height=62mm]{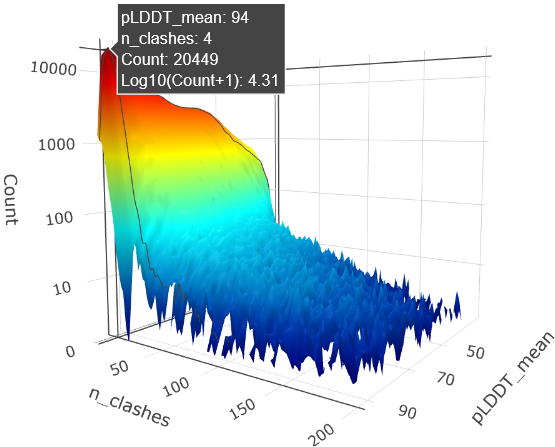}
\caption{
These 3D histograms count CSM entries whose number in every 2D bin of $(x,y)$ is mapped by $\log_{10}(\text{count}+1)$ to the vertical axis.
\textbf{Left}: the mean pLDDT vs the maximum overlap has a peak of more than $65,000$ entries with mean pLDDT$=94$ and the maximum overlap of $\ov\approx 0.45\ang$, bin sizes $2\times 0.05\ang$.
\textbf{Right}: the 3D histogram of the mean pLDDT vs the number of serious atomic clashes shows more than $20,000$ entries with mean pLDDT$=94$ and 4 serious clashes, bin sizes $2\times 2$.
}
\label{fig:CSM_pLDDT-vs-clashes}
\end{figure}

The high peak in Fig.~\ref{fig:CSM_pLDDT-vs-clashes}~(left) implies that most CSM entries have a maximum overlap around $0.5\ang$.
Fig.~\ref{fig:CSM_pLDDT-vs-clashes}~(right) shows that the mean pLDDT has no clear correlation with the number of serious atomic clashes, which is truncated at 200.
\medskip

\begin{figure}[h!]
\includegraphics[height=56mm]{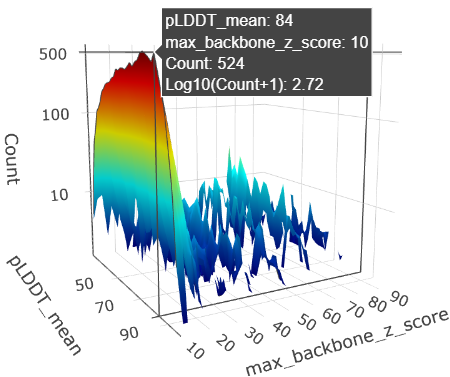}
\includegraphics[height=56mm]{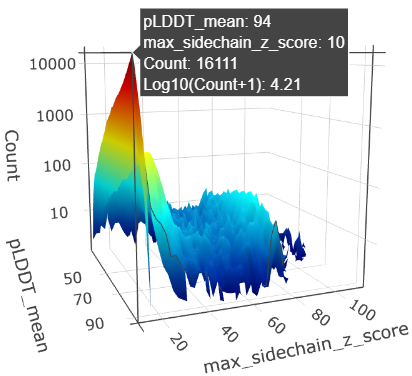}
\caption{
These 3D histograms count CSM entries whose count in every 2D bin $(x,y)$ is mapped by $\log_{10}(\text{count}+1)$ to the vertical axis.
\textbf{Left}: the mean pLDDT vs the maximum z-score of backbones (truncated at 100) has a peak of more than $500$ entries with mean pLDDT$=84$ and z-score $y\approx 10$, bins $2\times 2$.
\textbf{Right}: the mean pLDDT vs the maximum z-score of side chains (truncated at 100) has a peak of more than $16,000$ entries with mean pLDDT$=94$ and z-score $y\approx 10$, bins $2\times 2$.}
\label{fig:CSM_pLDDT-vs-max_z-scores}
\end{figure}

Fig.~\ref{fig:CSM_pLDDT-vs-max_z-scores} shows no correlation between the mean pLDDT and maximum z-scores of outliers in backbones and side chains.
The number of CSM entries with z-scores $z\geq 10$ peaks in Fig.~\ref{fig:CSM_pLDDT-vs-max_z-scores}~(right) for highly confident predictions with mean pLDDT$>90$.  

\subsection{CSM outliers by z-scores of backbone and side chains}
\label{sub:CSM_outliers}

\begin{figure}[h!]
\includegraphics[height=46mm]{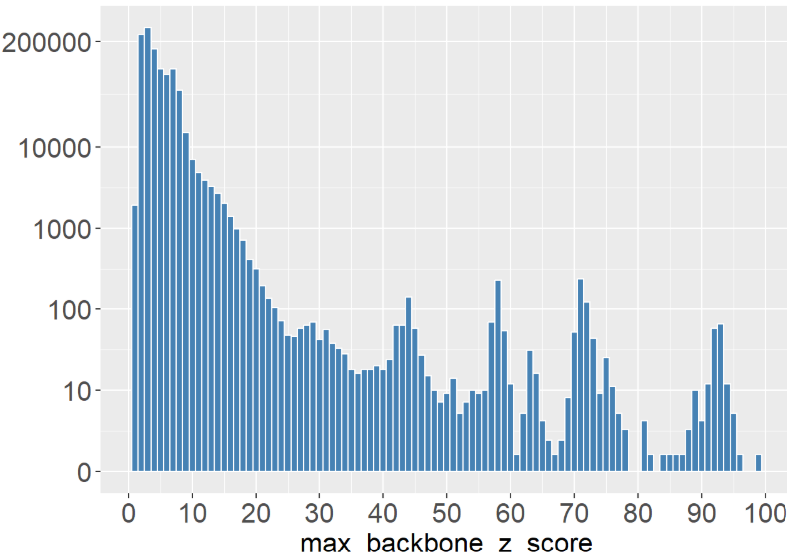}
\includegraphics[height=46mm]{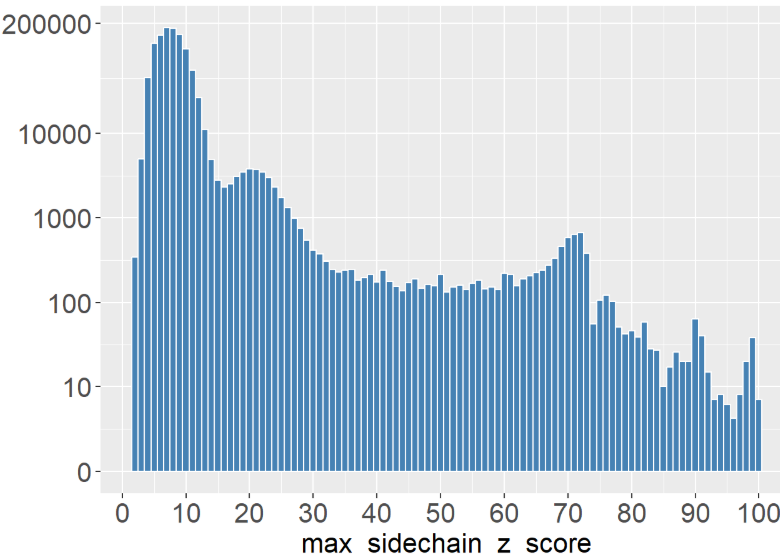}
\caption{
Log-scale histograms of CSM entries with z-scores up to $z\leq 100$, see the full versions in Fig.~\ref{fig:CSM_z-scores}.
\textbf{Left}: backbones.
\textbf{Right}: side chains.}
\label{fig:CSM_z-scores_lt100}
\end{figure}

Fig.~\ref{fig:CSM_z-scores_lt100} shows the histograms counting CSM entries by z-scores of backbones and side chains.
The highest bin in Fig.~\ref{fig:CSM_z-scores_lt100} appears for $z\in[7,8)$.
\medskip

Table~\ref{tab:CSM_max_n_outliers} lists the four entries in the CSM with the largest number of outliers by z-scores of bond lengths and angles in the backbone and side chains.
\medskip

\begin{table}[h!]
\setlength{\tabcolsep}{5pt}
\begin{tabular}{llcrrrr}
\#outliers & CSM id & mean pLDDT  & max z & \#clashes & max $\ov$ & 4+noHB $\ti\ov$  \\
\hline
1,583  & ma-coffe-slac-c104963\_g1\_i1 
& 33.04 & 64.01 & 4,816 & 3.13 $\ang$ & 3.13 $\ang$ \\
1,428 & AF-Q8IFX6-F1 & 37.50 & 91.29 & 5,954 & 3.16 $\ang$ & 3.16 $\ang$ \\
1,212 & AF-Q9BTC0-F1 & 46.14 & 64.55 & 4,701 & 3.00 $\ang$ & 2.96 $\ang$ \\
1,077 & ma-ornl-sphdiv-09209 
& 39.71 & 108.52 & 6,046 & 3.07 $\ang$  & 3.07 $\ang$
\end{tabular} 
\caption{CSM entries with the maximum number of outliers by z-score of bond lengths and angles.}\label{tab:CSM_max_n_outliers}
\end{table}

\begin{figure}[h!]
\includegraphics[height=33mm]{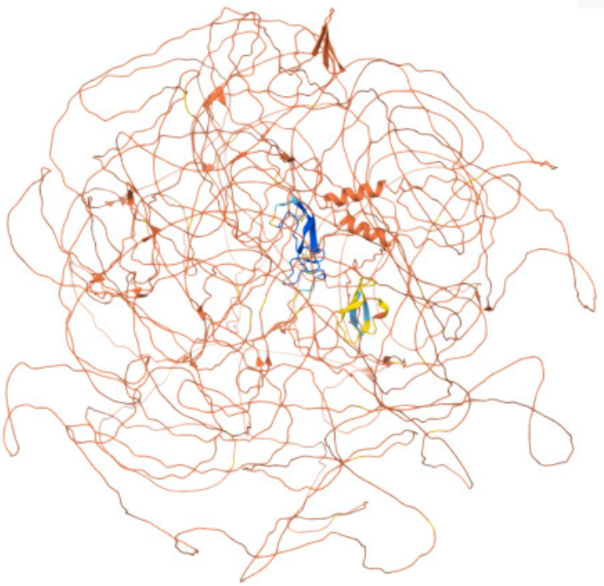}
\includegraphics[height=33mm]{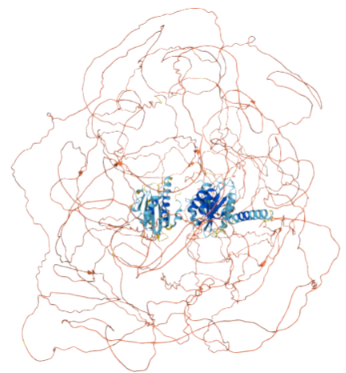}
\includegraphics[height=33mm]{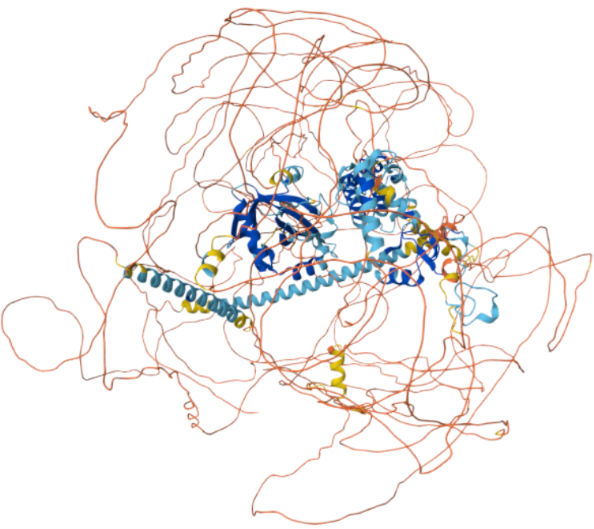}
\includegraphics[height=33mm]{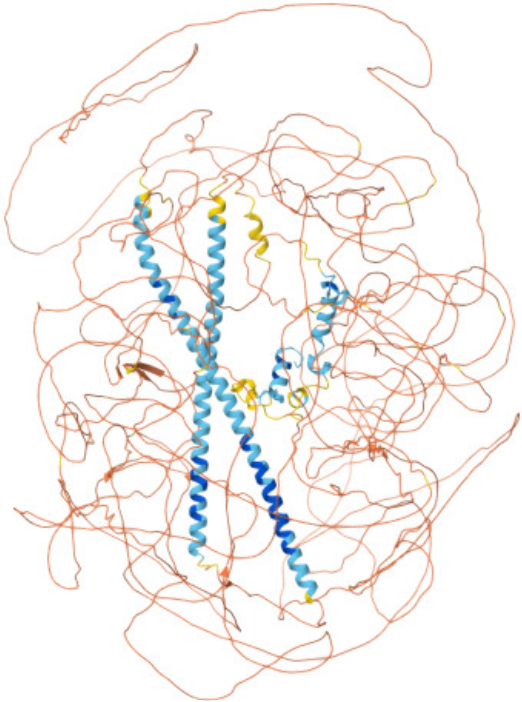}
\caption{
CSM entries with the maximum number of outliers, ordered  as in Table~\ref{tab:CSM_max_n_outliers}.
\textbf{1st}: ma-coffe-slac-c104963\_g1\_i1.
\textbf{2nd}: AF-Q8IFX6-F1.
\textbf{3rd}: AF-Q9BTC0-F1.
\textbf{4th}: ma-ornl-sphdiv-09209.
}
\label{fig:CSM_max_n_outliers}
\end{figure}

For predicted structures, it is very tempting to look only at high-confidence regions with pLDDT$>70$ and call others "disordered".
The unfortunate adjective "disordered" came from crystals that are not perfectly periodic.
In proteins, all main atoms are ordered along a backbone so there is no need to belittle their functionality by calling them "disordered".
A real protein knows nothing about "disorder" and pLDDT but consists of atoms that respect typical distances of interactions.
No single outlier can be ignored because its corrections might affect the whole predicted structure.
\medskip

\begin{figure}[h!]
\includegraphics[height=46mm]{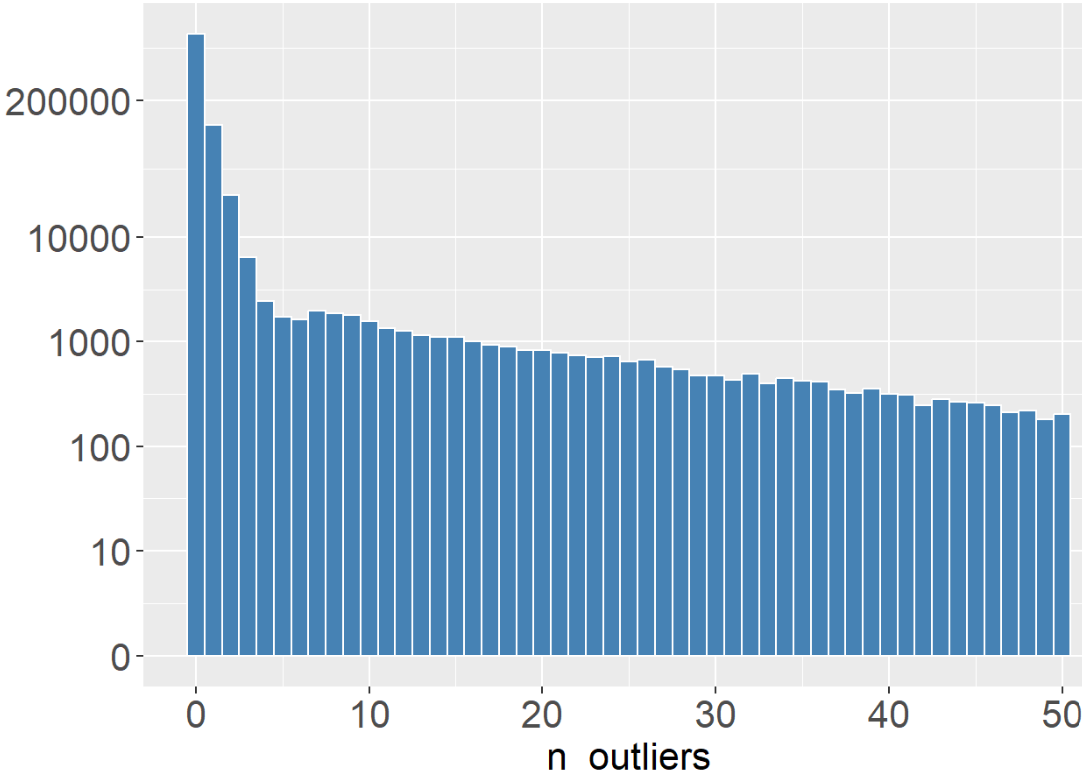}
\includegraphics[height=46mm]{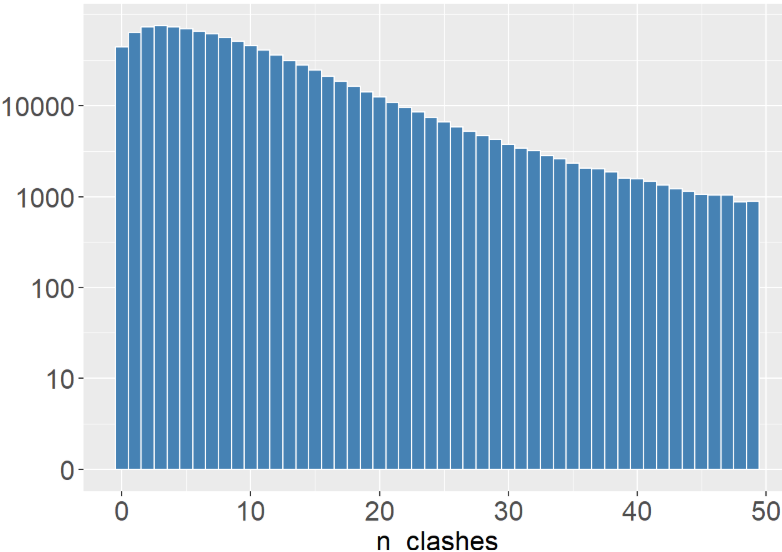}
\caption{
Log-scale histograms of entries in the CSM, truncated up to 50.
\textbf{Left}: counts of outliers by z-score $z\geq 10$, summed over 4 cases: bond lengths and angles in the backbone and side chains.
\textbf{Right}: counts of serious clashes with overlaps $\ov\geq 0.4\ang$.
The full histograms in Fig.~\ref{fig:CSM_outliers_clashes} extend over 1,000.
}
\label{fig:CSM_outliers_clashes50}
\end{figure}

Fig.~\ref{fig:CSM_outliers_clashes50}~(left) counts CSM entries with up to 50 outliers that have z-scores $z\geq 10$.
Fig.~\ref{fig:CSM_outliers_clashes50}~(right) counts CSM entries with up to 50 serious clashes. 
\medskip

Table~\ref{tab:CSM_backbone_length_max_z} lists the top outliers by z-score of bond lengths in backbones.
Here, the entry ma-coffe-slac-c104506\_g5\_i1 contributies four outliers, and the entries ma-ornl-sphdiv-13831 and AF-Q08E13-F1 contribute two outliers each.  

\begin{table}[h!]
\setlength{\tabcolsep}{4.5pt}
\begin{tabular}{lrl|ll|ll}
max z & pLDDT & CSM id, chain & residue 1  & residue 2 & atom 1 & atom 2\\
\hline
597.6 & 50.55 & ma-coffe-slac-c104506\_g5\_i1, A & GLY, 1168 & PRO, 1169 & C, 7705 & N, 7707 \\
550.9 & 61.77 & ma-bak-cepc-0528, B & PHE, 141 & PRO, 142 & C, 4881 & N, 4890 \\
357.6 & 40.55 & ma-coffe-slac-c104506\_g5\_i1, A & ALA, 1167 & GLY, 1168 & C, 7700 & N, 7703 \\
270.3 & 40.93 & ma-ornl-sphdiv-13831, A & GLU, 884 & GLU, 884 & CA, 6811 & C, 6812 \\
256.4 & 40.55 & ma-coffe-slac-c104506\_g5\_i1, A & GLY, 1165 & PRO, 1166 & C, 7689 & N, 7691 \\
231.5 & 40.93 & ma-ornl-sphdiv-13831, A & GLU, 884 & GLY, 885 & C, 6812 & N, 6819 \\
162.0 & 40.55 & ma-coffe-slac-c104506\_g5\_i1, A & PRO, 1169 & ALA, 1170 & C, 7709 & N, 7714 \\
160.9 & 63.74 & AF-Q08E13-F1, A & PRO, 642 & ALA, 643 & C, 5048 & N, 5053 \\
146.2 & 63.74 & AF-Q08E13-F1, A & PHE, 644 & ASN, 645 & C, 5060 & N, 5069 
\end{tabular} 
\caption{CSM entries in Fig.~\ref{fig:CSM_backbone_length_max_z} with the largest z-scores of bond lengths in backbones.
The pLDDT column shows mean values.
Fig.~\ref{fig:CSM_backbone_length_max_z_CIFs} confirms too-large distances by mmCIF screenshots.
}
\label{tab:CSM_backbone_length_max_z}
\end{table}

\begin{figure}[h!]
\includegraphics[height=37mm]{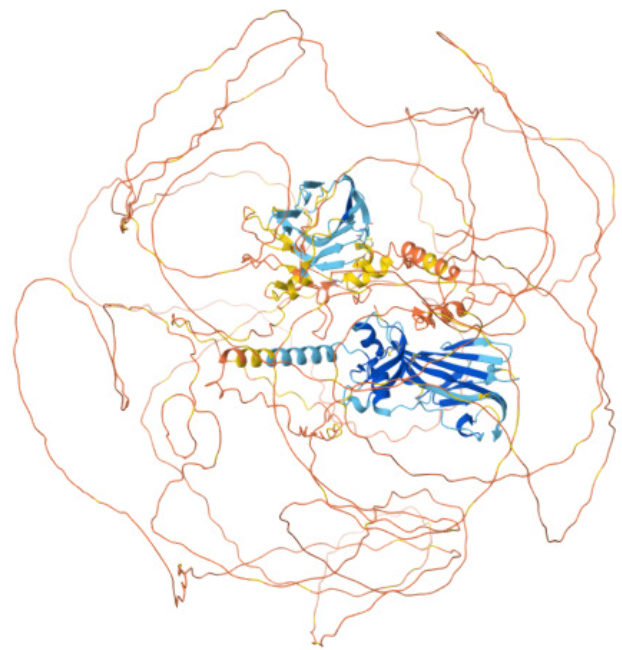}
\includegraphics[height=37mm]{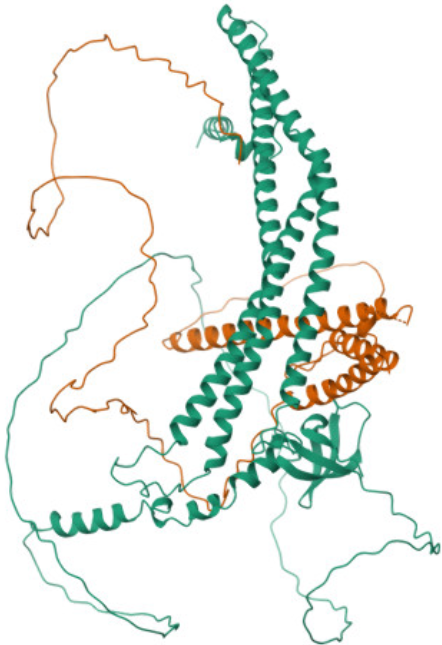}
\includegraphics[height=37mm]{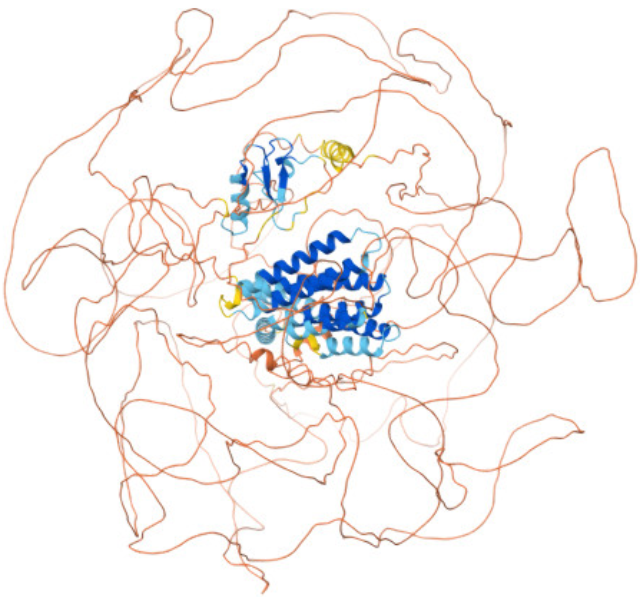}
\includegraphics[height=37mm]{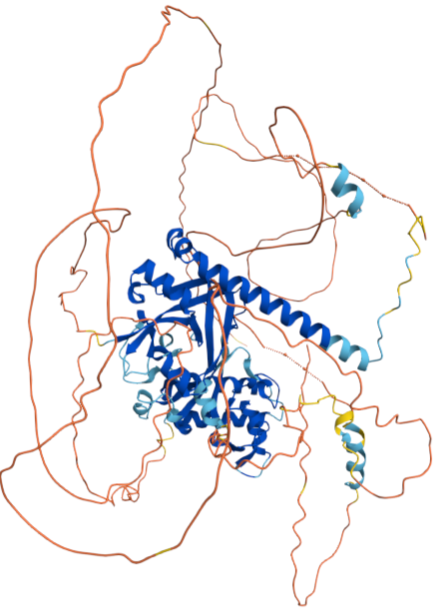}
\caption{CSM entries from Table~\ref{tab:CSM_backbone_length_max_z} with the largest z-scores $\MBZ[G]$.
\textbf{1st}: ma-coffe-slac-c104506\_g5\_i1.
\textbf{2nd}: ma-bak-cepc-0528.
\textbf{3rd}: ma-ornl-sphdiv-13831.
\textbf{4th}: AF-Q08E13-F1.
}
\label{fig:CSM_backbone_length_max_z}
\end{figure}

\subsection{CSM predictions with the smallest maximum overlaps}
\label{sub:CSM_smallest_max_overlaps}

Table~\ref{tab:CSM_smallest_max_overlaps} lists the best predictions by the smallest value of the maximum overlap $\ov[G]$ from Definition~\ref{dfn:overlap_clashes}.
\medskip

\begin{table}[h!]
\begin{tabular}{llllrcr}
max $\ov$ & max $\ov_{4+}$ & 4+noHB $\ti\ov$ & CSM id & \#residues & mean pLDDT  & max z  \\
\hline
0.26 $\ang$ & 0.24 $\ang$ & 0.24 $\ang$ & AF-P83189-F1 & 24 & 91.04 & 3.24 \\
0.28 $\ang$ & 0.21 $\ang$ & 0.21 $\ang$ & AF-P81336-F1 & 19 & 81.79 & 3.88 \\
0.29 $\ang$ & 0.22 $\ang$ & 0.22 $\ang$ & AF-P41147-F1 & 16 & 93.67 & 2.42  \\
0.29 $\ang$ & 0.23 $\ang$ & 0.15 $\ang$ & AF-C0HJF8-F1 & 18 & 66.86 & 3.28 \\
0.29 $\ang$ & 0.24 $\ang$ & 0.23 $\ang$ & AF-P41601-F1 & 30 & 94.21 & 3.09 \\
0.30 $\ang$ & 0.24 $\ang$ & 0.24 $\ang$ & AF-P82043-F1 & 17 & 92.28 & 2.46 \\
0.31 $\ang$ & 0.23 $\ang$ & 0.23 $\ang$ & AF-P83215-F1 & 24 & 75.46 & 4.70 \\
0.31 $\ang$ & 0.23 $\ang$ & 0.23 $\ang$ & AF-A0A0G2JH15-F1 & 20 & 84.63 & 3.64 \\
0.32 $\ang$ & 0.23 $\ang$ & 0.23 $\ang$ & AF-P81247-F1 & 20 & 87.04 & 3.49 \\
0.33 $\ang$ & 0.22 $\ang$ & 0.22 $\ang$ & AF-P10521-F1 & 17 & 85.27 & 3.60 \\
\end{tabular} 
\caption{Top 10 CSM entries with the smallest values of the maximum overlap $\ov[G]$, see Fig.~\ref{fig:CSM_smallest_max_overlaps}. 
}
\label{tab:CSM_smallest_max_overlaps}
\end{table}

\newcommand{\hsmallmaxoverlap}{52mm}
\begin{figure}[h!]
\includegraphics[height=\hsmallmaxoverlap]{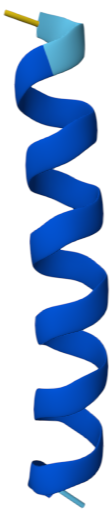}
\includegraphics[height=\hsmallmaxoverlap]{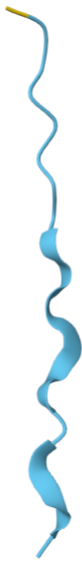}
\includegraphics[height=\hsmallmaxoverlap]{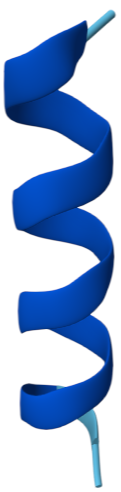}
\includegraphics[height=\hsmallmaxoverlap]{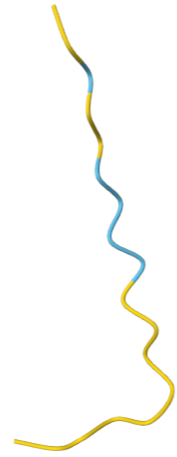}
\includegraphics[height=\hsmallmaxoverlap]{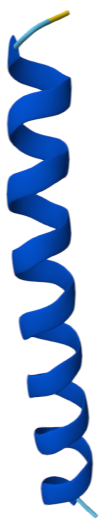}
\includegraphics[height=\hsmallmaxoverlap]{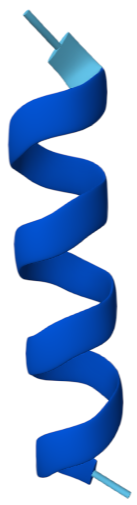}
\includegraphics[height=\hsmallmaxoverlap]{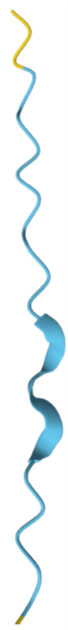}
\includegraphics[height=\hsmallmaxoverlap]{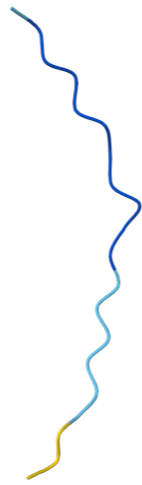}
\includegraphics[height=\hsmallmaxoverlap]{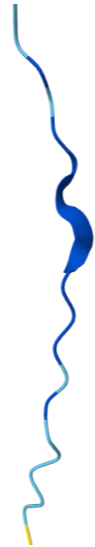}
\includegraphics[height=\hsmallmaxoverlap]{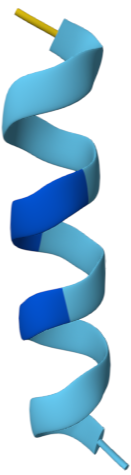}
\caption{Top 10 CSM entries with the smallest values of maximum overlap $\ov[G]\geq 0.23\ang$ in Table~\ref{tab:CSM_smallest_max_overlaps} have at most 30 residues.
\textbf{1st}: AF-P83189-F1.
\textbf{2nd}: AF-P81336-F1.
\textbf{3rd}: AF-P41147-F1.
\textbf{4th}: AF-AF-C0HJF8-F1.
\textbf{5th}: AF-P41601-F1.
\textbf{6th}: AF-P82043-F1.
\textbf{7th}: AF-P83215-F1.
\textbf{8th}: AF-A0A0G2JH15-F1.
\textbf{9th}: AF-P81247-F1.
\textbf{10th}: AF-P10521-F1.
}
\label{fig:CSM_smallest_max_overlaps}
\end{figure}

Proteins live in aqueous solutions, and surrounding water molecules are keen to form hydrogen bonds with amino acids and hence easily overwhelm weak hydrogen bonds between amino acid residues.
Indeed,
``for a protein structure to persist in water, its electrostatic bonds must be shielded from water attack'', see \cite[section 8.1.2]{scott2017mathematical} and references there.
That is why single or long $\al$-helices are unexpected in proteins.
\medskip

\begin{figure}[h!]
\includegraphics[width=\textwidth]{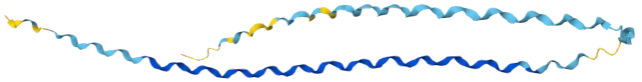}
\includegraphics[width=\textwidth]{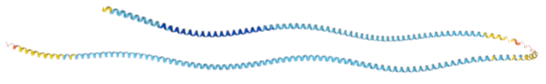}
\caption{
Too-long single helices in the CSM.
\textbf{Top}: AF-A0AAF5DM03-F1.
\textbf{Bottom}: AF-Q4CL51-F1.}
\label{fig:CSM_long_helices}
\end{figure}

\begin{figure}[h!]
\includegraphics[width=\textwidth]{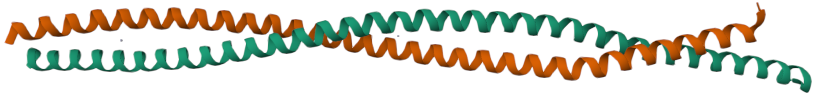}
\includegraphics[width=\textwidth]{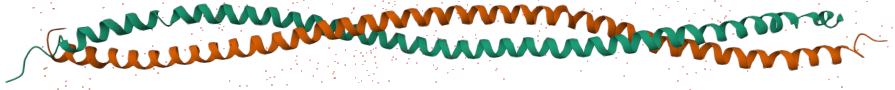}
\caption{
Rare fibrous proteins in the PDB.
\textbf{Top}: 2fxm, 129 residues in each chain.
\textbf{Bottom}: 2b9c, 147 residues in each chain.
Small red dots represent water molecules, as expected in real life \cite{wlodawer2024waterless}.}
\label{fig:PDB_long_helices}
\end{figure}

The rare exceptions are fibrous proteins that contain at least two chains wrapping around each other.
Hence, predicting a single long helix, as in Fig.~\ref{fig:CSM_long_helices}, is still unrealistic.
Small red dots in Fig.~\ref{fig:PDB_long_helices} are oxygen atoms from water molecules around fibrous proteins.
In comparison with GNoME predictions in \cite[Fig.~6]{widdowson2026necessary}, AlphaFold2 just did not add water, likely due to the training on unexpected examples in \cite{wlodawer2024waterless}.
\medskip

Since $\al$-helices are stabilised by hydrogen bonds, they are usually short, fewer than 40 residues, not long as in Fig.~\ref{fig:CSM_long_helices}.
MolProbity defines \emph{outliers} as follows: ``bond lengths and bond angles that differ from the expected values by more than $4\sigma$ are considered outliers'' \cite{MolProbity2026validation}, which means maximum $z\geq 4$.
Of 1,062,058 predictions, $6,822\approx 0.64\%$ have no outliers ($z<4$) and no serious clashes ($\ov<0.4\ang$), see Table~\ref{tab:CSM_z_bounds}.
\medskip

\begin{table}[h!]
\setlength{\tabcolsep}{5pt}
\renewcommand{\arraystretch}{1.3}
\begin{tabular}{l|rrrrrrrr} 
upper bound of z
& $z<3$ & $z<4$ & $z<5$ & $z<6$ & $z<7$ & $z<8$ & $z<9$ & $z<10$  \\
\hline
CSM \#entries 
& 1,286 & 16,758 & 99,272 & 219,854 & 379,367 & 569,881 & 741,353 & 869,544 \\
CSM rate, \% 
& 0.12 & 1.58 & 9.35 & 20.70 & 35.72 & 53.66 & 69.80 & 81.87 \\
\hline
\#entries $|\,\ti\ov<0.4$
& 1,174 & 11,176 & 48,845 & 92,320 & 139,011 &
185,137 & 220,546 & 243,820 \\
CSM rate, \% 
& 0.11 & 1.05 & 4.60 & 8.69 & 13.09 & 17.43 & 20.77 & 22.96 \\
\hline
\#entries $|\,\ov_{4+}<0.4$
& 1,082 & 7,977 & 26,654 & 40,888 & 49,967 & 55,538 & 57,821 & 58,766  \\
CSM rate, \% 
& 0.10 & 0.75 & 2.51 & 3.85 & 4.70 & 5.23 & 5.44 & 5.53 \\
\hline
\#entries $|\,\ov<0.4$
& 999 & 6,822 & 21,308 & 31,294 & 37,248 & 40,898 & 42,410 & 43,044  \\
CSM rate, \%
& 0.09 & 0.64 & 2.01 & 2.95 & 3.51 & 3.85 & 3.99 & 4.05 
\end{tabular} 
\caption{The first two rows count all CSM entries with a maximum z-score below a fixed bound $z=3,\dots,10$.
The next rows count CSM entries with extra restrictions of no serious clashes, e.g. with a maximum overlap $\ov[G]<0.4\ang$.
All rates are in percents relative to the full CSM size of 1,062,058.
}
\label{tab:CSM_z_bounds}
\end{table}

Practically useful proteins for targeted drug design start with about 100 residues.
One of the smallest is HIV (human immunodeficiency virus) protease, with two chains of 99 residues each, see 1tw7 and 2nxd in the PDB.
Table~\ref{tab:CSM_99+_z_bounds} counts such drug-relevant predictions within the subset CSM$\{99+\}$ of 962,413 chains that have 99+ residues 
\medskip

\begin{table}[h!]
\setlength{\tabcolsep}{4.5pt}
\renewcommand{\arraystretch}{1.3}
\begin{tabular}{l|rrrrrrrr} 
upper bound of z 
& $z<3$ & $z<4$ & $z<5$ & $z<6$ & $z<7$ & $z<8$ & $z<9$ & $z<10$  \\
\hline
CSM$\{99+\}$ \#entries 
& 31 & 4,154 & 53,411 & 152,730 & 301,566 & 486,768 & 655,769 & 782,595 \\
CSM$\{99+\}$ rate, \% 
& 0.003 & 0.432 & 5.550 & 15.869 & 31.334 & 50.578 & 68.138 & 81.316 \\
\hline
\#entries $|\,\ti\ov<0.4$
& 21 & 2,208 & 21,264 & 53,120 & 94,091 & 137,323 &171,451 & 194,173 \\
CSM$\{99+\}$ rate, \% 
& 0.002 & 0.229 & 2.209 & 5.519 & 9.777 & 14.269 & 17.815 & 20.176 \\
\hline
\#entries $|\,\ov_{4+}<0.4$
& 8 & 871 & 7,246 & 14,877 & 21,212 & 25,469 & 27,292 & 28,055 \\
CSM$\{99+\}$ rate, \% 
& 0.001 & 0.091 & 0.753 & 1.546 & 2.204 & 2.646 & 2.836 & 2.915 \\
\hline
\#entries $|\,\ov<0.4$
& 8 & 708 & 5,307 & 10,329 & 14,236 & 16,879 & 18,036 & 18,537 \\
CSM$\{99+\}$ rate, \% 
& 0.001 & 0.074 & 0.551 & 1.073 & 1.479 & 1.754 & 1.874 & 1.926 \\
\end{tabular} 
\caption{The analogue of Table~\ref{tab:CSM_z_bounds} for the subset CSM$\{99+\}$ of all 962,413 predictions that have at least 99 residues, as the shortest protein (HIV protease) important for drug design. 
}
\label{tab:CSM_99+_z_bounds}
\end{table}

Table~\ref{tab:CSM_99+residues_zlt3} and Fig.~\ref{fig:CSM_99+residues_zlt3} show the 8 predictions with all overlaps under $0.4\ang$ and all z-scores under 3, rounded to 2 digits.
\medskip

\begin{table}[h!]
\setlength{\tabcolsep}{5.5pt}
\begin{tabular}{llrcccr}
\#residues & CSM id & mean pLDDT & max $\ov$ & max $\ov_{4+}$ & 4+noHB $\ti\ov$ & max z  \\
\hline
130 & AF-P0CY22-F1 & 74.59 & 0.38 $\ang$ & 0.38 $\ang$ & 0.38 $\ang$ & 2.98 \\
128 & AF-C0P1A7-F1 & 62.21 & 0.32 $\ang$ & 0.29 $\ang$ & 0.26 $\ang$ & 2.61 \\
121 & AF-O99978-F1 & 90.24 & 0.40 $\ang$ & 0.40 $\ang$ & 0.37 $\ang$ & 3.00 \\
110 & AF-P17477-F1 & 70.54 & 0.36 $\ang$ & 0.36 $\ang$ & 0.36 $\ang$ & 2.93 \\
104 & AF-Q57676-F1 & 95.48 & 0.38 $\ang$ & 0.38 $\ang$ & 0.30 $\ang$ & 2.76 \\
103 & ma-ornl-sphdiv-15053 & 79.93 & 0.35 $\ang$ & 0.34 $\ang$ & 0.34 $\ang$ & 2.89 \\
102 & AF-Q31RK3-F1 & 96.38 & 0.40 $\ang$ & 0.38 $\ang$ & 0.36 $\ang$ & 2.80 \\
100 & AF-Q0P9H7-F1 & 90.87 & 0.39 $\ang$ & 0.39 $\ang$ & 0.33 $\ang$ & 2.93 \\
\end{tabular} 
\caption{All 8 CSM predictions  in Table~\ref{tab:CSM_99+_z_bounds}, with 99+ residues, no serious clashes and all z-scores below 3, see Fig.~\ref{fig:CSM_99+residues_zlt3}. }
\label{tab:CSM_99+residues_zlt3}
\end{table}

\newcommand{\csmsmallz}{28mm}
\begin{figure}[h!]
\includegraphics[height=\csmsmallz]{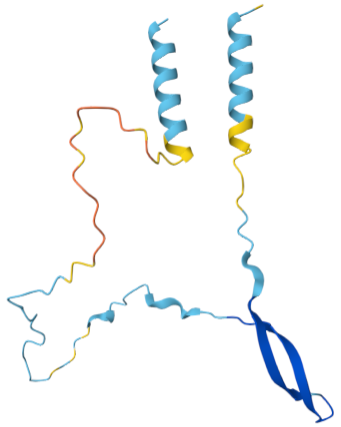}
\includegraphics[height=\csmsmallz]{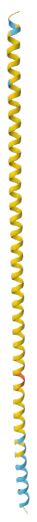}
\includegraphics[height=\csmsmallz]{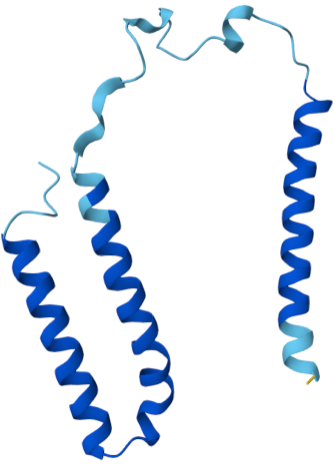}
\includegraphics[height=\csmsmallz]{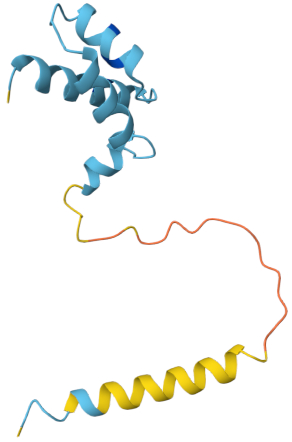}
\includegraphics[height=\csmsmallz]{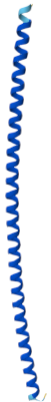}
\includegraphics[height=\csmsmallz]{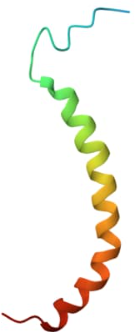}
\includegraphics[height=\csmsmallz]{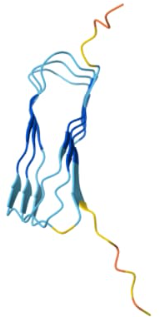}
\includegraphics[height=\csmsmallz]{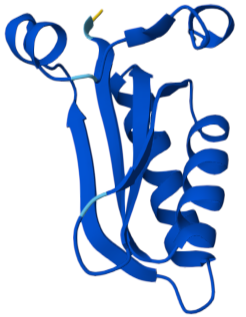}
\includegraphics[height=\csmsmallz]{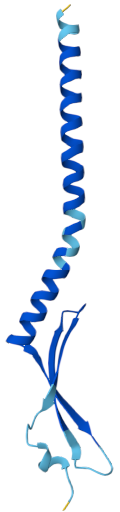}
\caption{All 8 CSM predictions that have 99+ residues, no serious clashes and all z-scores below 3 in Table~\ref{tab:CSM_99+_z_bounds}.
\textbf{1st}: AF-P0CY22-F1.
\textbf{2nd}: AF-C0P1A7-F1.
\textbf{3rd}: AF-O99978-F1.
\textbf{4th}: AF-P17477-F1.
\textbf{5th}: AF-Q57676-F1 shares residues 3-46 with 2k6i (\textbf{6th} image) in the PDB.
\textbf{7th}: ma-ornl-sphdiv-15053.
\textbf{8th}: AF-Q31RK3-F1.
\textbf{9th}: AF-Q0P9H7-F1.
}
\label{fig:CSM_99+residues_zlt3}
\end{figure}

The majority of CSM predictions have no (sub)sequences in the PDB structures. 
Fig.~\ref{fig:CSM_99+residues_zlt3} gives a rare opportunity to compare AF-Q57676-F1 (an almost straight coil of 104 residues in the 5th image) and the experimental structure of residues 3-46 in th PDB entry 2k6i (a shorter curved helix the 6th image). 
The most realistic prediction, with the highest mean pLDDT of 96.38, in Fig.~\ref{fig:CSM_99+residues_zlt3} is probably the 8th (next the the last) image, though this AF-Q31RK3-F1 still has an overlap rounded to $0.40\ang$.
\medskip

\begin{figure}[h!]
\includegraphics[height=45mm]{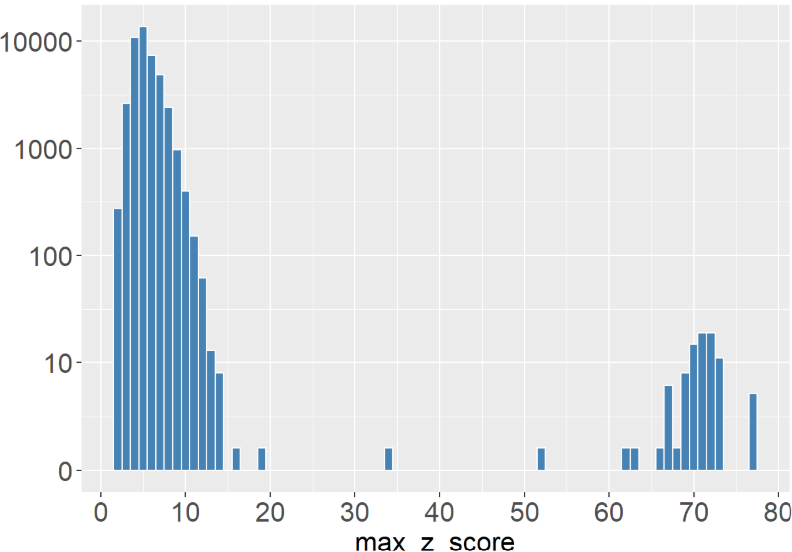}
\includegraphics[height=45mm]{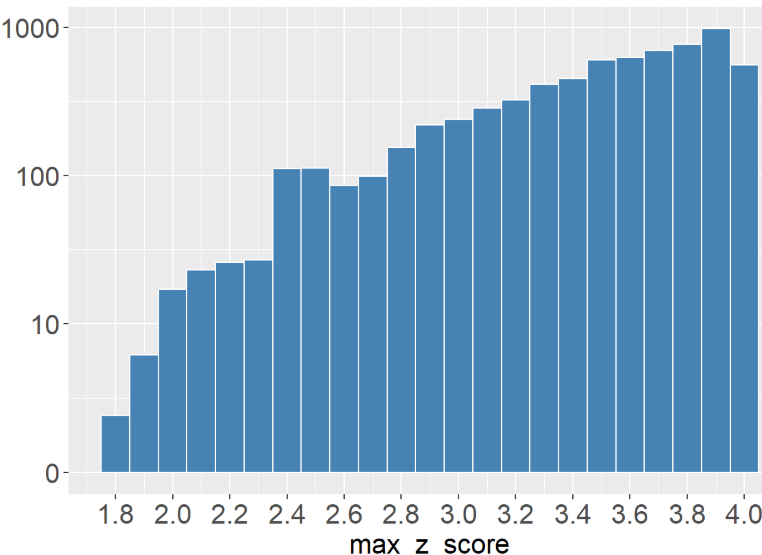}
\caption{The histogram of z-scores of CSM entries that have no serious clashes, i.e. their maximum overlap $\ov[G]<0.4\ang$, truncated to $z<4$ on the right. }
\label{fig:CSM_overlap_lt04_z-scores}
\end{figure}

Fig.~\ref{fig:CSM_overlap_lt04_z-scores} shows the histograms by z-scores of CSM entries without serious clashes.
\medskip

\begin{figure}[h!]
\includegraphics[height=47mm]{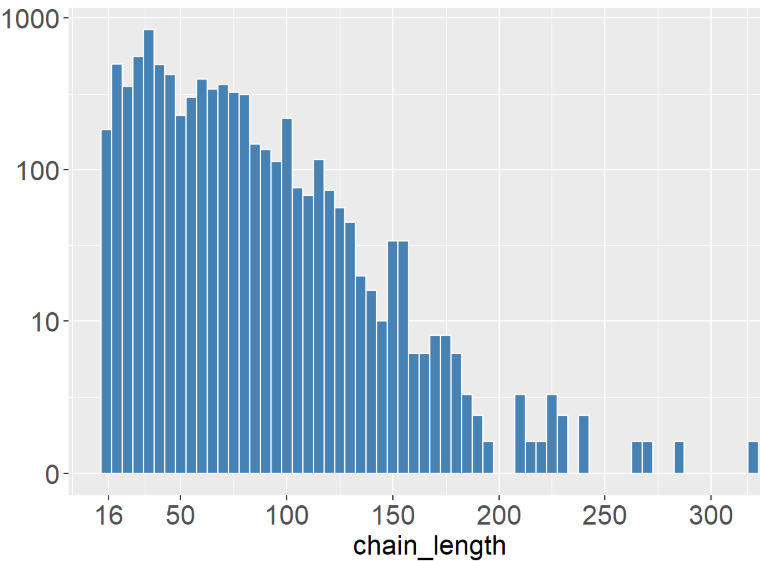}
\includegraphics[height=47mm]{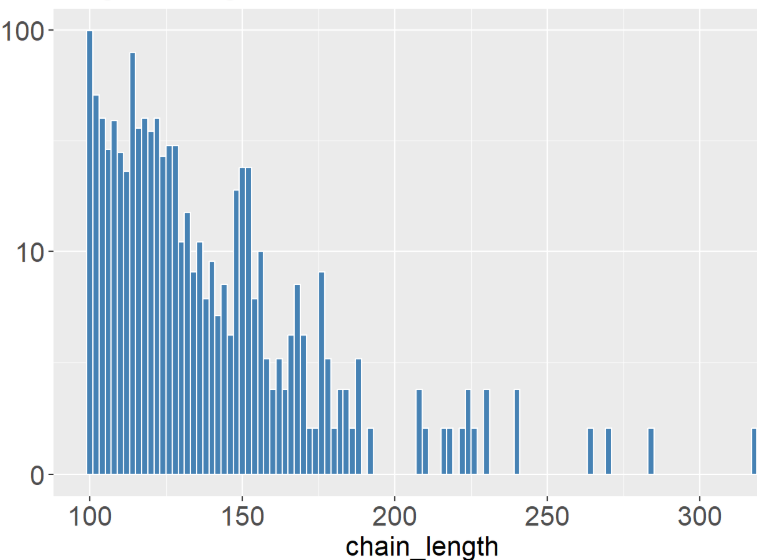}
\caption{The histogram of chain lengths of CSM predictions with no outliers and no serious clashes.
\textbf{Left}: 6,822 predictions of all chain lengths.
\textbf{Right}: only 708 predictions have at least 99 residues.}
\label{fig:CSM_overlap_lt04_zlt4_lengths}
\end{figure}

Fig.~\ref{fig:CSM_overlap_lt04_zlt4_lengths} shows that most CSM predictions with no outliers and no serious clashes have chain lengths below 99.
\medskip

However, the majority (962,413) of 1,062,058 predictions in the CSM have at least 99 residues.
Hence, among all CSM entries containing 99 or more residues, only $850\approx 0.088\%$ predictions have no outliers ($z<4$) and no serious clashes ($\ov<0.4\ang$).
\medskip

Table~\ref{tab:CSM_99+residues_zlt4} lists the 10 predictions that have at least 99 residues, no outliers and the smallest value of the maximum overlap $\ov[G]\geq 0.29\ang$, close to the $0.4\ang$ threshold.

\begin{table}[h!]
\setlength{\tabcolsep}{5.5pt}
\begin{tabular}{llrcccr}
\#residues & CSM id & mean pLDDT & max $\ov$ & max $\ov_{4+}$ & 4+noHB $\ti\ov$ & max z  \\
\hline
285 & AF-A0A0P0VWJ1-F1 & 38.68 & 0.29 $\ang$ & 0.26 $\ang$ & 0.26 $\ang$ & 3.68 \\
240 & AF-A0A4E9EXI5-F1 & 72.33 & 0.33 $\ang$ & 0.31 $\ang$ & 0.30 $\ang$ & 3.39 \\
128 & AF-C0P1A7-F1 & 62.21 & 0.32 $\ang$ & 0.29 $\ang$ & 0.26 $\ang$ & 2.61 \\
123 & AF-A0A0R0GMG2-F1 & 83.13 & 0.37 $\ang$ & 0.32 $\ang$ & 0.29 $\ang$ & 3.79 \\
120 & AF-K7MMR4-F1 & 89.97 & 0.36 $\ang$ & 0.29 $\ang$ & 0.27 $\ang$ & 3.94 \\
117 & AF-P69236-F1 & 90.75 & 0.32 $\ang$ & 0.33 $\ang$ & 0.32 $\ang$ & 3.71 \\
108 & AF-Q52480-F1 & 61.23 & 0.36 $\ang$ &  0.32 $\ang$ & 0.28 $\ang$ & 3.93 \\
103 & AF-Q8XNY9-F1 & 87.17 & 0.35 $\ang$ & 0.31 $\ang$ & 0.31 $\ang$ & 3.76 \\
100 & AF-A0A0N4UM55-F1 & 55.52 & 0.40 $\ang$ & 0.32 $\ang$ & 0.28 $\ang$ & 3.98 \\
100 & AF-Q8YQ90-F1 & 89.07 & 0.33 $\ang$ & 0.30 $\ang$ &  0.30 $\ang$ & 3.29
\end{tabular} 
\caption{The top 10 CSM predictions that have 99+ residues, no outliers and the smallest values of the maximum overlap $\ov[G]$, see Definition~\ref{dfn:overlap_clashes} and Fig.~\ref{fig:CSM_99+residues_zlt4}. }
\label{tab:CSM_99+residues_zlt4}
\end{table}

The CSM prediction AF-C0P1A7-F1 from the 3rd row in Table~\ref{tab:CSM_99+residues_zlt4} appeared earlier in Fig.~\ref{fig:CSM_99+residues_zlt3}~(2nd).
All other CSM predictions from Table~\ref{tab:CSM_99+residues_zlt4} are shown in Fig.~\ref{fig:CSM_99+residues_zlt4}.

\newcommand{\csmnoutlierslong}{46mm}
\begin{figure}[h!]
\includegraphics[height=\csmnoutlierslong]{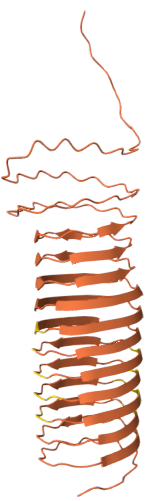}
\includegraphics[height=\csmnoutlierslong]{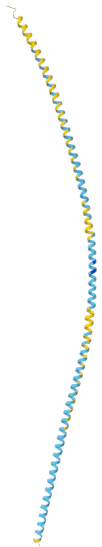}
\includegraphics[height=\csmnoutlierslong]{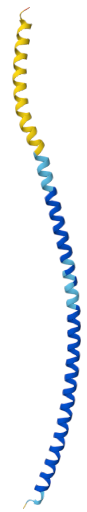}
\includegraphics[height=\csmnoutlierslong]{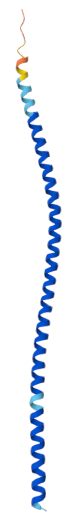}
\includegraphics[height=\csmnoutlierslong]{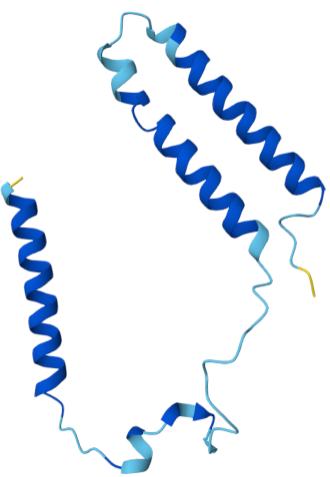}
\includegraphics[height=\csmnoutlierslong]{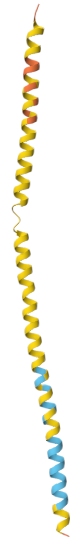}
\includegraphics[height=\csmnoutlierslong]{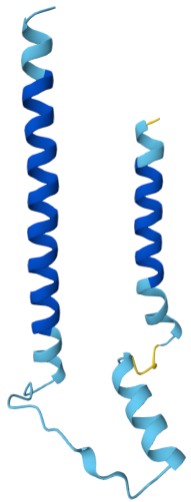}
\includegraphics[height=\csmnoutlierslong]{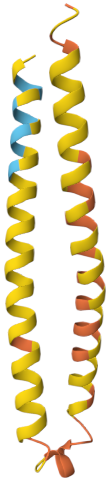}
\includegraphics[height=\csmnoutlierslong]{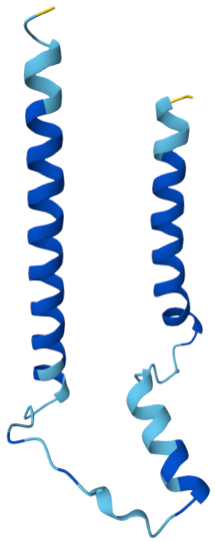}
\caption{The top 10 CSM entries that have 99+ residues, no outliers and the smallest values of the maximum overlap $\ov[G]$ in Table~\ref{tab:CSM_99+residues_zlt4}.
\textbf{1st}: AF-A0A0P0VWJ1-F1.
\textbf{2nd}: AF-A0A4E9EXI5-F1.
\textbf{3rd}: AF-A0A0R0GMG2-F1.
\textbf{4th}: AF-K7MMR4-F1.
\textbf{5th}: AF-P69236-F1.
\textbf{6th}: AF-Q52480-F1.
\textbf{7th}: AF-Q8XNY9-F1.
\textbf{8th}: AF-A0A0N4UM55-F1.
\textbf{9th}: AF-Q8YQ90-F1.
}
\label{fig:CSM_99+residues_zlt4}
\end{figure}

\subsection{CSM entries with the largest overlaps in serious clashes}
\label{sub:CSM_largest_overlaps}

\begin{figure}[h!]
\includegraphics[height=46mm]{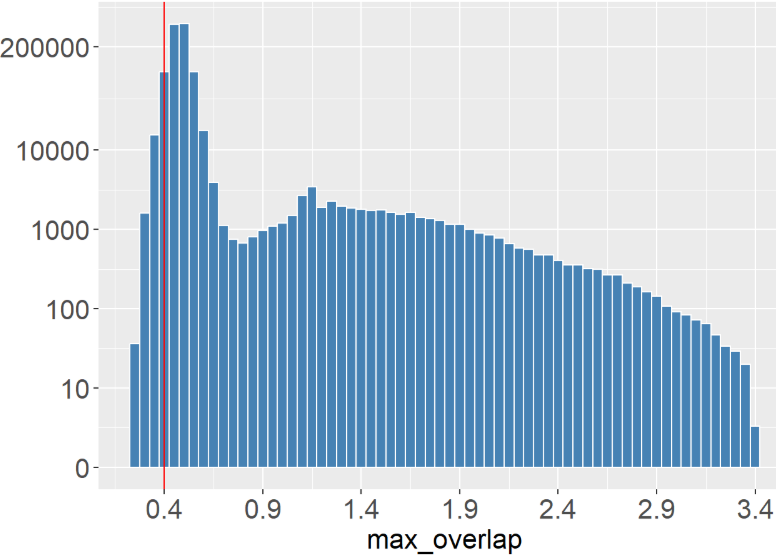}
\includegraphics[height=46mm]{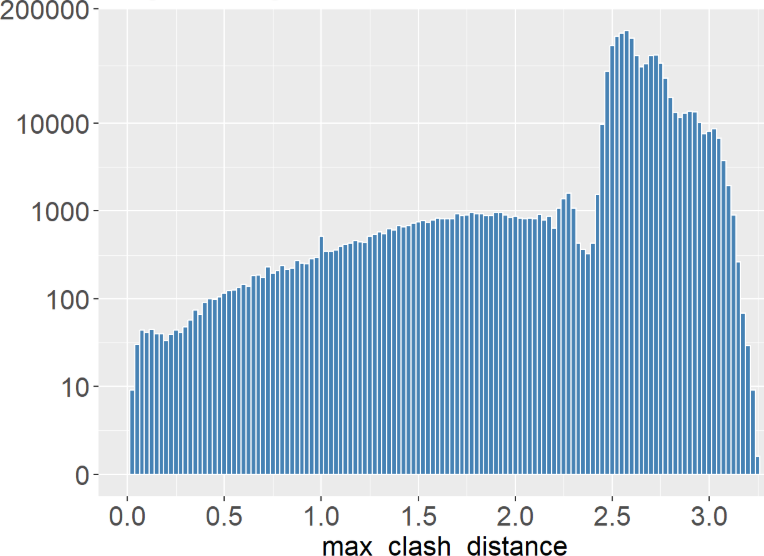}
\caption{
Log-scale histograms of entries in the CSM, the units are Angstroms on the horizontal axis.
\textbf{Left}: maximum overlaps $\ov[G]\geq 0.4 \ang$ in serious clashes, with a red line at the $0.4\ang$ threshold. 
\textbf{Right}: distances between atomic centres in serious clashes, yes: going down to almost 0, see Table~\ref{tab:CSM_smallest_distances}. 
}
\label{fig:CSM_max_overlaps_distances}
\end{figure}

Fig.~\ref{fig:CSM_max_overlaps_distances} shows the histogram of maximum overlaps $\ov[G]$ and the histogram of the corresponding inter-atomic distances, which go down to 0 in these serious clashes. 
\medskip

Table~\ref{tab:CSM_largest_overlaps} lists the CSM entries with the largest overlap $\ov[G]$ from Definition~\ref{dfn:overlap_clashes}.
\medskip

\begin{table}[h!]
\setlength{\tabcolsep}{5pt}
\begin{tabular}{ll|ll|crr}
max overlap & CSM id
& atom 1 & atom 2
& max z & \#clashes & pLDDT \\
\hline
3.392 $\ang$ & AF-A0A8I6A2I2-F1 & SG, 2465 & CG, 6757 & 34.7 & 2315 & 41.1 \\
3.386 $\ang$ & ma-coffe-slac-c113578\_g1\_i1
& SD, 86 & CG, 247 & 68.9 & 233 &  38.2 \\ 
3.385 $\ang$ & AF-P21783-F1 & CA, 7174 & SD, 16869  & 71.9 & 5207 & 60.1 \\
3.372 $\ang$ & AF-Q8ILP9-F1 & SD, 7 & CG2, 2605 & 26.0 & 2580 & 50.5 \\ 
3.369 $\ang$ & ma-bak-cepc-1019 & CA, 6356 & CA, 6367 & 48.9 & 2144 & 61.8
\end{tabular} 
\caption{Entries in the CSM with the largest overlaps in serious clashes, where atoms are identified by their indices in lines ``ATOM ...'' within mmCIFs.
The column pLDDT contains mean values.}
\label{tab:CSM_largest_overlaps}
\end{table}

\begin{figure}[h!]
\includegraphics[height=26mm]{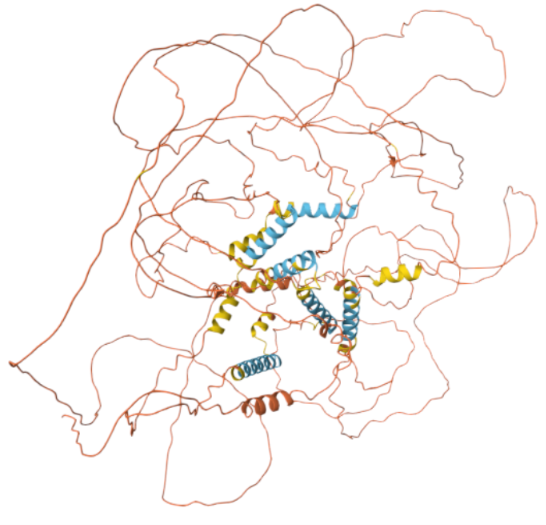}
\includegraphics[height=26mm]{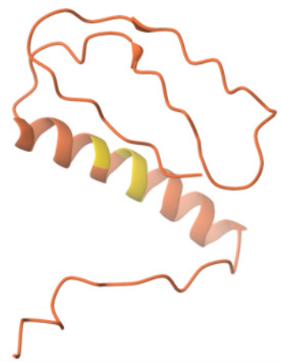}
\includegraphics[height=26mm]{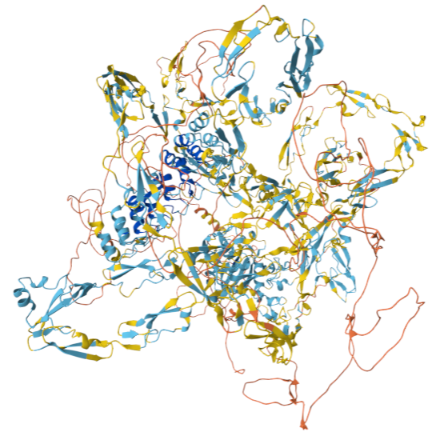}
\includegraphics[height=26mm]{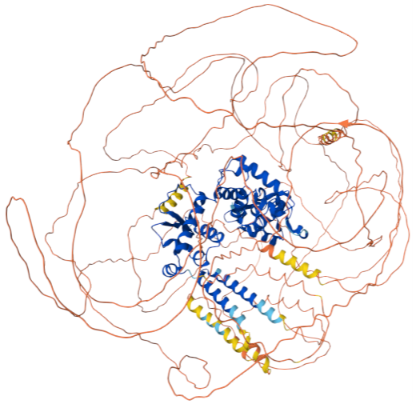}
\includegraphics[height=26mm]{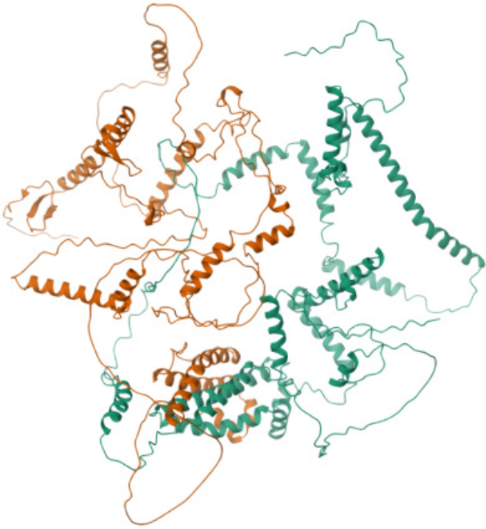}
\caption{
CSM entries with the largest overlaps $\ov[G]$, ordered as in Table~\ref{tab:CSM_largest_overlaps}.
\textbf{1st}: AF-A0A8I6A2I2-F1.
\textbf{2nd}: ma-coffe-slac-c113578\_g1\_i1.
\textbf{3rd}: AF-P21783-F1.
\textbf{4th}: AF-Q8ILP9-F1.
\textbf{5th}: ma-bak-cepc-1019.
}
\label{fig:CSM_largest_overlaps}
\end{figure}

The CSM entry with ID ma-bak-cepc-1019 appeared in Table~\ref{fig:CSM_largest_overlaps} with the maximum overlap $\ov[G]=3.369\ang$ for two $\al$-carbon atoms at the distance $0.031\ang$.
The same entry has a pair of nitrogen atoms that are even closer at $0.02\ang$, see the 3rd row in Table~\ref{tab:CSM_smallest_distances}.
\medskip

\begin{table}[h!]
\setlength{\tabcolsep}{5pt}
\begin{tabular}{ll|ll|crc}
distance & CSM id
& atom 1 & atom 2
& max z-score & \#clashes & pLDDT \\
\hline
0.01 
 $\ang$ & AF-A0AAF5D691-F1 & C, 241 & OG, 4615 & 35.1 & 4023 & 43.6 \\ 
0.02 
 $\ang$ & ma-coffe-slac-c4349\_g1\_i1 & NH1, 1197 & CZ, 1475 & 19.7 & 527 & 50.6 \\
0.02 $\ang$ & ma-bak-cepc-1019 & N, 6355 & N, 6366 & 48.9 & 2144 & 61.8
\end{tabular} 
\caption{CSM entries with the smallest interatomic distances. The too-close atoms are identified by their indices in lines ``ATOM ...'', see screenshots in Fig.~\ref{fig:CSM_smallest_distances}.
Column pLDDT has mean values.}
\label{tab:CSM_smallest_distances}
\end{table}

\section{What AF2 predictions satisfy the laws of physics?}
\label{sec:AF2v6}

This section discusses AlphaFold2 deviations from expected geometry, which raised concerns already in 2022 \cite{edich2022impact}: "It is yet unclear if the deviations from ideal geometry produced by AlphaFold2 differ from those a human would introduce when modelling a fold to a reconstruction map, and how representative such results are".
\medskip

Daniel Herschlag's lab at Stanford selected 3949 high-quality experimental structures, involving 3.4 million interactions, and then cleanly isolated errors in model predictions by AlphaFold2/3 and ESMFold.
The conclusion from \cite[abstract]{lyu2025physics} says that "it remains unknown whether the models have learned the physical rules that underlie atomic interactions, the extent of their knowledge, and the prediction errors that arise from limits to this knowledge ... show pervasive biases in the conformational preferences of molecular interactions. These biases manifest as widespread prediction errors, including the misassignment of a large fraction of side-chain non-covalent interactions $\sim$30\% for the AlphaFold
models and $\sim$60\% for ESMFold". 
\medskip

In our analysis below, the latest (6th) version of AlphaFold2 of 241,070,489 predictions is briefly named AF2v6.

\subsection{Three-stage reality checks for all AF2v6 predictions} 
\label{sub:AF2v6_3stages}

Since the AF2v6 database of 241+ million 3-dimensional protein structures is probably the world's largest dataset, we started geometric validation in three stages below.
\medskip

\noindent
\textbf{Stage 1} (backbone). 
When computing z-scores of bond lengths and angles in a backbone, we kept the current maximum $z$.
If we found $z\geq 10$, this entry was marked as physically unrealistic and dropped from further validation.
Hence, any backbone score $z\geq 10$ is a lower bound of $\MBZ[G]$, which can be higher, see Definition~\ref{dfn:backbone_scores}.
However, any value $z<10$ is final and coincides with the maximum z-score $\MBZ[G]$.
\medskip

\noindent
\textbf{Stage 2} (side chains). 
For each entry that passed Stage 1, when computing z-scores of bond lengths and angles in side chains, we kept the current maximum $z$.
If we found $z\geq 10$, this entry was marked as physically unrealistic and dropped from further validation.
Any side chain score $z\geq 10$ is a lower bound of $\MSZ[G]$. 
Any value $z<10$ is final and coincides with the maximum z-score $\MSZ[G]$ from Definition~\ref{dfn:side-chain_scores}.
\medskip

\noindent
\textbf{Stage 3} (atomic clashes). 
For each entry that passed Stages 1-2, when computing atomic overlaps, we kept the current maximum $\ov$.
If we found $\ov\geq 0.4\ang$, this entry was marked as physically unrealistic and dropped from further validation.
Any $\ov\geq 0.4\ang$ is a lower bound of the maximum overlap $\ov[G]$ from Definition~\ref{dfn:overlap_clashes}.
\medskip

Sending millions of requests to such a large database inevitably includes some denials.
After the first run of Stages 1-3, we checked all entries that were missed and downloaded their mmCIFs.
Though Definition~\ref{dfn:overlap_clashes} was updated for 3-hop neighbours, all parameter sof covalent geometry remained the same since the initial run.
\medskip

Unfortunately, in October 2026, the direct API at https://alphafold.ebi.ac.uk has slowed down to 50 requests per minute on average, which would require several years for the whole AF2v6. 
Since that time we have managed to download mmCIFs of all AF2v6 predictions with a maximum $z<4$.
In total, we have 11.6+ million mmCIFs, including all 4,632,155 predictions without outliers in covalent geometry ($z<4$), and 
(lower bounds of) maximum z-scores for the full AF2v6 of 241,070,489 predictions.
\medskip

Before revealing the outcomes of Stages 1-3 in further subsections, we first discuss AF2v6 predictions of the highest ``confidence'' by mean or minimum pLDDT.
\medskip

Table~\ref{tab:AF2v6_highest_mean_pLDDT} shows that the AF2v6 predictions of the highest confidence (mean pLDDT) have serious atomic clashes, often with z-scores of outliers close to 10.
\medskip 

\begin{table}[h!]
\setlength{\tabcolsep}{5pt}
\begin{tabular}{clrrrrrr}
mean pLDDT & AF2v6 id & \#clashes & max z & max $\ov$ & max $\ov_{4+}$ & 4+noHB $\ti\ov$ \\
\hline
98.74 & AF-A0A5T6ELJ0-F1 & 8 & 9.05 & 0.44 $\ang$ & 0.44 $\ang$ & 0.40 $\ang$ \\
98.73 & AF-A0A8S7EER4-F1 & 11 & 9.12 & 0.49 $\ang$ & 0.49 $\ang$ & 0.40 $\ang$ \\
98.71 & AF-A0A2N1JVG4-F1 & 7 & 7.92 & 0.50 $\ang$ & 0.50 $\ang$ & 0.43 $\ang$ \\
98.71 & AF-A0A5I0TM01-F1 & 14 & 12.06 & 0.48 $\ang$ & 0.48 $\ang$ & 0.41 $\ang$ \\
98.70 & AF-A0A763AQR2-F1 & 14 & 12.07 & 0.49 $\ang$ & 0.49 $\ang$ & 0.41 $\ang$ 
\end{tabular} 
\caption{AF2v6 entries with the highest ``confidence'' by mean pLDDT, see Fig.~\ref{fig:AF2v6_highest_mean_pLDDT}.
The max z-score of each chain is maximised over all bond lengths and angles in the backbone and side chains.
The column \#clashes counts serious atomic clashes with overlaps $\ov\geq 0.4 \ang$.}
\label{tab:AF2v6_highest_mean_pLDDT}
\end{table}

\begin{figure}[h!]
\includegraphics[height=35mm]{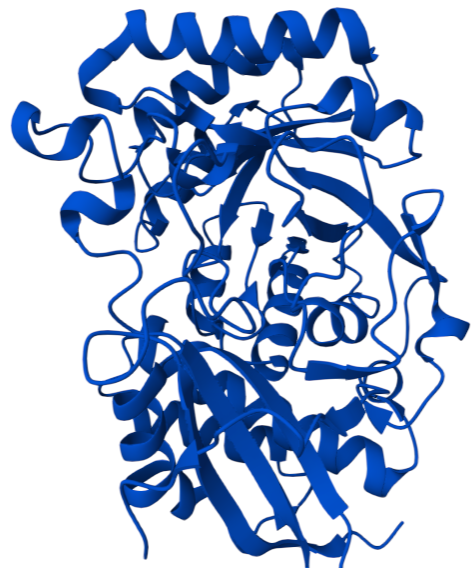}
\includegraphics[height=35mm]{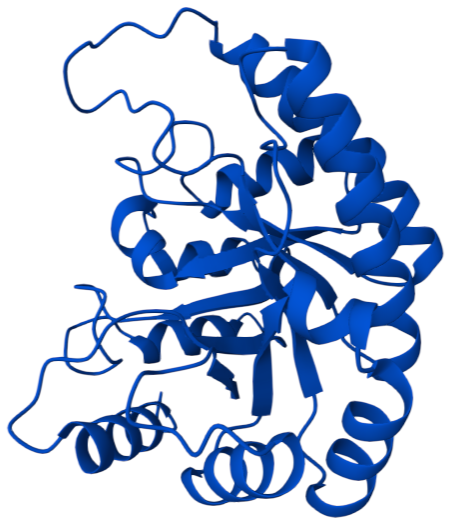}
\includegraphics[height=35mm]{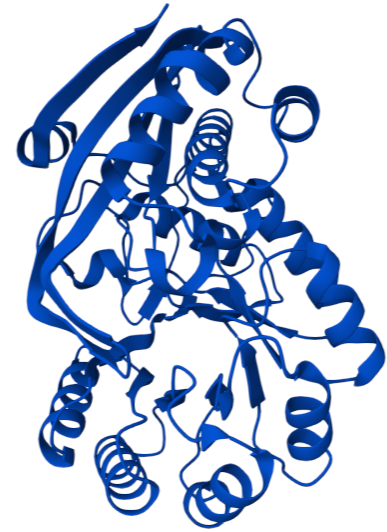}
\includegraphics[height=35mm]{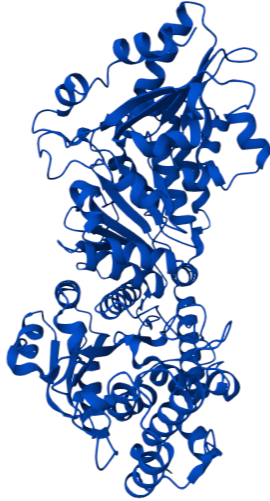}
\includegraphics[height=35mm]{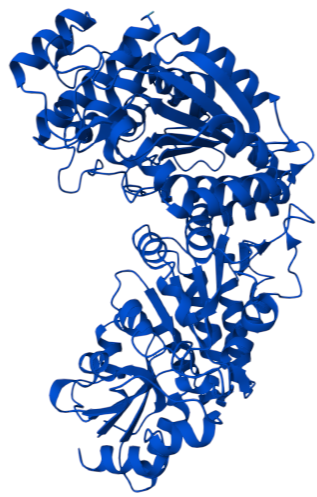}
\caption{
Despite being highly ``confident'' by mean pLDDT, these AF2v6 predictions have hundreds of serious atomic clashes, counted in Table~\ref{tab:AF2v6_highest_mean_pLDDT}.
\textbf{1st}: AF-A0A5T6ELJ0-F1.
\textbf{2nd}: AF-A0A8S7EER4-F1.
\textbf{3rd}: AF-A0A2N1JVG4-F1.
\textbf{4th}: AF-A0A5I0TM01-F1.
\textbf{5th}: AF-A0A763AQR2-F1.
} 
\label{fig:AF2v6_highest_mean_pLDDT}
\end{figure}

The AF2v6 predictions AF-A0A8S7EER4-F1 and AF-A0A2N1JVG4-F1 have high values of minimum pLDDT (95.88 and 96.25, respectively).
Table~\ref{tab:AF2v6_highest_min_pLDDT} lists more predictions that have similar high values of minimum pLDDT, serious clashes, and a maximum z-score $z>5$.
\medskip

\begin{table}[h!]
\begin{tabular}{clrrrrr}
min pLDDT & AF2v6 id & \#clashes & max z & max $\ov$ & max $\ov_{4+}$ & 4+noHB $\ti\ov$ \\
\hline
96.38 & AF-A3QPF2-F1 & 4 & 7.54 & 0.46 $\ang$ & 0.46 $\ang$ & 0.42 $\ang$ \\
96.25 & AF-Q6VUY3-F1 & 3 & 8.62 & 0.48 $\ang$ & 0.48 $\ang$ & 0.40 $\ang$ \\
96.00 & AF-A0A1X9XY21-F1 & 4 & 5.23 & 0.46 $\ang$ & 0.46 $\ang$ & 0.38 $\ang$ \\
95.88 & AF-V9V9I9-F1 & 3 & 8.39 & 0.46 $\ang$ & 0.45 $\ang$ & 0.38 $\ang$ \\
95.81 & AF-A0A346RQM0-F1 & 4 & 5.44 & 0.46 $\ang$ & 0.46 $\ang$ & 0.42 $\ang$  \\
\end{tabular} 
\caption{AF2v6 entries with the highly ``confident''  minimum pLDDT, similar to  Table~\ref{tab:AF2v6_highest_mean_pLDDT}.}
\label{tab:AF2v6_highest_min_pLDDT}
\end{table}

\begin{figure}[h!]
\includegraphics[height=46mm]{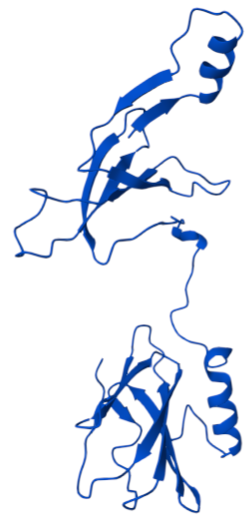}
\includegraphics[height=46mm]{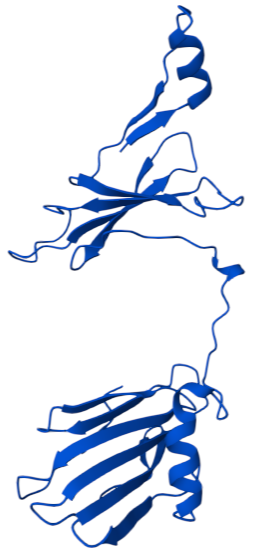}
\includegraphics[height=46mm]{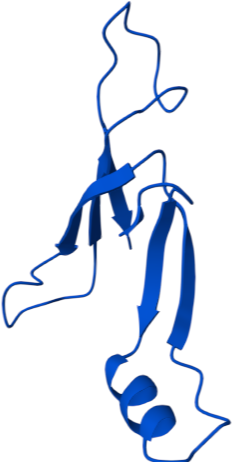}
\includegraphics[height=46mm]{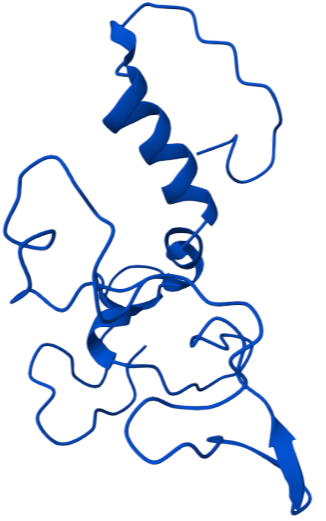}
\includegraphics[height=46mm]{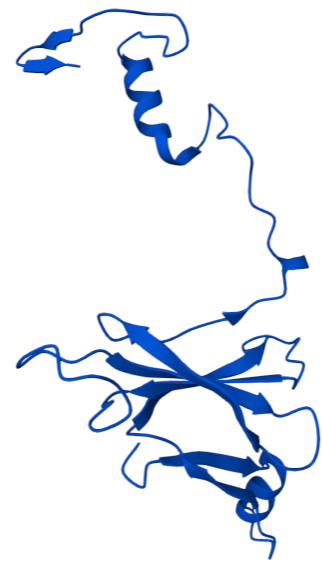}
\caption{
Highly ``confident'' AF2v6 predictions by min pLDDT in Table~\ref{tab:AF2v6_highest_min_pLDDT}.
\textbf{1st}: AF-A3QPF2-F1.
\textbf{2nd}: AF-Q6VUY3-F1.
\textbf{3rd}: AF-A0A1X9XY21-F1.
\textbf{4th}: AF-V9V9I9-F1.
\textbf{5th}: AF-A0A346RQM0-F1.
} 
\label{fig:AF2v6_highest_min_pLDDT}
\end{figure}

Figures~\ref{fig:AF2v6_highest_mean_pLDDT}-\ref{fig:AF2v6_highest_min_pLDDT} show the AF2v6 predictions from Tables~\ref{tab:AF2v6_highest_mean_pLDDT}-\ref{tab:AF2v6_highest_min_pLDDT} and imply that highly ``confident'' dark blue colours can deceptively hide serious atomic clashes.
Backbones occasionally look random, e.g. in the 2nd image of Fig.~\ref{fig:AF2v6_highest_mean_pLDDT} and all images of Fig.~\ref{fig:AF2v6_highest_min_pLDDT}.
These visual contradictions put the reliability of pLDDT in serious doubt. 
\medskip

\subsection{Outliers by bond lengths and angles in AF2v6 backbones} 
\label{sub:AF2v6_outliers}

\begin{figure}[h!]
\includegraphics[width=\textwidth]{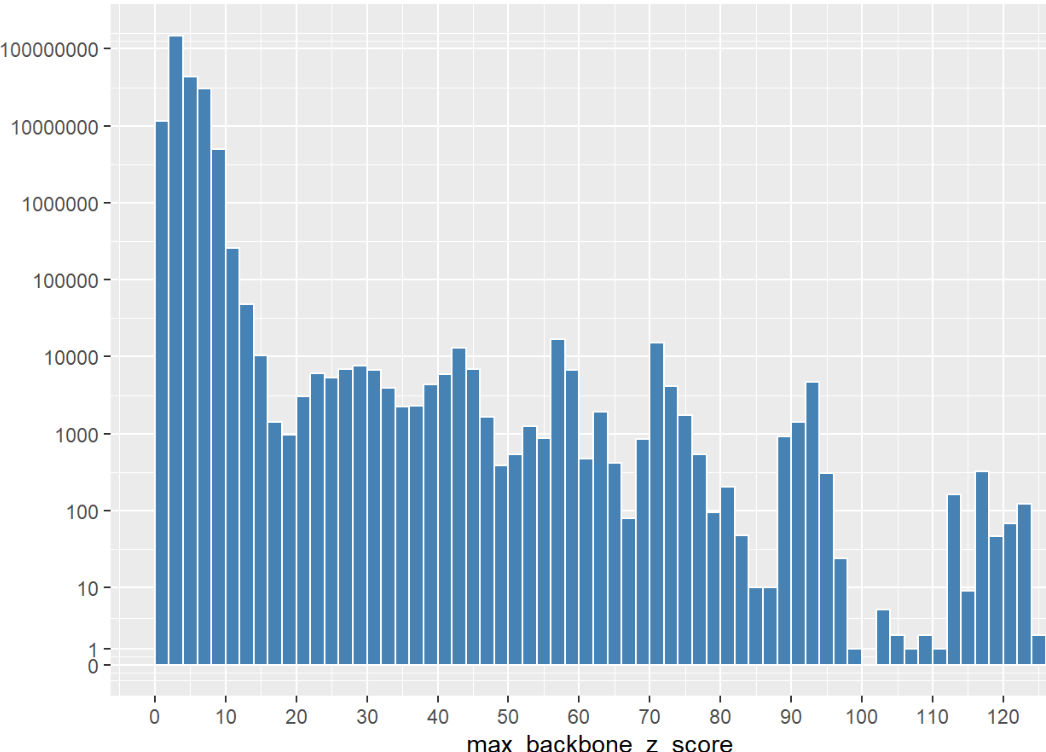}
\caption{The log-scale histogram of lower bounds $z\leq\MBZ[G]$ for maximum z-scores in AF2v6 backbones, truncated at $z=130$.
The top mark on the vertical axis is $10^8=$ 100 million.}
\label{fig:AF2v6_backbone_z-scores_lt130}
\end{figure}

Stage 1 filtered out 458,341 entries with backbone z-scores $z<10$, which is about 0.2\% of AF2v6.
Fig.~\ref{fig:AF2v6_backbone_z-scores_lt130} shows a histogram of lower bounds of $\MBZ[G]$, found at Stage~1.
\medskip

The histogram in Fig.~\ref{fig:AF2v6_backbone_z-scores_lt130} has a bin size of 2, so the first five bins cover the vast majority of predictions with backbone z-scores $z<10$. 
However, the backbone histogram in 
Fig.~\ref{fig:AF2v6_backbone_z-scores_lt130} is truncated at $z\leq 130$ and contains dozens of thousands of predictions with hugely unrealistic (lower bounds of) maximum z-scores. 
\medskip

Similarly to Table~\ref{tab:CSM_z_bounds} for the CSM,
Table~\ref{tab:AF2v6_z_bounds} counts AF2v6 predictions with maximum z-scores and overlaps under standard thresholds.  
\medskip

\begin{table}[h!]
\setlength{\tabcolsep}{5pt}
\renewcommand{\arraystretch}{1.3}
\begin{tabular}{l|rrr} 
upper bound of z 
& $z<2$ & $z<3$ & $z<4$ 
\\
\hline
AF2v6 \#entries  
& 582 & 227,437 & 4,632,155 \\
AF2v6 rate, \% 
& 0.0002 & 0.0943 & 1.9215  \\
\hline
\#entries $|\,\ti\ov<0.4$
& 575 & 212,403 & 3,130,979 \\
AF2v6 rate, \% 
& 0.0002 & 0.0881 & 1.2988  \\
\hline
\#entries $|\,\ov_{4+}<0.4$
& 564 & 171,232 & 2,138,327 \\
AF2v6 rate, \% 
& 0.0002 & 0.0710 & 0.8870  \\
\hline
\#entries $|\,\ov<0.4$
& 481 & 155,121 & 1,816,812 \\
AF2v6 rate, \% 
& 0.0002 & 0.0643 & 0.7536  \\
\end{tabular} 
\caption{The first two rows count AF2v6 predictions with a maximum z-score below a fixed bound $z=2,3,4$.
The next rows count AF2v6 predictions with extra restrictions of no serious clashes, e.g. with a maximum overlap $\ov[G]<0.4\ang$.
All rates are in percents relative to the full AF2v6 size of 241,070,489.
}
\label{tab:AF2v6_z_bounds}
\end{table}

As in Table~\ref{tab:CSM_99+_z_bounds} for the CSM, the restriction to drug-relevant predictions that have at least 99 residues brings all numbers further down in Table~\ref{tab:AF2v6_99+_z_bounds}.
\medskip

\begin{table}[h!]
\setlength{\tabcolsep}{5pt}
\renewcommand{\arraystretch}{1.3}
\begin{tabular}{l|rrr} 
upper bound of z 
& $z<2$ & $z<3$ & $z<4$ 
\\
\hline
AF2v6$\{99+\}$ \#entries  
& 11 & 8,202 & 1,183,804 \\
\hline
\#entries $|\,\ti\ov<0.4$
& 11 & 6,210 & 699,355 \\
\hline
\#entries $|\,\ov_{4+}<0.4$
& 11 & 3,321 & 283,916 \\
\hline
\#entries $|\,\ov<0.4$
& 10 & 2,884 & 228,444 \\
\end{tabular} 
\caption{The analogue of Table~\ref{tab:AF2v6_z_bounds} for the subset AF2v6$\{99+\}$ of predictions with at least 99 residues.
}
\label{tab:AF2v6_99+_z_bounds}
\end{table}

Table~\ref{tab:AF2v6_99+_z_bounds} implies that AF2v6 has only $228,444<0.1\%$ predictions that have no outliers (all $z<4$), no serious clashes ($\ov<0.4\ang$) and 99+ residues (potentially relevant for drug design), though these numbers do not guarantee physical realisability.
Table~\ref{tab:AF2v6_99+residues_zlt2} and Fig.~\ref{fig:AF2v6_99+residues_zlt2} shows all predictions with 99+ residues and a maximum z-score $z<2$.
\medskip

\begin{table}[h!]
\setlength{\tabcolsep}{5.5pt}
\begin{tabular}{llrcccr}
\#residues & AF2v6 id & mean pLDDT & max $\ov$ & max $\ov_{4+}$ & 4+noHB $\ti\ov$ & max z  \\
\hline
167 & AF-A0AA85BD46-F1 & 94.99 & 0.27 $\ang$ & 0.26 $\ang$ & 0.26 $\ang$ & 1.98 \\
147 & AF-A0AA85BXK7-F1 & 83.22 & 0.31 $\ang$ & 0.31 $\ang$ & 0.31 $\ang$ & 1.94 \\
138 & AF-A0AAW2A642-F1 & 73.95 & 0.25 $\ang$ & 0.20 $\ang$ & 0.20 $\ang$ & 1.96 \\
130 & AF-A0AAW2A5B5-F1 & 73.19 & 0.24 $\ang$ & 0.21 $\ang$ & 0.21 $\ang$ & 2.00 \\
119 & AF-A0A7M7IYA7-F1 & 91.06 & 0.31 $\ang$ & 0.27 $\ang$ & 0.27 $\ang$ & 1.96 \\
111 & AF-A0A9D4IT76-F1 & 88.96 & 0.30 $\ang$ & 0.26 $\ang$ & 0.26 $\ang$ & 1.57 \\
110 & AF-A0AAV2JGQ3-F1 & 97.36 & 0.27 $\ang$ & 0.27 $\ang$ & 0.27 $\ang$ & 1.73 \\
108 & AF-A9V0N5-F1 & 92.69 & 0.34 $\ang$ & 0.34 $\ang$ & 0.25 $\ang$ & 1.97 \\
108 & AF-A0AAV4Y951-F1 & 65.65 & 0.35 $\ang$ & 0.35 $\ang$ & 0.25 $\ang$ & 1.90 \\
106 & AF-A0A9D4NMT5-F1 & 87.36 & 0.35 $\ang$ & 0.35 $\ang$ & 0.25 $\ang$ & 1.85 \\
102 & AF-A0AAF3FA24-F1 & 94.05 & 0.30 $\ang$ & 0.25 $\ang$ & 0.24 $\ang$ & 1.96 \\
\end{tabular} 
\caption{All AF2v6 predictions in Table~\ref{tab:AF2v6_99+_z_bounds}, with 99+ residues, no serious clashes, and all z-scores below 2, see Fig.~\ref{fig:AF2v6_99+residues_zlt2}. }
\label{tab:AF2v6_99+residues_zlt2}
\end{table}

\newcommand{\afsmallz}{145mm}
\begin{figure}[h!]
\includegraphics[height=\afsmallz]{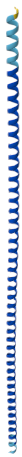}
\includegraphics[height=\afsmallz]{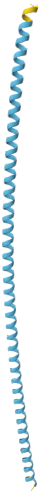}
\includegraphics[height=\afsmallz]{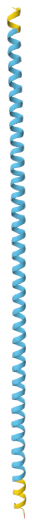}
\includegraphics[height=\afsmallz]{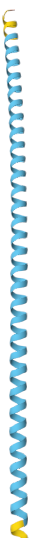}
\includegraphics[height=\afsmallz]{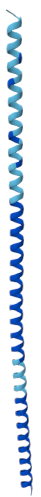}
\includegraphics[height=\afsmallz]{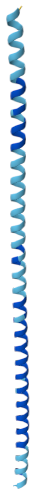}
\includegraphics[height=\afsmallz]{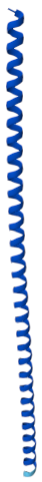}
\includegraphics[height=\afsmallz]{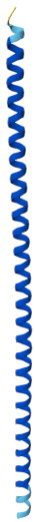}
\includegraphics[height=\afsmallz]{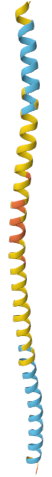}
\includegraphics[height=\afsmallz]{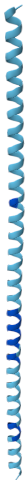}
\includegraphics[height=\afsmallz]{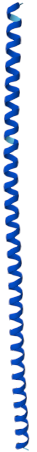}
\caption{All 11 AF2v6 predictions with 99+ residues and all $z<2$ in Table~\ref{tab:AF2v6_99+_z_bounds}.
\textbf{1st}: AF-A0AA85BD46-F1.
\textbf{2nd}: AF-A0AA85BXK7-F1.
\textbf{3rd}: AF-A0AAW2A642-F1.
\textbf{4th}: AF-A0AAW2A5B5-F1.
\textbf{5th}: AF-A0A7M7IYA7-F1.
\textbf{6th}: AF-A0A9D4IT76-F1.
\textbf{7th}: AF-A0AAV2JGQ3-F1.
\textbf{8th}: AF-A9V0N5-F1.
\textbf{9th}: AF-A0AAV4Y951-F1.
\textbf{10th}: AF-A0A9D4NMT5-F1.
\textbf{11th}: AF-A0AAF3FA24-F1.
}
\label{fig:AF2v6_99+residues_zlt2}
\end{figure}

Table~\ref{tab:AF2v6_backbone_length_max_z} lists the three most striking outliers with z-scores $z>130$ of bond lengths in backbones.
These large z-scores result from overly long bond lengths that are listed in the 2nd column of Table~\ref{tab:AF2v6_backbone_length_max_z}.
\medskip

\begin{table}[h!]
\setlength{\tabcolsep}{4.5pt}
\begin{tabular}{llrl|ll|ll}
z-score & bond length & pLDDT & CSM id, chain & residue 1  & residue 2 & atom 1 & atom 2 \\
\hline
220.8 & 7.265 \ang & 58.4 & AF-A0A835MD26-F1 & SER, 92 & SER, 92 & CA, 747 & C, 748 \\ 
205.7 & 6.066 \ang & 82.3 & AF-A0A2V1IPC3-F1 & MET, 1 & SER, 2 & C, 3 & N, 9  \\ 
142.0 & 4.603 \ang & 87.7 & AF-A0A7Y5B8B9-F1 & MET, 1 & LYS, 2 & C, 3 & N, 9 \\ 
\end{tabular} 
\caption{AF2v6 entries with the largest z-scores of bond lengths in backbones, shown in Fig.~\ref{fig:AF2v6_backbone_length_max_z}.
The pLDDT column has mean values.
Fig.~\ref{fig:AF2v6_backbone_length_max_z_CIFs} confirms too-large distances by mmCIF screenshots.
}
\label{tab:AF2v6_backbone_length_max_z}
\end{table}

\begin{figure}[h!]
\parbox{32mm}{ 
\includegraphics[width=32mm]{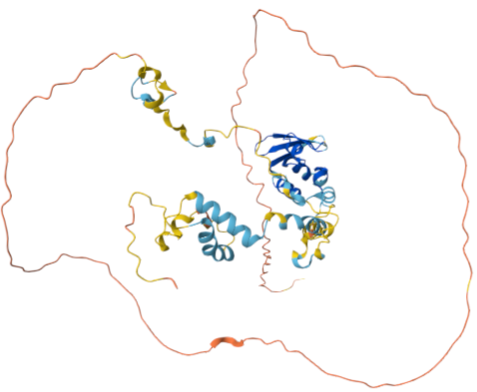}}
\parbox{98mm}{
\includegraphics[width=98mm]{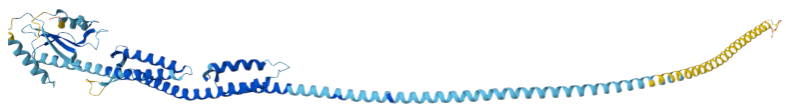}
\includegraphics[width=98mm]{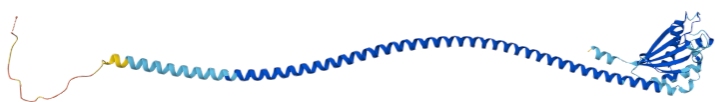}}
\caption{
AF2v6 entries from Table~\ref{tab:AF2v6_backbone_length_max_z} with the largest z-score of bond length outliers in backbones.
Screenshots of mmCIFs in Fig.~\ref{fig:AF2v6_backbone_length_max_z_CIFs} confirm too-distant atoms that should be covalently bonded.
\textbf{Left}: AF-A0A835MD26-F1.
\textbf{Top right}: AF-A0A2V1IPC3-F1.
\textbf{Bottom right}: AF-A0A7Y5B8B9-F1.
} 
\label{fig:AF2v6_backbone_length_max_z}
\end{figure}

Fig.~\ref{fig:AF2v6_backbone_length_max_z} shows
the three AF2v6 predictions from Table~\ref{tab:AF2v6_backbone_length_max_z} with too-large bond lengths, where even ``confident blue'' parts include unrealistically long helices.

\subsection{Outliers by bond lengths and angles in AF2v6 side chains} 
\label{sub:AF2v6_side-chains}

\begin{figure}[h!]
\includegraphics[width=\textwidth]{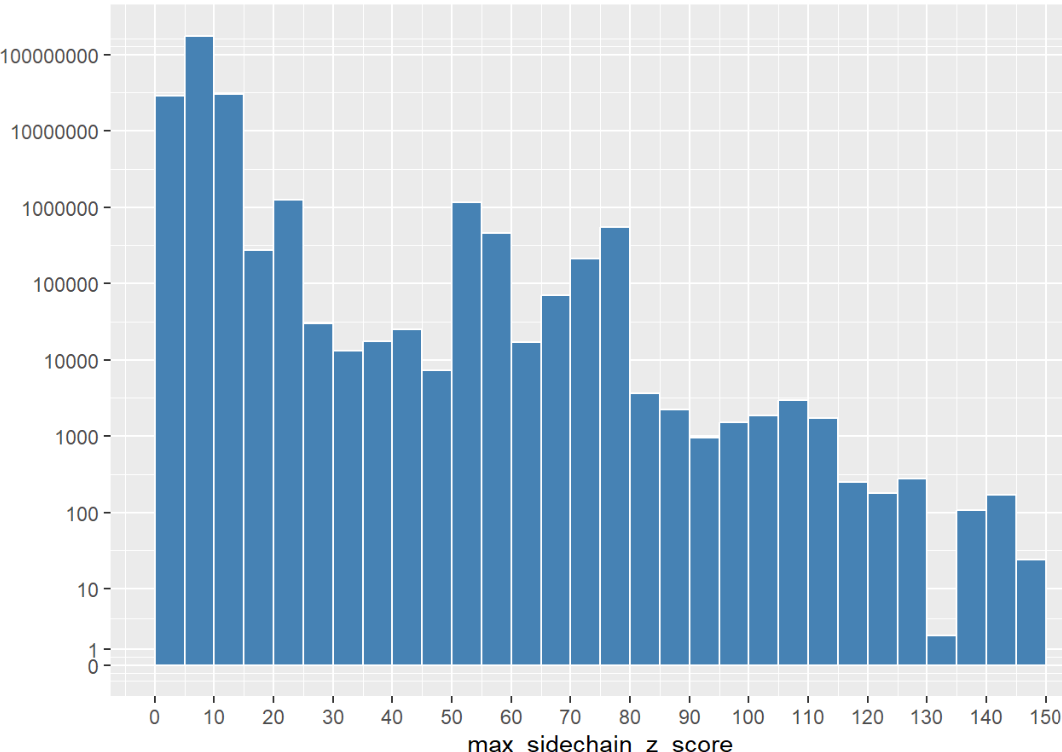}
\caption{The log-scale histogram of lower bounds $z\leq\MSZ[G]$ for maximum z-scores in AF2v6 side chains, truncated at $z=150$.
The top mark on the vertical axis is $10^8=$ 100 million.}
\label{fig:AF2v6_side-chain_z-scores_lt150}
\end{figure}

Stage 2 filtered out 34,688,439 entries with side-chain z-scores $z\leq 10$, which is about 14.3\% of AF2v6.
Fig.~\ref{fig:AF2v6_side-chain_z-scores_lt150} shows lower bounds of backbone z-scores obtained in Stage 2.
\medskip

In addition to 
Fig.~\ref{fig:AF2v6_side-chain_z-scores_lt150},
Table~\ref{tab:AF2v6_side-chain_length_max_z} lists
the most striking outliers with z-scores $z>150$ of bond lengths in side chains, see Fig.~\ref{fig:AF2v6_side-chain_length_max_z}.
\medskip

\begin{table}[h!]
\setlength{\tabcolsep}{4pt}
\begin{tabular}{llrl|ll|ll}
z-score & distance & pLDDT & AF2v6 id, chain & residue 1  & residue 2 & atom 1 & atom 2 \\
\hline
499.9 & 6.751 \ang & 74.2 & AF-A0A348NVW0-F1 & GLU, 43 & GLU, 43 & CD, 371 & OE1, 372 \\ 
484.8 & 6.585 \ang & 86.8 & AF-A0A839H113-F1 & GLU, 45 & GLU, 45 & CD, 355 & OE1, 356 \\ 
330.1 & 7.501 \ang & 90.5 & AF-E7GPS9-F1 & ALA, 49 & ALA, 49 & C, 372 & O, 374 \\ 
\end{tabular} 
\caption{AF2v6 entries in Fig.~\ref{fig:AF2v6_side-chain_length_max_z} with the largest z-scores of bond lengths in side chains.
The pLDDT column shows mean values.
Fig.~\ref{fig:AF2v6_side-chain_length_max_z_CIFs} confirms too-large distances by mmCIF screenshots.
}
\label{tab:AF2v6_side-chain_length_max_z}
\end{table}

\begin{figure}[h!]
\includegraphics[height=41mm]{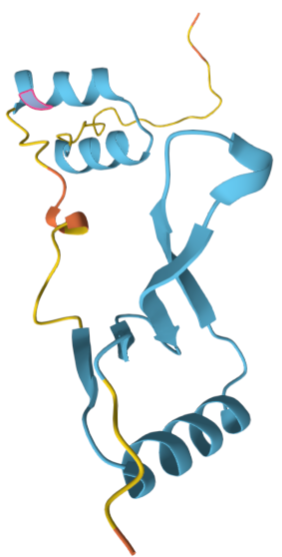}
\includegraphics[height=41mm]{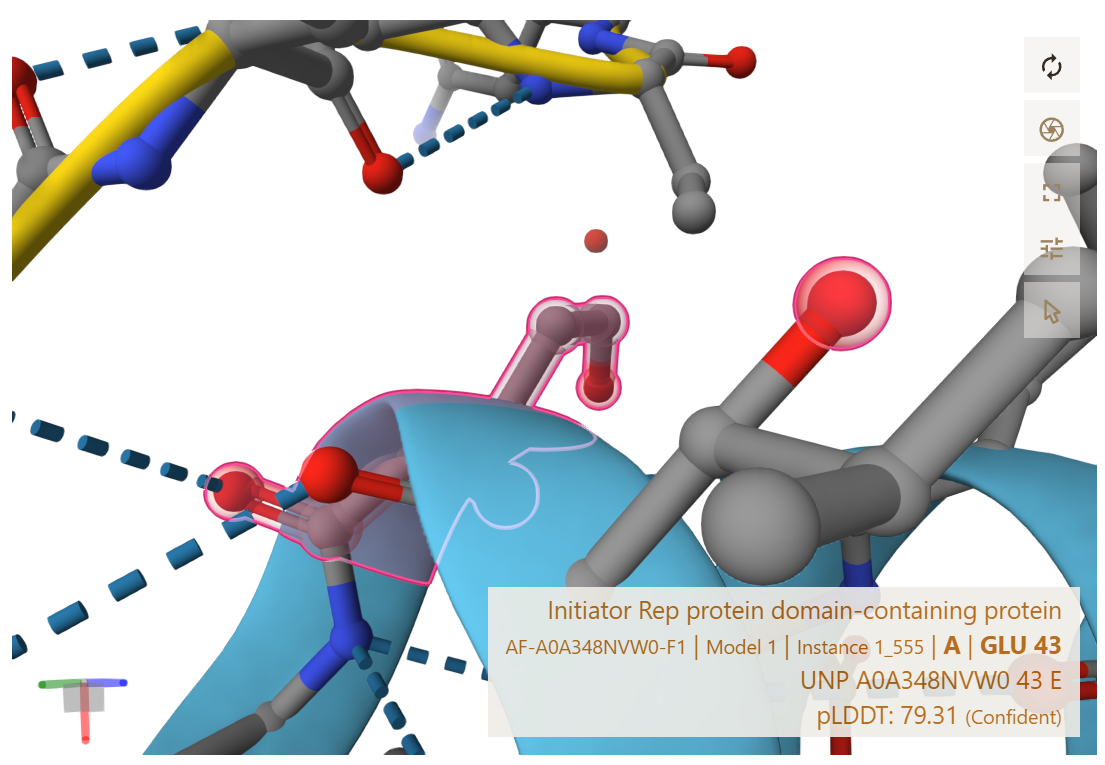}
\includegraphics[height=41mm]{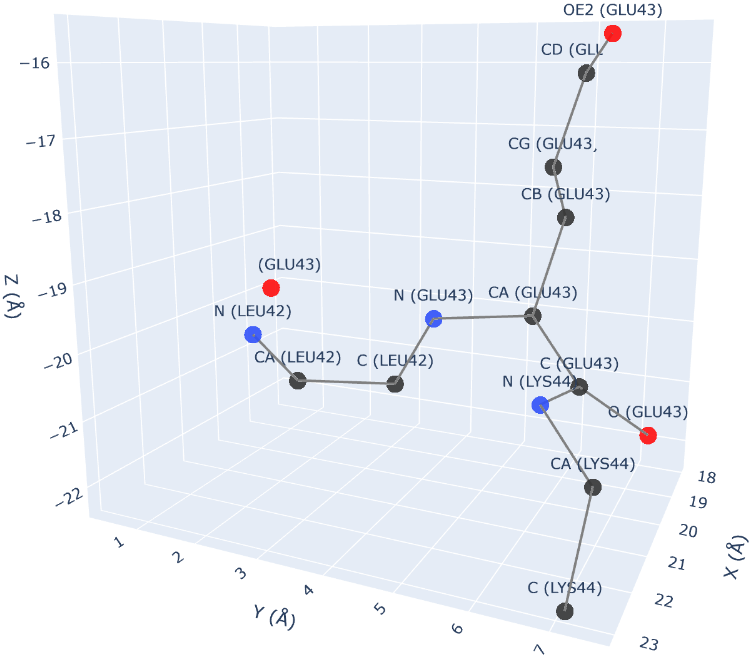}
\caption{
In the prediction AF-A0A348NVW0-F1 (left), the atoms CD and OE1 in residue 43 (highlighted in red) have a distance of $6.751\ang$ (instead of the expected mean $\mu=1.252\ang$ with $\si=0.011\ang$) and hence z-score $z\approx 500$.
The zoomed fragments in the middle and on the right clearly show that OE1, which should be covalently bonded to CD in residue 43, is much closer to N in residue 42.}
\label{fig:AF2v6_AF-A0A348NVW0-F1}
\end{figure}

Fig.~\ref{fig:AF2v6_AF-A0A348NVW0-F1} shows the most striking outlier by z-score of bond lengths in side chains.
See the others in Fig.~\ref{fig:AF2v6_side-chain_length_max_z} and~\ref{fig:AF2v6_side-chain_length_max_z_CIFs}.
\medskip
 
\subsection{Serious atomic clashes in the remaining AF2v6 predictions} 
\label{sub:AF2v6_clashes}

\begin{table}[h!]
\begin{tabular}{lll|ll|rr}
max overlap & distance & AF2v6 id%
& atom 1 & atom 2 & max z & pLDDT \\
\hline
3.401 $\ang$ & 0.099 $\ang$ & AF-A0A7R9NV23-F1 & CE2, 243 & SD, 1875 & 22.4 & 42.3 \\
3.383 $\ang$ & 0.017 $\ang$ & AF-A0A0C9MS23-F1 & CE, 4018 & CA, 5269 & 26.5 & 59.6 \\
3.350 $\ang$ & 0.050 $\ang$ & AF-A0A2G8SCS5-F1 & CD1, 1448 & CE2, 1721 & 16.1 & 64.8 \\
3.350 $\ang$ & 0.050 $\ang$ & AF-A0A8J1IQA3-F1 & CD2, 2926 & CZ, 2938 & 23.6 & 46.0 \\
\end{tabular} 
\caption{AF2v6 entries have overlaps $\ov\geq 3.35\ang$ in serious clashes due to small distances between specified atoms, see Fig.~\ref{fig:AF2v6_largest_overlaps}.
Any atom is identified by its number in a line ``ATOM [number]'' in mmCIF.
The column ``max z'' shows $\max\{\MBZ[G],\MSZ[G]\}$.
The column pLDDT has mean values.
}
\label{tab:AF2v6_largest_overlaps}
\end{table}

\begin{figure}[h!]
\includegraphics[height=41mm]{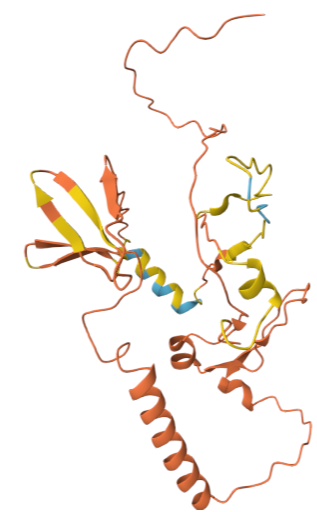}
\includegraphics[height=41mm]{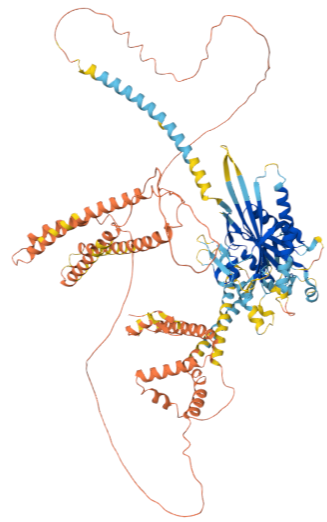}
\includegraphics[height=41mm]{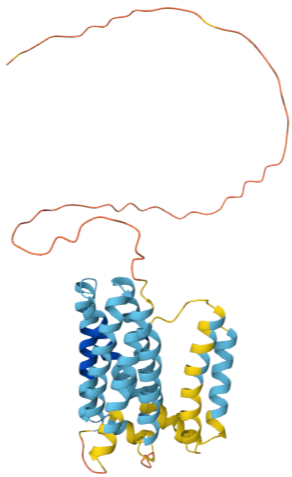}
\includegraphics[height=41mm]{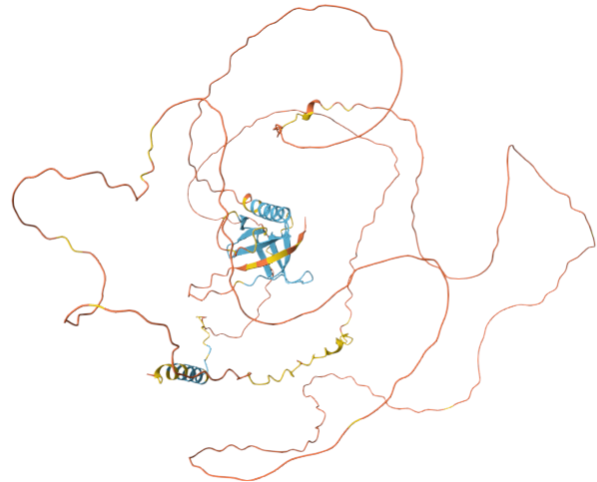}
\caption{AF2v6 predictions with the largest overlaps in Table~\ref{tab:AF2v6_largest_overlaps}.
Fig.~\ref{fig:AF2v6_largest_overlaps_CIFs} confirms clashes by screenshots of mmCIFs.
\textbf{Top}.
\textbf{1st}: AF-A0A7R9NV23-F1.
\textbf{2nd}: AF-A0A0C9MS23-F1.
\textbf{3rd}: AF-A0A2G8SCS5-F1
\textbf{4th}: AF-A0A8J1IQA3-F1.
}
\label{fig:AF2v6_largest_overlaps}
\end{figure}

Table~\ref{tab:AF2v6_largest_overlaps} lists AF2v6 predictions with maximum overlaps $\ov[G]\geq 3.50\ang$,  which are all caused by too-small distances between specific atoms.
See these predictions in Fig.~\ref{fig:AF2v6_largest_overlaps} and more examples in Table~\ref{tab:AF2v6_largest_overlaps+}.
\medskip

\begin{figure}[h!]
\includegraphics[height=42mm]{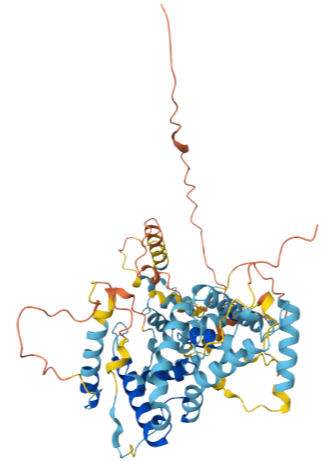}
\includegraphics[height=42mm]{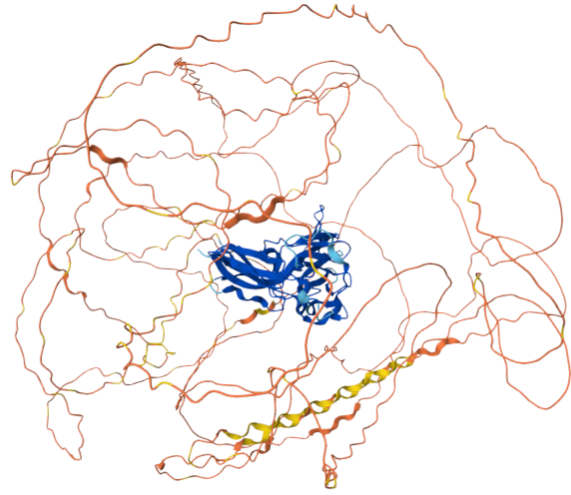}
\includegraphics[height=42mm]{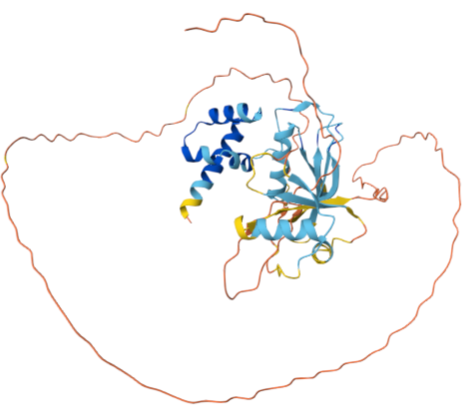}
\caption{AF2v6 predictions with the smallest interatomic distances in Table~\ref{tab:AF2v6_smallest_distances}.
Fig.~\ref{fig:AF2v6_smallest_distances_CIFs} confirms clashes by screenshots of mmCIFs.
\textbf{1st}: AF-A0A815MN51-F1.
\textbf{2nd}: AF-A0A8C0C394-F1.
\textbf{3rd}: AF-A0A445E6C9-F1.
}
\label{fig:AF2v6_smallest_distances}
\end{figure}

In addition to Table~\ref{tab:AF2v6_largest_overlaps}, Table~\ref{tab:AF2v6_smallest_distances} and Fig.~\ref{fig:AF2v6_smallest_distances} show several more AF2v6 predictions with tiny interatomic distances $d\leq 0.04\ang$.
\medskip

\begin{table}[h!]
\begin{tabular}{lll|ll|rr}
distance & max overlap & AF2v6 id%
& atom 1 & atom 2 & max z & pLDDT \\
\hline
0.011 $\ang$ & 2.989 $\ang$ & AF-A0A815MN51-F1 & ND2, 956 & OH, 1057 & 21.8 & 67.8 \\
0.015 $\ang$ & 3.185 $\ang$ & AF-A0A8C0C394-F1 & N, 3755 & CB, 3770 & 51.1 & 50.3 \\
0.037 $\ang$ & 3.163 $\ang$ & AF-A0A445E6C9-F1 & O, 251 & CA, 948 & 17.6 & 56.0 \\
\end{tabular} 
\caption{AF2v6 predictions with tiny interatomic distances, similar to Table~\ref{tab:AF2v6_largest_overlaps}, see Fig.~\ref{tab:AF2v6_smallest_distances}.
}
\label{tab:AF2v6_smallest_distances}
\end{table}

Replying to our question on atomic clashes in the PDB and AlphaFold predictions, the world-leading structural biologist, Dame Janet M Thornton FRS, said: ``Wrt to clashes in PDB and the AF database, obviously it depends on their severity, but I do not think such clashes will occur in Nature and their occurrence in both PDB and AFDB reflects flexibility (ie multiple conformations), a lack of data or predictive power in that region of the protein. Even proteins cannot defy the laws of physics!!'' 
\medskip

Computationally predicted structures were often called \emph{conjectures} or \emph{hypotheses} \cite{terwilliger2024alphafold}.
Mathematics uses these terms for unproven claims with *supporting evidence* and *without known counterexamples*.
Since counterexamples were found in the majority of AF2v6 predictions, structural biology has become open to new conjectures.

\section{Missed past opportunities and new open problems}
\label{sec:problems}

Appendix~\ref{sec:history} describes a series of (un)fortunate events that have led to this work.

\subsection{How could the reality checks have been missed in the past?}
\label{sub:checks_missed}

Any justified claim of a ``solved'' problem should start with stating the problem itself.
Rather surprisingly, the AlphaFold2 paper \cite{jumper2021highly} includes the word ``problem'' only twice, first in a reference to ``The protein folding problem'' by Ken Dill et al \cite{dill2008protein} and the second time in the bibliography, where \cite{dill2008protein} appears under number 8.
Here is the quote from the abstract of \cite{dill2008protein}: 
``The “protein folding problem” consists of three closely related puzzles: (a) What is the folding code? (b) What is the folding mechanism? (c) Can we predict the native structure of a protein from its amino acid sequence?''
\medskip

It has been known for about 40 years that  ``a different view emerged in the 1980s, namely, that there is a dominant component to the folding code that it is the hydrophobic interaction'' \cite[p.~291]{dill2008protein}.
The book \cite[section~8.1]{scott2017mathematical} gives an earlier reference: ``By 1959, the role of hydrophobicity in protein chemistry was firmly established'' \cite{kauzmann1959some}.
\medskip

Even non-biologists, especially computer scientists, could have noticed the importance of hydrophobic interactions, because the word ``hydrophobic'' appeared 14 times in \cite{dill2008protein} and not a single time in \cite{jumper2021highly}, including supplementary materials over 62 pages.
\medskip

Symmetrically, Ken Dill recently reflected on the past research towards protein folding prediction in detail \cite{dill2026seeking} but mentioned neither AlphaFold nor CASP a single time.
The absence of a problem statement and no discussion of dominant hydrophobic interactions could have been a massive ``red flag'' for many reviewers \cite{agarwal2024power,wilke2025no}.
\medskip

CASP14 compared some AlphaFold2 predictions with other computational models using similarities that fail metric axioms.
For a proper metric, \cite[Table~6 in supplementary materials]{jumper2021highly} confirmed median $\RMSD\approx 2.32\ang$ obtained by aligning only \emph{backbone traces} consisting of $\al$-carbons.
This is a large difference at the atomic scale, far above sub-Angstrom resolution needed for drug design, because the PDB contains hundreds of thousands of backbones that are close up to $\RMSD=0.01\ang$ \cite[Fig.~5]{anosova2025complete}.
\medskip

On 8th September 2025, the workshop ``The future of structure prediction benchmarking'' \cite{alexander2025future} promised to ``review how critical assessments like CASP, CAPRI, CAMEO and others have shaped the field, and explore how benchmarking can evolve to support future breakthroughs. We will discuss existing challenges, the limitations of current assessment methods, and what is needed to push the frontiers of biomolecular structure prediction.''
This was a chance to compare justified evaluators for protein comparisons \cite{anosova2025complete,wlodawer2025duplicate} but the organisers did not reply to our email in April 2025.  
\medskip

Future work will rigorously evaluate CASP outputs by complete invariants with continuous metrics \cite{anosova2025complete}. 
Using huge resources to optimise one metric and then claiming that other predictions were even worse should be counter-argued by Goodhart's law: ``when a measure becomes a target, it ceases to be a good measure''  \cite{fire2019over}.
Structural biologists have explicitly agreed in \cite{richardson2018model} that ``it is possible to `game' any one measure at the expense of the others, model validation should be as comprehensive as feasible''.
\medskip

The resulting ``benchmaxxing'' \cite{thankaraj2026synthetic} makes sense only if the original dataset has no duplicates.
Preventing this \emph{data leakage} \cite{shabtai2012data} requires justified answers to the basic questions ``Same or different? If different, by how much?'' for all types of data under practical equivalences, such as rigid motion, see \cite[Problem~1.4.5]{anosova2025geometric}.
If these questions are not rigorously answered or even posed, then benchmarking is not trustworthy.
\medskip

Moreover, the reference structures in CASP were derived from limited experimental data and often include serious atomic clashes themselves.
Even before such ``blind test'' comparisons can make sense, all involved entries should have a basic reality check.  
\medskip

When AlphaFold2 became available, its predictions were often fed into refinement programs, sometimes together with experimental data. 
Modern iterative algorithms quickly find a nearest local minimum, starting with almost any initialisation.
It is not surprising that initial outputs of AlphaFold ``converged'' to a local minimum, but why is it a \emph{physically realistic native} conformation?
These final ``optimised'' outputs still should have faced the reality checks.
That is why we welcome collaborations with all refinement teams, including REFMAC \cite{murshudov2011refmac5}, PHENIX \cite{adams2010phenix}, and PDB-REDO \cite{de2021new}.

\subsection{In any case, are all models wrong, but some are useful?}
\label{sub:wrong}

A typical dismissal of errors in modelling refers to George Box \cite{box1987empirical}: ``all models are wrong, but some are useful''.
Here is the full quote: ``the fact that the polynomial is an approximation does not necessarily detract from its usefulness because all models are approximations''.
We agree that noise in real measurements is inevitable and polynomials are useful approximations of continuous functions.
Indeed, since the 19th century, the Stone-Weierstrass theorem \cite{weierstrass1885analytische,stone1948generalized} justifies how calculators approximate functions like $\exp(x)$ and $\sin(x)$ through basic arithmetic operations.
Black-box algorithms do not yet have such guarantees and are shown to be artificial in \cite{widdowson2026necessary} and in this paper at a much deeper level than ``approximately wrong'' in George Box's quote.
\medskip

Inspired by the Nobel laureate Richard Feynman's principle \cite{feynman} “you must not fool yourself and you are the easiest person to fool”, we advocate for reality checks: *correct models are called \emph{laws of nature}, while all others are wrong* and can be useful only for fooling yourself and others.
The adjective \emph{correct} also means \emph{approximately correct}, as in real evidence for Isaac Newton's law of gravity, which can slightly deviate from exact formulae due to noise.
In a more recent example, the existence of a Higgs boson was statistically confirmed at the significance level of $4.9\sigma$ \cite{taylor2012observation} and hence justified the 2013 Nobel Prize in Physics to Peter Higgs \cite{higgs1964broken} for his theoretical prediction in 1964.  
\medskip

The results of section~\ref{sec:AF2v6} imply that almost all AF2v6 predictions violate the natural geometry of proteins and hence are highly unlikely to be physically realistic.
Though Google dissolved the AlphaFold team \cite{broke}, there is no escape from reality. 
\medskip

If the AlphaFold2 authors claim that their predictions are real, we are waiting for evidence in the context of section~\ref{sec:intro}.
If not, the Royal Swedish Academy of Sciences is welcome to invite mathematicians. 
To correct the current imitations, we openly challenge Google to sponsor a new Nobel Prize in Mathematics \cite{NobelMaths} for human work without AI assistance and to collaborate towards predicting realistic proteins.
\medskip

In light of confirmed cyber hacks \cite{anthropic} and concerns of scientific integrity \cite{navier}, other potential sponsors of new prizes in mathematics are Anthropic, which is now employing John Jumper, the first author of AlphaFold2 \cite{jumper2021highly}; 
Meta, whose algorithms on Facebook promoted violence  \cite{amnesty2022myanmar}; and OpenAI, which spent many millions to claim a 166-page AI-generated pathological counter-example to the Navier-Stokes conjecture.
The latter problem has a prize of only \$1 million by the Clay Mathematics Institute, though \cite{bastounis2026navier} has already found mistakes in OpenAI's translation into ``proof assistant'' Lean.
\medskip

After our past work \cite{widdowson2026necessary} and this paper exposed unrealistic predictions in materials science and structural biology, respectively, it is time to extend Euclid's quote ``there is no royal road to geometry'' and emphasise that there is *no artificial road to science*.
To avoid wasting even more resources on data memorising and averaging, we invite collaborations towards sustainable research that does not damage Earth's ecosystems.
\medskip

After protein structure prediction was temporarily ``artificialised'', we are pulling structural biology back to reality. 
Biologists are now needed to improve experimental methods for deriving protein structures that should satisfy the basic laws of physics.

\subsection{Rigorous problem statements with verifiable conditions}
\label{sub:statements}

This section proposes initial versions of problems with conditions that should be verified before claiming any solutions.
The key novelty in comparisons with past approaches is the focus on (1) raw data, not on derived electron densities, which depend on unknown phases, and (2) theoretical guarantees on protein geometry.
\medskip

Most refinement programs \cite{murshudov2011refmac5,adams2010phenix} use complicated energy functions that should forbid close atomic contacts in theory.
However, many pairwise interactions contribute to a too-large sum that can easily hide at least one serious clash, while making all other close contacts perfect. 
Since any complicated function in a high-dimensional space likely has too many local minima, iterative algorithms can quickly become stuck in the closest shallow minimum. 
Moreover, protein folding might pass through several barriers between local minima.
All these minima and folding paths naturally live in the space $R(S)$ of rigid structures, for a fixed amino acid sequence $S$ of a protein chain.
\medskip

\begin{pro}[realistic proteins fitting raw data]
\label{pro:real_protein_data}
For each type of experimental data, such as X-ray diffraction, design a smooth function $f:R(S)\to[0,+\infty)$ that measures a ``fit'' to this data and, for any given amino acid sequence $S$, allows one to find a protein configuration $G(S)\subset\R^3$ that has $f([G(S)])\approx 0$ and reasonable maximum backbone/side-chain z-scores (below 10) and a maximum overlap $\ov[G(S)]<0.4\ang$. 
\end{pro}
\medskip

The values of $f=0$, $z=10$, and $\ov=0.4\ang$ can be adjusted, so we are not asking to minimise them to avoid ``gameable'' measures.
Problem~\ref{pro:real_protein_data} asks for a ``raw data fit'' function $f$ and a single configuration $G(S)\subset\R^3$ that is geometrically probable.
The Ramachandran plot \cite{ramachandran1963stereochemistry} was a good step towards restrictions on torsion angles in real proteins but remained insufficient to avoid all serious atomic clashes.
\medskip

Due to homometric structures \cite{patterson1939homometric}, Problem~\ref{pro:real_protein_data} allows many different solutions that are non-rigidly equivalent configurations  $G\subset\R^3$ with the same diffraction.
Finding one solution is the first step towards the easiest part (searching for a \emph{native} configuration) in the protein folding problem \cite{dill2008protein}.
The PDB currently has some geometrically probable structures, which are potential solutions to Problem~\ref{pro:real_protein_data}, but should be evaluated on original raw data rather than on derived electron densities.
\medskip

The absence of severe bond outliers and serious atomic clashes provides only the first necessary conditions, which can still be insufficient for physical realisability.
Indeed, unreliable ``ground truth'' causes drug design to remain a long and costly trial-and-error process \cite{helliwell2024scientific}.
Realistic protein structures at sub-Angstrom resolution are needed because molecular drugs are designed to fit or block protein cavities
\cite{blomberg2013precision}. 
\medskip

Next Problem~\ref{pro:space_structures} aims to visualise the space $R(S)$ like a geographic-style map with explicitly described ``hospitable regions'' of geometrically probable structures.
\medskip

\begin{pro}[mapping the space of geometrically probable proteins]
\label{pro:space_structures}
For any amino acid sequence $S$, within the space $R(S)$ of all rigid structures, parametrise the subspace $P(S)$ of all \emph{geometrically probable} protein configurations $G(S)\subset\R^3$ whose all maximum backbone/side-chain z-scores and maximum overlap $\ov[G(S)]$ are close to 0.
\end{pro}
\medskip

The full space $R(S)$ has been parametrised by complete and bi-continuous invariants like a geographic-style map, initially for backbones \cite{anosova2025complete}, but extensions to full chains are straightforward.
However, the subspace $P(S)$ is more complicated than $R(S)$ due to non-local constraints to guarantee no serious atomic clashes.
A parametrisation in Problem~\ref{pro:space_structures} should guarantee sampling $P(S)$ with 100\% probability.
Indeed, sampling $R(S)$ and then checking if $G(S)$ belongs to $P(S)$ will almost always fail. 
\medskip

Geometrically probable structures may not be energetically stable, but the space $P(S)$ should contain all folding pathways.
We do not require that all z-scores and overlaps be exactly 0, because $P(S)$ might look like ``archipelagos with a wide foreshore'' within the full ``planet'' $R(S)$.
Realistically, $P(S)$ might be a filament-like subspace within the high-dimensional space $R(S)$, as a map of real stars in the Universe.
\medskip

In 1973, Anfinsen's hypothesis said that the \emph{native} conformation is unique \cite{anfinsen1973principles}.
However, fold-switching proteins \cite{porter2018extant} can have more than one energetically stable configuration.
Rigorously speaking, dynamic fluctuations always hint at a small region like a ``hilltop'' on a geographic-style map of $P(S)$.
These ``hilltops'' might be isolated or connected in a chain like a mountain ridge.
Problem~\ref{pro:biological_space} aims to map the space of all stable configurations (beyond one ``native'' conformation) without assuming that there is a single function (or height$=-$energy) that captures all existing ``hilltops''.
\medskip

\begin{pro}[stable structures in a biological space $B(S)$]
\label{pro:biological_space}
Design a vector function $(V_1,\dots,V_n):P(S)\to\R^n_+$ that allows, for any amino acid sequence $S$, to reliably identify a \emph{biological space} $B(S)=\{[G]\in P(S) \mid V_i[G]\approx 0,\, i=1\dots,n\}$ containing all \emph{stable} protein configurations $G\subset\R^3$ that have meaningful biological properties.
\end{pro}
\medskip

The crucial difference between Problem~\ref{pro:biological_space} and past minimisation of a single energy is to allow (actually, require) many ``energies'' $V_1,\dots,V_n$ instead of one.
The adjective \emph{reliably} means an algorithm with approximation guarantees, rather than an iterative search for one solution.
The resulting biological space $B(S)$ can be a small neighbourhood around a single native conformation for some sequences $S$, or a disjoint union of several such neighbourhoods around distinct ``folds'' for other sequences \cite{porter2018extant}.
\medskip

Potential solutions to Problem~\ref{pro:biological_space} should be justified as all possible conformations $[G]$ that fit raw data by proper metrics within a sub-Angstrom tolerance.
\medskip

We removed the full PDB statistics from the current version until further discussion with the PDB team.
Finally, we are passing the message ``Don’t be evil, and if you see something that you think isn’t right – speak up!'' \cite{google2018do} to Google's co-founder Sergei Brin, whose father, Michael Brin, had first-hand experience of how scientists can overcome populist wrongdoing when he defended his PhD in dynamical systems. 
\medskip

We thank Stephen K Burley, Janet M Thornton FRS, Tatiana Kurlina, Alex Wlodawer, Garib Murshudov, Mariusz Jaskolski, Wladek Minor, Kay Diederichs, John Helliwell, Thérèse Malliavin, Alexandre de Brevern, Lauren Porter, Elspeth Garman, Saulius Grazulis, James Evans, and Shmuel Weinberger for helpful discussions.

\bibliography{AlphaFold2-predictions_arxiv2}

\appendix

\section{The closest 3-hop atomic neighbours in the CSD}
\label{sec:CSD_3-hop_neighbours}

This appendix includes the lower bounds for distances between 3-hop neighbours that were used for detecting serious clashes in proteins.
These lower bounds are justified in another paper \cite{deka2026geometry} by analysing high-quality crystal structures and ruling our few outliers in the Cambridge Structural Database (CSD).
For each pair of 3-hop neighbours, we consider the chain, such as CA-C-N$^\prime$-CA$^\prime$, where the dash denotes an atom in the next residue relative to the ``non-dashed'' atoms.
The minimum and reviewed distances refer to the CSD subset of short peptides, as defined in \cite[section~1]{deka2026geometry}. 
\medskip

This research started when we noticed in mid-November 2026 that diametrically opposite carbon atoms in aromatic rings of Phe, Tyr, and Trp can be naturally closer than the van der Waals threshold distance of $2\vdw(C)-0.4=3\ang$.
While 3-hop neighbours were previously excluded from validation, they can not bee too-close because of strong repulsion at short distances.
Hence, we investigated the minimal distances between such 3-hop neighbours among all known peptide structures in the CSD.
\medskip

First, \cite{gauss2000equilibrium} determined the equilibrium structure of benzene with bonds of length $d\approx 1.39\ang$, which gives the distance $2d\approx 2.78\ang$ between diametrically opposite atoms.
Second, all 23 crystals with 6-letter refcode BENZEN have minimum distances between diametrically opposite carbon atoms in the range $[2.7026, 2.8326]$.
The only exception is BENZEN24 with the smallest distance $2.6739\ang$ from atom C3, but BENZEN24 contains deuterium (D) instead of hydrogen (H).
Third, we have checked all other 4-atom chains between 3-hop neighbours among all CSD entries with no disorder and full geometry.
Among all aromatic rings of 6 carbon atoms with specified bonds as in amino acids Trp, Tyr, and Phe, only a few CSD entries have distances between diametrically opposite atoms smaller than the proposed minimum $d_3(C,C\vl\text{aromatic})=2.55\ang$.
All these entries include severe outliers of bond lengths and angles, see \cite[section~2]{deka2026geometry}. 
For consistency, Definition~\ref{dfn:overlap_clashes} kept the $0.4\ang$ threshold of serious clashes and will report the overlap computed as $\vl\text{aromatic}-d+0.4$ in this case.
Then any distance $d\in[2.7, 2.83]$ gives an overlap $\ov\in[0.12,0.25]$ and is not considered a serious clash.

\begin{table}[h!]
\centering
\small
\setlength{\tabcolsep}{4pt}
\renewcommand{\arraystretch}{1.1}
\caption{The 5th column has proposed lower bounds (in {\bf bold} font) for distances between opposite carbon atoms in the aromatic rings of phenylalanine (Phe), tyrosine (Tyr), and tryptophan (Trp).}
\label{tab:CSD_3-hop_C-C_aromatic}
\begin{tabular*}{\linewidth}{@{\extracolsep{\fill}}ll|lll|rr@{}}
\multicolumn{2}{c}{3-hop neighbours} & \multicolumn{3}{c}{distances in \AA} & \multicolumn{2}{c}{CSD counts} \\
\hline
atom pair & residue & minimum, CSD & reviewed, CSD &  bound & entries & fragments \\
\hline
  CD1-CE2 & Phe & 2.342, {\scriptsize DUTLAF10} & 2.566, {\scriptsize SUDQUH} & \textbf{2.55} & 593 & 1\,054 \\
  CD2-CE1 & Phe & 2.581, {\scriptsize FEGJAD} & \textemdash & \textbf{2.55} & 593 & 1\,054 \\
  CG-CZ & Phe & 2.255, {\scriptsize LENKPH11} & 2.643, {\scriptsize XURHOH} & \textbf{2.60} & 593 & 1\,054 \\
  \hline
  CD1-CE2 & Tyr & 2.649, {\scriptsize VISSAR} & 2.689, {\scriptsize GABBAM} & \textbf{2.65} & 143 & 190 \\
  CD2-CE1 & Tyr & 2.660, {\scriptsize LENKPH11} & \textemdash & \textbf{2.65} & 143 & 190 \\
  CG-CZ & Tyr & 2.235, {\scriptsize LENKPH11} & 2.727, {\scriptsize YUDJUG} & \textbf{2.70} & 143 & 190 \\
  \hline
  CD2-CH2 & Trp & 2.710, {\scriptsize GOGZOU} & \textemdash & \textbf{2.70} & 89 & 104 \\
  CE2-CZ3 & Trp & 2.677, {\scriptsize DAXLAQ} & \textemdash & \textbf{2.65} & 89 & 104 \\
  CE3-CZ2 & Trp & 2.707, {\scriptsize GASTRN10} & \textemdash & \textbf{2.70} & 89 & 104 \\
\hline
\end{tabular*}
\end{table}

\begin{table}[h!]
\centering
\caption{The 5th column contains our proposed lower bounds (in {\bf bold} font) for distances between the specific carbon atoms in 3-hop pairs from the oligopeptide subset of the CSD.
}
\label{tab:CSD_3-hop_C-C}
\small
\setlength{\tabcolsep}{3.5pt}
\renewcommand{\arraystretch}{1.1}
\begin{tabular*}{\linewidth}{@{\extracolsep{\fill}}ll|lll|rr@{}}
\multicolumn{2}{c}{3-hop neighbours} & \multicolumn{3}{c}{distances in \AA} & \multicolumn{2}{c}{CSD counts} \\
\hline
atom pair & residue & minimum, CSD & reviewed, CSD & bound & entries & fragments \\
\hline
  C-C$^{\prime}$ & Pro & 2.801, {\scriptsize BUYXOI} & \textemdash & \textbf{2.80} & 507 & 797 \\
  C-C$^{\prime}$ & not Pro & 2.640, {\scriptsize FUFCOZ} & 2.811, {\scriptsize YUDJUG} & \textbf{2.80} & 1\,814 & 3\,830 \\
  C-CB$^{\prime}$ & Pro & 3.399, {\scriptsize LENKIY} & \textemdash & \textbf{3.00} & 510 & 807 \\
  C-CB$^{\prime}$ & not Pro & 2.852, {\scriptsize YERJIO} & \textemdash & \textbf{2.85} & 1\,729 & 3\,979 \\
  C-CD & Pro & 3.018, {\scriptsize LIKNOI} & \textemdash & \textbf{3.00} & 687 & 1\,089 \\
  C-CG & Pro & 2.943, {\scriptsize RELDUL} & \textemdash & \textbf{2.90} & 695 & 1\,097 \\
  C-CG & not Pro & 2.597, {\scriptsize TOKPAN} & 2.742, {\scriptsize GAJFAY} & \textbf{2.70} & 1\,648 & 3\,794 \\
  C-CG$^{\prime}$ & Pro & 3.416, {\scriptsize DUZDEI} & \textemdash & \textbf{3.00} & 439 & 701 \\
  C-CG1 & not Pro & 2.742, {\scriptsize LIBRUL01} & \textemdash & \textbf{2.70} & 517 & 1\,019 \\
  C-CG2 & not Pro & 2.730, {\scriptsize UWAQUH} & \textemdash & \textbf{2.70} & 558 & 1\,081 \\
\hline
  CA-CA$^{\prime}$ & Pro & 2.862, {\scriptsize BZXGPL10} & \textemdash & \textbf{2.85} & 238 & 350 \\
  CA-CA$^{\prime}$ & not Pro & 2.772, {\scriptsize PAXNIL} & \textemdash & \textbf{2.75} & 1\,718 & 3\,611 \\
  CA-CD & not Pro & 2.936, {\scriptsize KIYPUD} & \textemdash & \textbf{2.90} & 80 & 109 \\
  CA-CD$^{\prime}$ & Pro & 2.841, {\scriptsize OKISEI} & \textemdash & \textbf{2.80} & 439 & 701 \\
  CA-CD1 & not Pro & 2.783, {\scriptsize IDATUC} & \textemdash & \textbf{2.75} & 1\,198 & 2\,833 \\
  CA-CD2 & not Pro & 2.757, {\scriptsize LENKPH11} & \textemdash & \textbf{2.75} & 1\,166 & 2\,667 \\
\hline  
  CB-CB$^{\prime}$ & Cys & 3.337, {\scriptsize VUHHAI} & \textemdash & \textbf{3.00} & 21 & 25 \\
  CB-CE & Lys, Met & 2.946, {\scriptsize OWUCIW} & \textemdash & \textbf{2.90} & 81 & 126 \\
  CB-CE1 & His, Phe, Tyr & 3.067, {\scriptsize LENKPH11} & \textemdash & \textbf{3.00} & 748 & 1\,296 \\
  CB-CE2 & Phe, Trp, Tyr & 3.250, {\scriptsize LENKPH11} & \textemdash & \textbf{3.00} & 772 & 1\,348 \\
  CB-CE3 & Trp & 3.196, {\scriptsize DAXLAQ} & \textemdash & \textbf{3.00} & 89 & 104 \\
\hline
  CD1-CE3 & Trp & 3.528, {\scriptsize GASTRN10} & \textemdash & \textbf{3.10} & 89 & 104 \\
  CD1-CG2 & Ile & 2.522, {\scriptsize UWAQUH} & 2.801, {\scriptsize NUPREZ} & \textbf{2.80} & 140 & 218 \\
  CD1-CZ2 & Trp & 3.330, {\scriptsize GASTRN10} & \textemdash & \textbf{3.00} & 89 & 104 \\
\hline
  CG-CZ & Arg & 3.245, {\scriptsize RIZZAC} & \textemdash & \textbf{3.00} & 10 & 11 \\
  CG-CZ2 & Trp & 3.458, {\scriptsize GASTRN10} & \textemdash & \textbf{3.00} & 89 & 104 \\
  CG-CZ3 & Trp & 3.719, {\scriptsize GASTRN10} & \textemdash & \textbf{3.30} & 89 & 104 \\
\hline
\end{tabular*}
\end{table}

\begin{table}[!htbp]
\centering
\caption{The 5th column contains our proposed lower bounds (in the {\bf bold} font) for distances between the specific atoms C and N in 3-hop pairs from the oligopeptide subset of the CSD.}
\label{tab:CSD_3-hop_C-N}
\small
\setlength{\tabcolsep}{2.5pt}
\renewcommand{\arraystretch}{1.1}
\begin{tabular*}{\linewidth}{@{\extracolsep{\fill}}lp{0.17\linewidth}|lll|rr@{}}
\multicolumn{2}{c}{3-hop neighbours} & \multicolumn{3}{c}{distances in \AA} & \multicolumn{2}{c}{CSD counts} \\
\hline
atom pair & residue & minimum, CSD & reviewed, CSD & bound & entries & fragments \\
\hline
  CA-ND1 & His & 2.987, {\scriptsize BESDUC01} & \textemdash & \textbf{2.85} & 47 & 52 \\
  CA-ND2 & Asn & 2.893, {\scriptsize NIWHEH} & \textemdash & \textbf{2.85} & 26 & 38 \\
\hline
  CB-N$^{\prime}$ & no restriction
  & 2.756, {\scriptsize LENKPH11} & \textemdash & \textbf{2.75} & 1\,969 & 5\,457 \\
  CB-NE & Arg & 3.085, {\scriptsize RIZZAC} & \textemdash & \textbf{2.85} & 10 & 11 \\
  CB-NE1 & Trp & 3.595, {\scriptsize GAJFAY} & \textemdash & \textbf{3.20} & 89 & 104 \\
  CB-NE2 & Gln, His & 2.907, {\scriptsize MOCXUY} & \textemdash & \textbf{2.85} & 65 & 76 \\
\hline
  CD-NH1 & Arg & 2.820, {\scriptsize SEGYOS} & \textemdash & \textbf{2.80} & 10 & 11 \\
  CD-NH2 & Arg & 2.777, {\scriptsize DIYZIU} & \textemdash & \textbf{2.75} & 10 & 11 \\
  CE3-NE1 & Trp & 3.484, {\scriptsize VINFON} & \textemdash & \textbf{3.05} & 89 & 104 \\
\hline
  CG-N & no restriction
  & 2.607, {\scriptsize LENKPH11} 
  & 2.733, {\scriptsize OKECUC}
  & \textbf{2.70} & 1\,363 & 3\,142 \\
  CG-NZ & Lys & 2.815, {\scriptsize GERXEI} & \textemdash & \textbf{2.80} & 21 & 28 \\
  CG1-N & Ile, Val & 2.638, {\scriptsize FUFCOZ} & 2.810, {\scriptsize TOKPAN} & \textbf{2.75} & 464 & 919 \\
  CG2-N & Ile, Thr, Val & 2.510, {\scriptsize URATUG} & 2.794, {\scriptsize LERJIF} & \textbf{2.75} & 504 & 979 \\
  CH2-NE1 & Trp & 3.586, {\scriptsize GASTRN10} & \textemdash & \textbf{3.15} & 89 & 104 \\
\hline
\end{tabular*}
\end{table}

\begin{table}[!htbp]
\centering
\caption{
The 5th column contains our proposed lower bounds (in {\bf bold} font) for distances between the specific atoms C and O in 3-hop pairs from the oligopeptide subset of the CSD.}
\label{tab:CSD_3-hop_C-O}
\small
\setlength{\tabcolsep}{4pt}
\renewcommand{\arraystretch}{1.1}
\begin{tabular*}{\linewidth}{@{\extracolsep{\fill}}ll|lll|rr@{}}
\multicolumn{2}{c}{3-hop neighbours} & \multicolumn{3}{c}{distances in \AA} & \multicolumn{2}{c}{CSD counts} \\
\hline
atom pair & residue & minimum, CSD & reviewed, CSD & bound & entries & fragments \\
\hline
  C-OG & Ser & 2.742, {\scriptsize RIWZOP} & \textemdash & \textbf{2.70} & 73 & 91 \\
  C-OG1 & Thr & 2.700, {\scriptsize RIWZUV} & \textemdash & \textbf{2.70} & 52 & 62 \\
\hline
  CA-OD1 & not Pro & 2.662, {\scriptsize ASIMOG} & \textemdash & \textbf{2.65} & 93 & 137 \\
  CA-OD2 & Asp & 2.783, {\scriptsize PAXNOR} & \textemdash & \textbf{2.75} & 67 & 99 \\
\hline
  CB-O & Pro & 2.709, {\scriptsize REYWOI} & \textemdash & \textbf{2.70} & 695 & 1\,097 \\
  CB-O & not Pro & 2.448, {\scriptsize TAFZIM} & 2.607, {\scriptsize QUTZAK} & \textbf{2.60} & 2\,535 & 7\,135 \\
  CB-OE1 & Gln, Glu & 2.748, {\scriptsize OPOHUA} & \textemdash & \textbf{2.70} & 52 & 70 \\
  CB-OE2 & not Pro & 2.678, {\scriptsize QILCEX} & \textemdash & \textbf{2.65} & 36 & 46 \\
\hline
  CD1-OH & Tyr & 3.131, {\scriptsize LENKPH11} & \textemdash & \textbf{2.80} & 143 & 190 \\
  CD2-OH & Tyr & 2.986, {\scriptsize LENKPH11} & \textemdash & \textbf{2.80} & 143 & 190 \\
\hline
  CA$^{\prime}$-O & Pro & 2.593, {\scriptsize LIBRUL01} & 2.619, {\scriptsize FACPAF} & \textbf{2.60} & 510 & 807 \\
 CA$^{\prime}$-O & not Pro & 2.543, {\scriptsize LENKPH11} & 2.617, {\scriptsize ICYSPA} & \textbf{2.60} & 2\,308 & 5\,312 \\
 CD$^{\prime}$-O & Pro & 2.638, {\scriptsize IBAGEB} & \textemdash & \textbf{2.60} & 439 & 701 \\
\hline
\end{tabular*}
\end{table}

\begin{table}[!htbp]
\centering
\caption{
The fifth column gives the proposed lower bounds (in {\bf bold} font) for three-hop N-N$^{\prime}$, N-O, C-S and N-S contacts in the oligopeptide subset of the CSD.}
\label{tab:CSD_3-hop_N-others}
\small
\setlength{\tabcolsep}{2pt}
\renewcommand{\arraystretch}{1.1}
\begin{tabular*}{\linewidth}{@{\extracolsep{\fill}}lp{0.19\linewidth}|lll|rr@{}}
\multicolumn{2}{c}{3-hop neighbours} & \multicolumn{3}{c}{distances in \AA} & \multicolumn{2}{c}{CSD counts} \\
\hline
pair & residue & minimum, CSD & reviewed, CSD & bound & entries & fragments \\
\hline
  N-N$^{\prime}$ & N$^{\prime}$ in proline & 2.684, {\scriptsize SECVIH01} & \textemdash & \textbf{2.65} & 429 & 692 \\
  N-N$^{\prime}$ & N$^{\prime}$ in non-proline & 2.592, {\scriptsize MEWHAA} & 2.612, {\scriptsize GOGZOU} & \textbf{2.60} & 1\,606 & 3\,762 \\
  \hline
  N-O & proline & 2.607, {\scriptsize PRSARH} & \textemdash & \textbf{2.60} & 687 & 1\,089 \\
  N-O & non-proline & 2.355, {\scriptsize LENKPH11} & 2.521, {\scriptsize ZAQZAX} & \textbf{2.50} & 2\,636 & 7\,701 \\
  N-OG & Ser & 2.689, {\scriptsize BUFFIR10} & \textemdash & \textbf{2.65} & 67 & 84 \\
  N-OG1 & Thr & 2.718, {\scriptsize CETKAQ} & \textemdash & \textbf{2.65} & 50 & 60 \\
\hline
  C-SG & Cys & 3.152, {\scriptsize XUQTUC} & \textemdash & \textbf{3.10} & 12 & 12 \\
  CA-SD & Met & 3.211, {\scriptsize CATZUS10} & \textemdash & \textbf{3.10} & 60 & 98 \\
  CA-SG$^{\prime}$ & Cys & 3.236, {\scriptsize BCYSTM} & \textemdash & \textbf{3.10} & 21 & 45 \\
\hline  N-SG & Cys & 3.161, {\scriptsize GLUTAS05} & \textemdash & \textbf{2.95} & 12 & 12 \\
\hline
\end{tabular*}
\end{table}

\section{More reality checks and details of the CSM}
\label{sec:CSM_details}

This appendix contains extra details confirming the conclusions in section~\ref{sec:CSM}.
\medskip

\begin{figure}[h!]
\includegraphics[height=45mm]{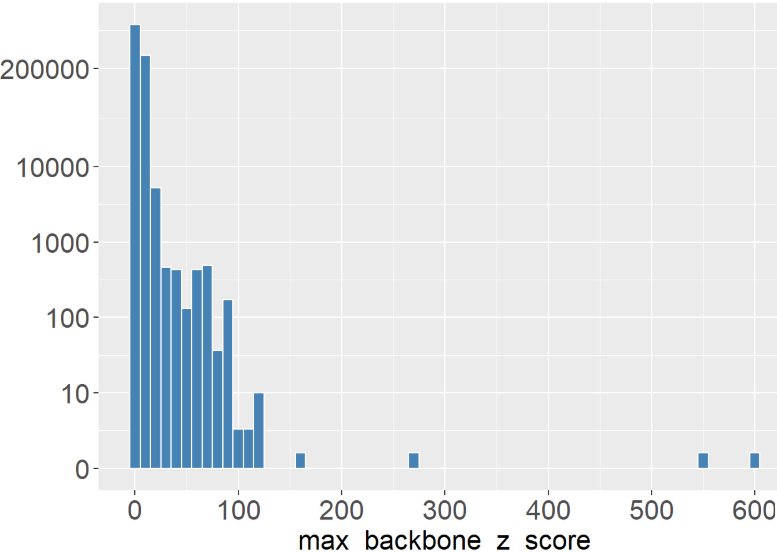}
\includegraphics[height=45mm]{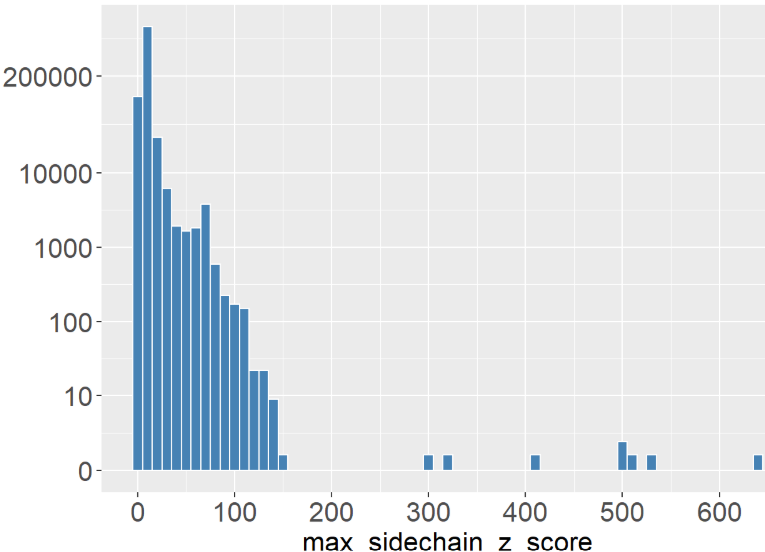}
\caption{
Log-scale histograms of CSM entries with z-scores going over 600, see the truncated versions in Fig.~\ref{fig:CSM_z-scores_lt100}.
\textbf{Left}: backbones.
\textbf{Right}: side chains.}
\label{fig:CSM_z-scores}
\end{figure}

\noindent
Fig.~~\ref{fig:CSM_z-scores} shows the full histograms counting CSM entries by z-scores of backbones and side chains.
\medskip

\begin{figure}[h!]
\includegraphics[width=\textwidth]{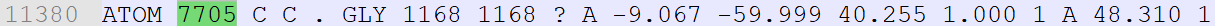}
\includegraphics[width=\textwidth]{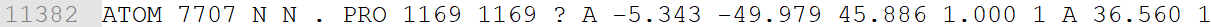}
\smallskip

\includegraphics[width=\textwidth]{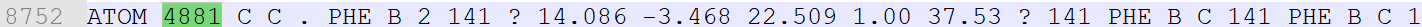}
\includegraphics[width=\textwidth]{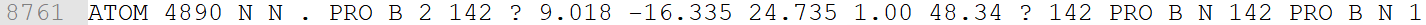}
\smallskip

\includegraphics[width=\textwidth]{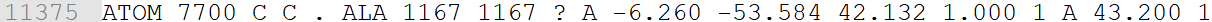}
\includegraphics[width=\textwidth]{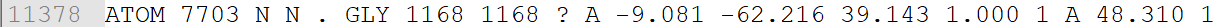}
\smallskip

\includegraphics[width=\textwidth]{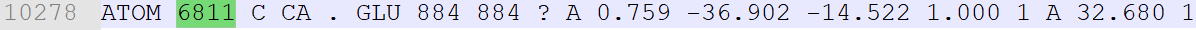}
\includegraphics[width=\textwidth]{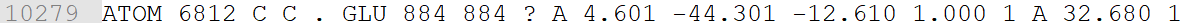}\smallskip

\includegraphics[width=\textwidth]{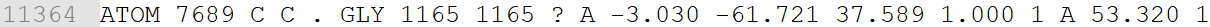}
\includegraphics[width=\textwidth]{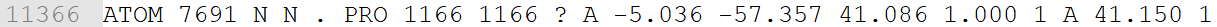}
\smallskip

\includegraphics[width=\textwidth]{images/CSM_backbone_length_max_z/ma-ornl-sphdiv-13831_C_6812.png}
\includegraphics[width=\textwidth]{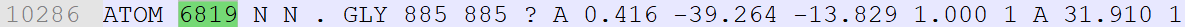}\smallskip
\smallskip

\includegraphics[width=\textwidth]{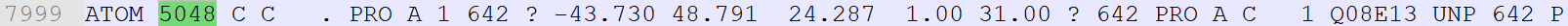}
\includegraphics[width=\textwidth]{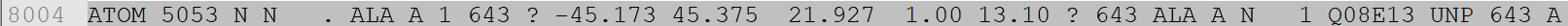}\smallskip

\includegraphics[width=\textwidth]{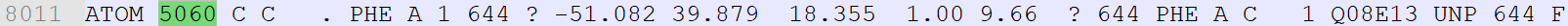}
\includegraphics[width=\textwidth]{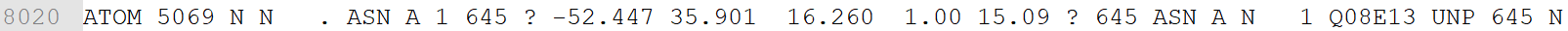}
\caption{These pairs of mmCIF screenshots of CSM entries show too-distant atoms that should be covalently bonded in a backbone, ordered as in Table~\ref{tab:CSM_backbone_length_max_z}.
\textbf{1st, 3rd, 5th, 7th}: ma-coffe-slac-c104506\_g5\_i1.
\textbf{2nd}: ma-bak-cepc-0528.
\textbf{4th, 6th}: ma-ornl-sphdiv-13831.
\textbf{8th, 9th}: AF-Q08E13-F1.
}
\label{fig:CSM_backbone_length_max_z_CIFs}
\end{figure}

\noindent
Fig.~\ref{fig:CSM_backbone_length_max_z_CIFs} shows mmCIFs with too-distant covalently bonded atoms in backbones.
\medskip

\begin{figure}[h!]
\includegraphics[height=48mm]{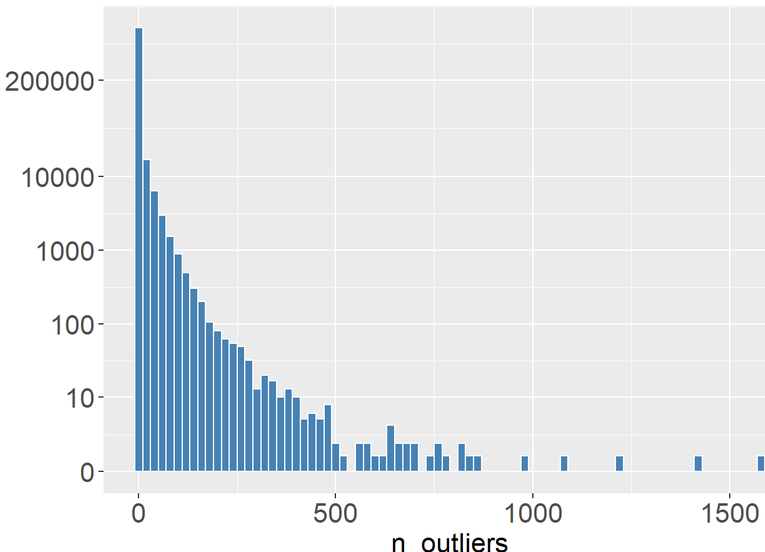}
\includegraphics[height=48mm]{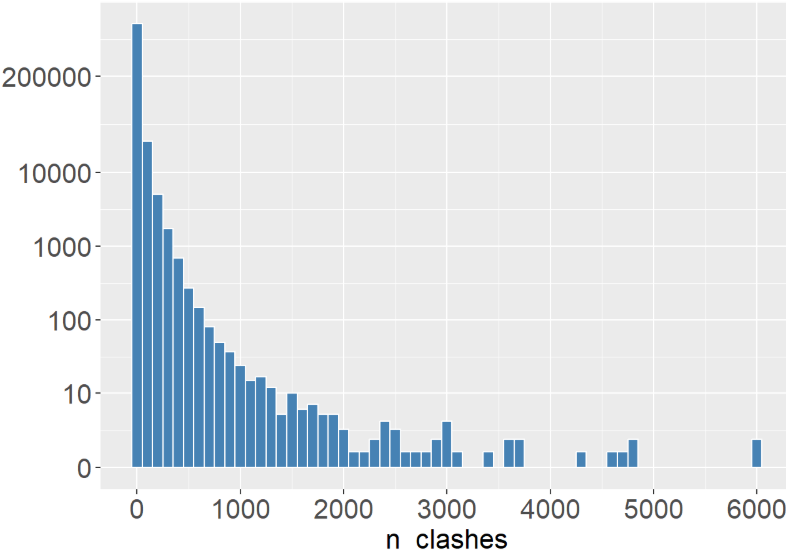}
\caption{
Log-scale histograms of entries in the CSM, see the truncated versions in Fig.~\ref{fig:CSM_outliers_clashes50}.
\textbf{Left}: numbers of outliers by z-score go over 1,500.
\textbf{Right}: numbers of serious clashes with overlaps $\ov\geq 0.4\ang$ go over 6,000.
}
\label{fig:CSM_outliers_clashes}
\end{figure}

\noindent
Fig.~\ref{fig:CSM_outliers_clashes} counts CSM with serious clashes whose numbers goes over 6,000.
\medskip

\begin{figure}[h!]
\includegraphics[height=46mm]{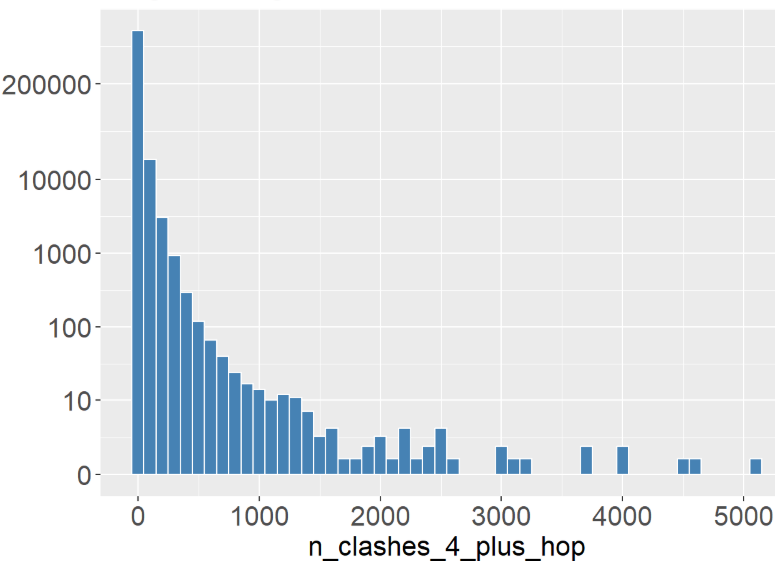}
\includegraphics[height=46mm]{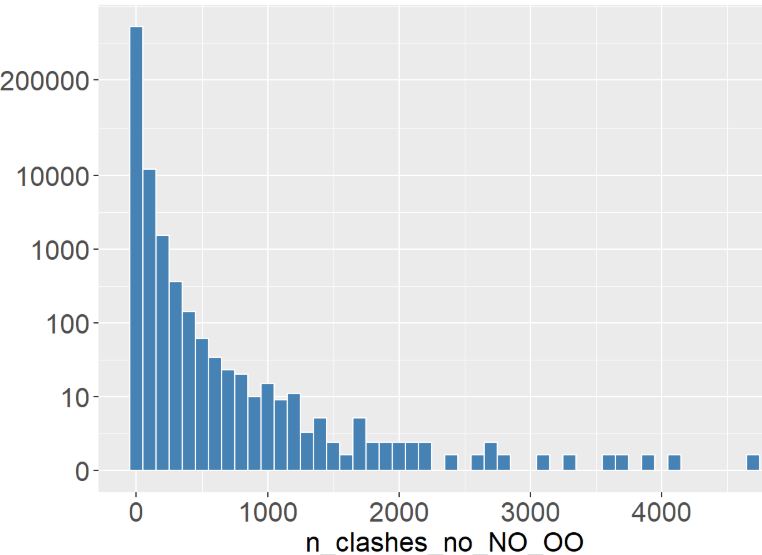}
\caption{
Log-scale histograms of entries in the CSM, with serious clashes by type of overlaps.
\textbf{Left}: clashes with maximum 4+hop overlaps $\ov_{4+}[G]\geq 0.4\ang$.
\textbf{Right}: clashes with maximum 4+noHB overlaps $\ti\ov[G]\geq 0.4\ang$, excluding N-O and O-O contacts, which often appear in hydrogen bonds.}
\label{fig:CSM_num_clashes_4+hop}
\end{figure}

\noindent
Fig.~\ref{fig:CSM_num_clashes_4+hop} shows
log-scale histograms counting CSM entries with serious clashes by type of overlaps $\ov_{4+}$ and $\ti\ov$.
\medskip

\begin{figure}[h!]
\includegraphics[height=45mm]{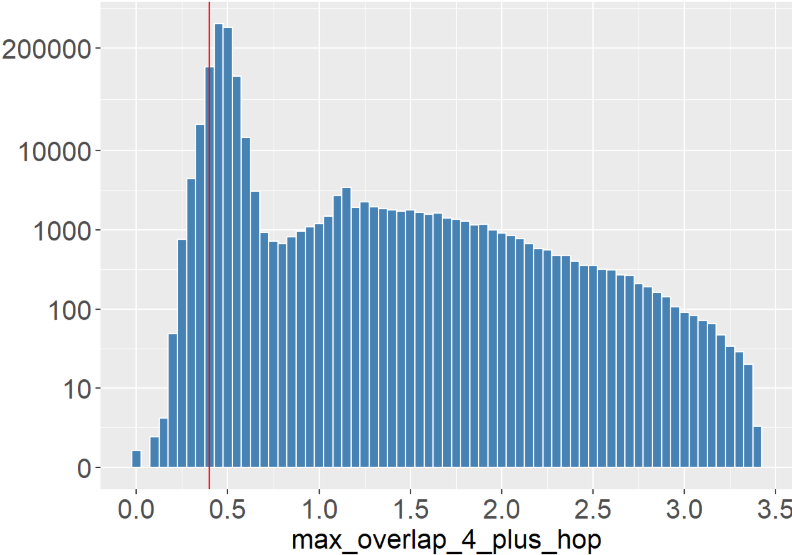}
\includegraphics[height=45mm]{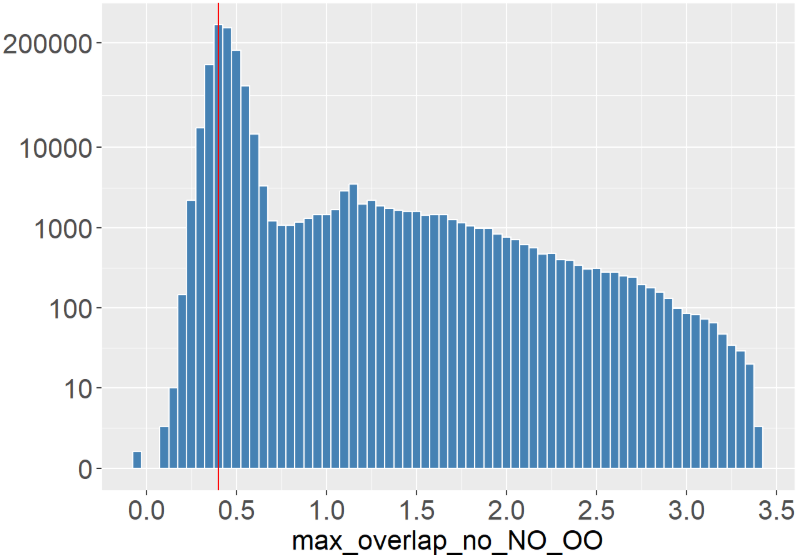}
\caption{
Log-scale histograms of entries in the CSM, with a red line at the $0.4\ang$ threshold.
\textbf{Left}: maximum 4+hop overlaps $\ov_{4+}[G]$.
\textbf{Right}: maximum 4+noHB overlaps $\ti\ov[G]$, excluding N-O and O-O contacts, which often appear in hydrogen bonds.
See Fig.~\ref{fig:CSM_max_overlaps_distances} for a similar histogram of serious clashes with maximum overlaps $\ov[G]\geq 0.4\ang$.}
\label{fig:CSM_4+hop_overlaps}
\end{figure}

\noindent
Fig.~\ref{fig:CSM_4+hop_overlaps} shows
log-scale histograms of CSM entries by type of their overlaps $\ov_{4+}$ and $\ti\ov$.
\medskip

\begin{figure}[h!]
\includegraphics[width=\textwidth]{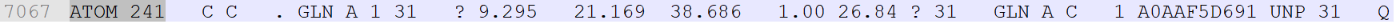}
\includegraphics[width=\textwidth]{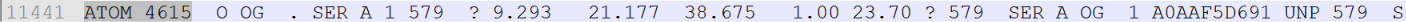}\smallskip

\includegraphics[width=\textwidth]{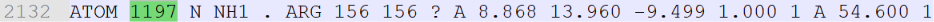}
\includegraphics[width=\textwidth]{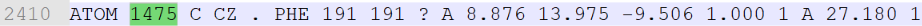}
\smallskip

\includegraphics[width=\textwidth]{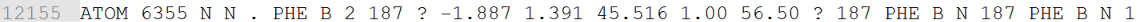}
\includegraphics[width=\textwidth]{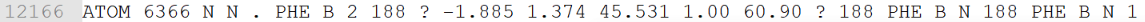}

\caption{These pairs of screenshots from mmCIFs of CSM entries show too-close atoms, summarised in Table~\ref{tab:CSM_smallest_distances}.
\textbf{1st}: AF-A0AAF5D691-F1.
\textbf{2nd}: ma-coffe-slac-c4349\_g1\_i1.
\textbf{3rd}: ma-bak-cepc-1019.
}
\label{fig:CSM_smallest_distances}
\end{figure}

\noindent
Fig.~\ref{fig:CSM_smallest_distances} shows mmCIFs with too-close non-interacting atoms.
\medskip

\section{More reality checks and details of AF2v6}
\label{sec:AF2v6_details}

This appendix contains extra details confirming the conclusions in section~\ref{sec:AF2v6}.
\medskip

\begin{figure}[h!]
\includegraphics[width=\textwidth]{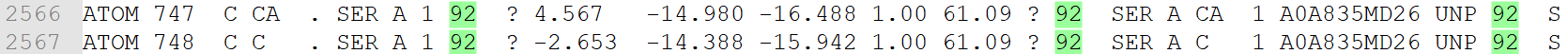}
\smallskip

\includegraphics[width=\textwidth]{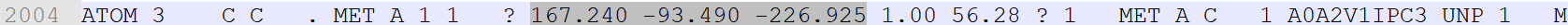}
\includegraphics[width=\textwidth]{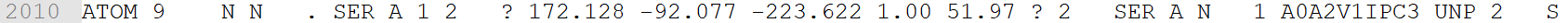}
\smallskip

\includegraphics[width=\textwidth]{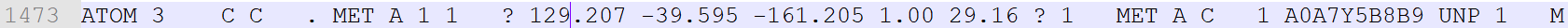}
\includegraphics[width=\textwidth]{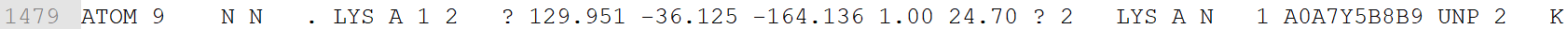}

\caption{Screenshots from mmCIFs in AF2v6 show very distant atoms, which were expected to have a peptide bond, see Table~\ref{tab:AF2v6_backbone_length_max_z} and  Fig.~\ref{fig:AF2v6_backbone_length_max_z}.
\textbf{1st}: AF-A0A835MD26-F1.
\textbf{2nd}: In the prediction AF-A0A2V1IPC3-F1, the carbonyl carbon atom C in residue 1 (Met) should be connected by a peptide bond to nitrogen N in residue 2 (Ser).
However, the screenshots from the mmCIF in the bottom images with $x,y,z$ coordinates imply that C and N  have a distance of $6.066\ang$ (instead of the expected mean $\mu\approx 1.336\ang$ with $\si\approx 0.023\ang$) and hence the z-score $z\approx 206$.
\textbf{3rd}: AF-A0A7Y5B8B9-F1.
}
\label{fig:AF2v6_backbone_length_max_z_CIFs}
\end{figure}

\noindent
Fig.~\ref{fig:AF2v6_backbone_length_max_z_CIFs} shows mmCIFs with too-distant covalently bonded atoms in backbones.
\medskip

\begin{figure}[h!]
\includegraphics[height=36mm]{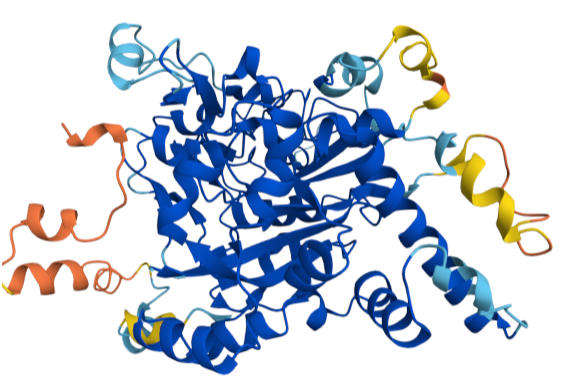}
\includegraphics[height=36mm]{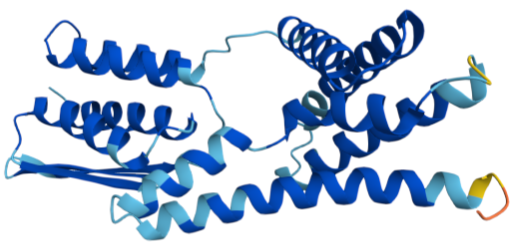}
\caption{
AF2v6 entries from Table~\ref{tab:AF2v6_side-chain_length_max_z} with the largest z-score of bond length outliers in side chains.
Screenshots of mmCIFs in Fig.~\ref{fig:AF2v6_side-chain_length_max_z_CIFs} confirm too-distant atoms that should be covalently bonded.
\textbf{Left}: AF-A0A839H113-F1.
\textbf{Right}: AF-E7GPS9-F1.
} 
\label{fig:AF2v6_side-chain_length_max_z}
\end{figure}

\noindent
Fig.~\ref{fig:AF2v6_side-chain_length_max_z} shows proteins with too-distant covalently bonded atoms in side chains.
\medskip

\begin{figure}[h!]
\includegraphics[width=\textwidth]{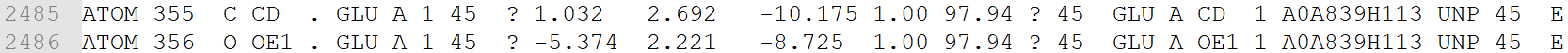}
\smallskip

\includegraphics[width=\textwidth]{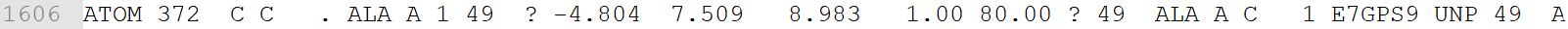}
\includegraphics[width=\textwidth]{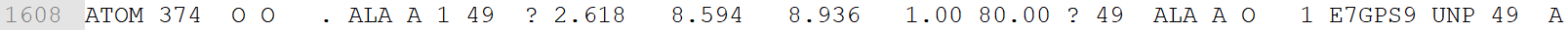}

\caption{Screenshots from mmCIFs in AF2v6 show pairs of very distant atoms, which were expected to have a peptide bond, see Table~\ref{tab:AF2v6_side-chain_length_max_z} and  Fig.~\ref{fig:AF2v6_side-chain_length_max_z}.
\textbf{1st}: AF-A0A839H113-F1.
\textbf{2nd}: AF-E7GPS9-F1.
}
\label{fig:AF2v6_side-chain_length_max_z_CIFs}
\end{figure}

\noindent
Fig.~\ref{fig:AF2v6_side-chain_length_max_z_CIFs} shows mmCIFs with too-distant covalently bonded atoms in side chains.
\medskip

\noindent
Fig.~\ref{fig:AF2v6_largest_overlaps_CIFs} shows mmCIFs with too-close atoms with overlaps $\ov\in(3.3\ang,3.33\ang)$.
\medskip

\noindent
Fig.~\ref{fig:AF2v6_smallest_distances_CIFs} shows mmCIFs with pairs of atoms at nearly identical positions.
\medskip

\noindent
Fig.~\ref{fig:A0A2G5PG06} shows a clash in the highly ``confident'' prediction AF-A0A2G5PG06-F1.
\medskip

\begin{table}[h!]
\setlength{\tabcolsep}{4pt}
\begin{tabular}{lll|ll|rrr}
max overlap & distance & AF2v6 id & atom 1 & atom 2 & max z & \#clashes & pLDDT \\
\hline
3.348 $\ang$ & 0.052 $\ang$ & AF-A0A8C0RSU2-F1 & C, 2975 & CA, 3003 & 177.4 & 3660 & 69.3 \\
3.336 $\ang$ & 0.064 $\ang$ & AF-A0A8U0LVL0-F1 & CB, 249 & CZ, 399 & 26.5 & 321 & 36.6 \\
3.329 $\ang$ & 0.070 $\ang$ & AF-A0A8S4DM67-F1 & CB, 4327 & CA, 4357 & 26.1 & 1808 & 45.3 \\
3.328 $\ang$ & 0.072 $\ang$ & AF-A0A1G4I540-F1 & CB, 1246 & CD, 1487 & 17.8 & 905 & 73.7 \\
3.328 $\ang$ & 0.072 $\ang$ & AF-A0A7L1PW44-F1 & CG, 1685 & CD, 4218 & 18.8 & 834 & 39.8 \\
3.324 $\ang$ & 0.076 $\ang$ & AF-A0A8S1RC22-F1 & C, 1970 & CE, 2872 & 21.0 & 2205 & 60.6 \\
3.314 $\ang$ & 0.086 $\ang$ & AF-A0AAI9VH58-F1 & CA, 3805 & C, 4319 & 19.4 & 1377 & 48.7 \\
3.304 $\ang$ & 0.096 $\ang$ & AF-A0A1D6GJQ9-F1 & CZ, 512 & CG, 953 & 22.2 & 983 & 75.0 \\
\end{tabular} 
\caption{AF2v6 entries with serious clashes of overlaps $\ov\in(3.3\ang,3.35)$, see Fig.~\ref{fig:AF2v6_largest_overlaps+}.
Any atom is identified by its number in a line ``ATOM [number]'' in mmCIF.
The column ``max z'' shows $\max\{\MBZ[G],\MSZ[G]\}$.
The column pLDDT has mean values.
}
\label{tab:AF2v6_largest_overlaps+}
\end{table}

\begin{figure}[h!]
\includegraphics[height=38mm]{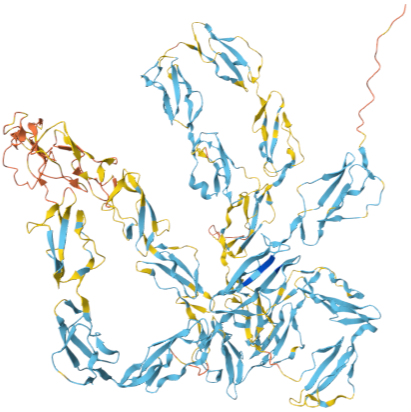}
\includegraphics[height=38mm]{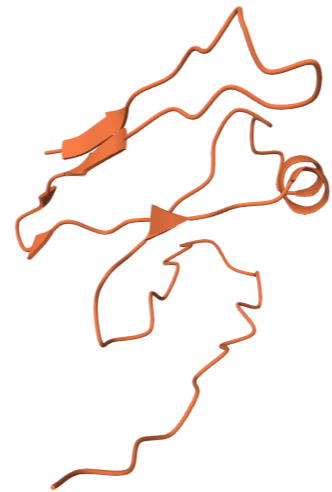}
\includegraphics[height=38mm]{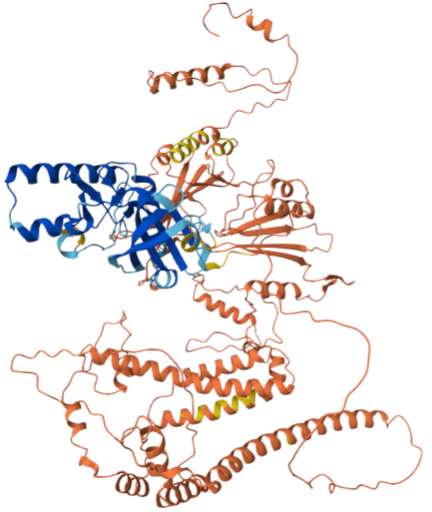}
\includegraphics[height=38mm]{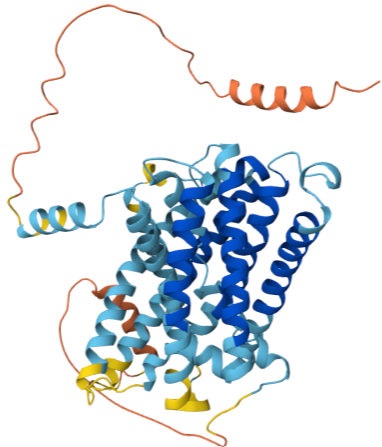}
\smallskip

\includegraphics[height=36mm]{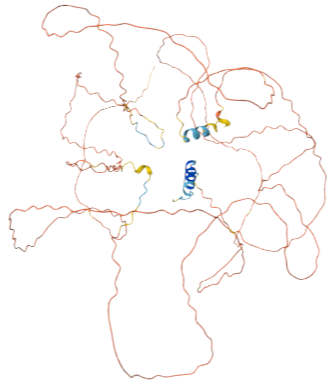}
\includegraphics[height=36mm]{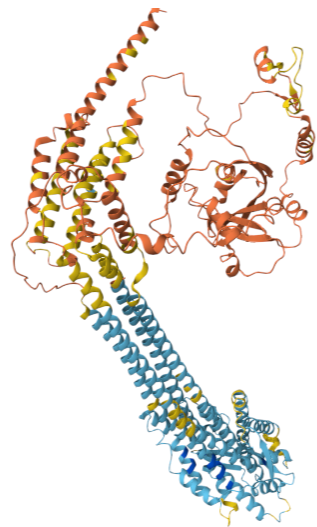}
\includegraphics[height=36mm]{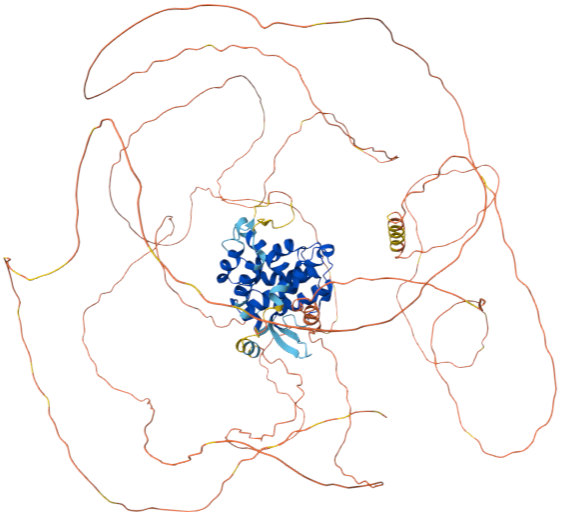}
\includegraphics[height=36mm]{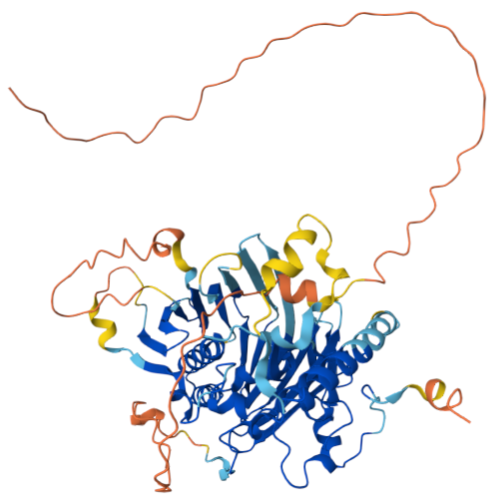}
\caption{AF2v6 predictions with the largest overlaps in Table~\ref{tab:AF2v6_largest_overlaps+}.
Fig.~\ref{fig:AF2v6_largest_overlaps_CIFs} confirms clashes by screenshots of mmCIFs.
\textbf{Top}.
\textbf{1st}: AF-A0A8C0RSU2-F1.
\textbf{2nd}: AF-A0A8U0LVL0-F1.
\textbf{3rd}: AF-A0A8S4DM67-F1.
\textbf{4th}: AF-A0A1G4I540-F1
\textbf{Bottom}.
\textbf{1st}: AF-A0A7L1PW44-F1.
\textbf{2nd}: AF-A0A8S1RC22-F1.
\textbf{3rd}: AF-A0AAI9VH58-F1.
\textbf{4th}: AF-A0A1D6GJQ9-F1.
}
\label{fig:AF2v6_largest_overlaps+}
\end{figure}

\begin{figure}[h!]
\includegraphics[width=\textwidth]{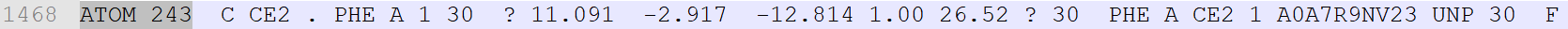}
\includegraphics[width=\textwidth]{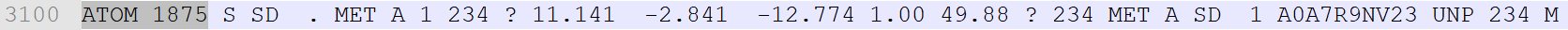}
\smallskip

\includegraphics[width=\textwidth]{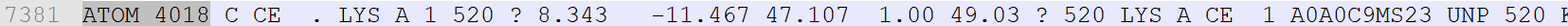}
\includegraphics[width=\textwidth]{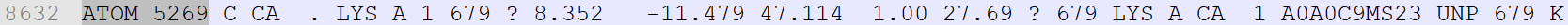}
\smallskip

\includegraphics[width=\textwidth]{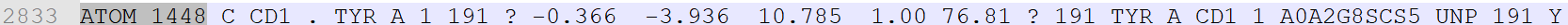}
\includegraphics[width=\textwidth]{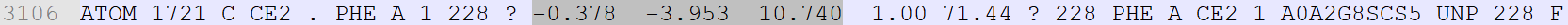}
\smallskip

\includegraphics[width=\textwidth]{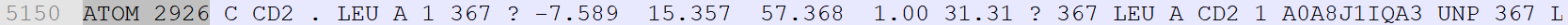}
\includegraphics[width=\textwidth]{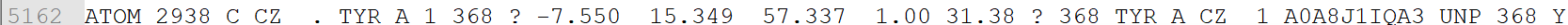}
\smallskip

\includegraphics[width=\textwidth]{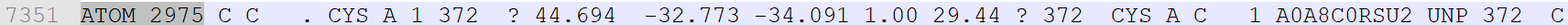}
\includegraphics[width=\textwidth]{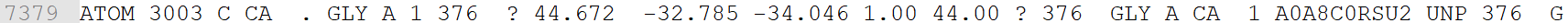}
\smallskip

\includegraphics[width=\textwidth]{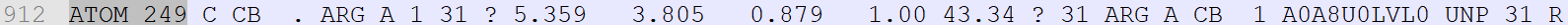}
\includegraphics[width=\textwidth]{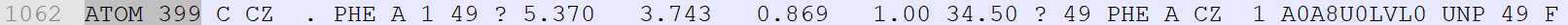}
\smallskip

\includegraphics[width=\textwidth]{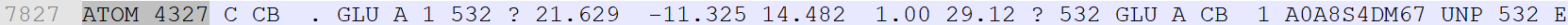}
\includegraphics[width=\textwidth]{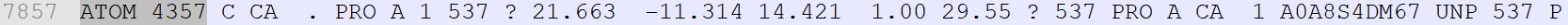}
\smallskip

\includegraphics[width=\textwidth]{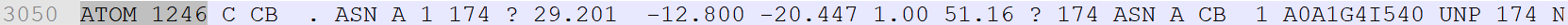}
\includegraphics[width=\textwidth]{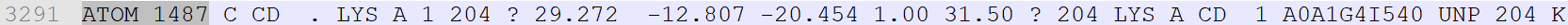}
\smallskip

\includegraphics[width=\textwidth]{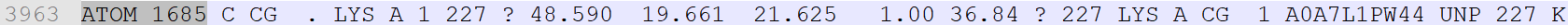}
\includegraphics[width=\textwidth]{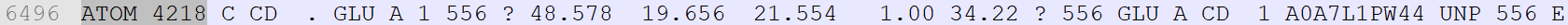}
\smallskip

\includegraphics[width=\textwidth]{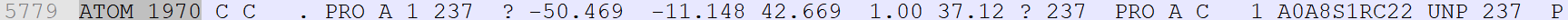}
\includegraphics[width=\textwidth]{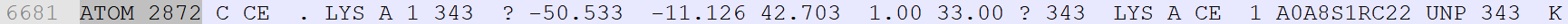}
\smallskip

\includegraphics[width=\textwidth]{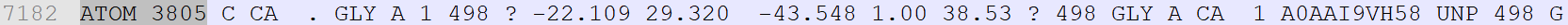}
\includegraphics[width=\textwidth]{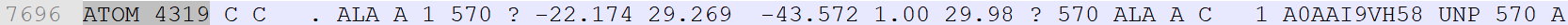}
\smallskip

\includegraphics[width=\textwidth]{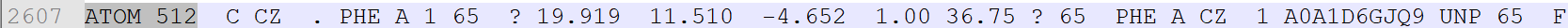}
\includegraphics[width=\textwidth]{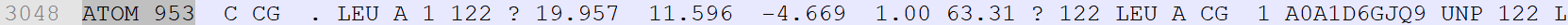}
\caption{
Screenshots from mmCIFs in AF2v6 show pairs of too-close atoms, see Tables~\ref{tab:AF2v6_largest_overlaps},\ref{tab:AF2v6_largest_overlaps+}, and  Figures~\ref{fig:AF2v6_largest_overlaps}, \ref{fig:AF2v6_largest_overlaps+}.
\textbf{1st}: AF-A0A7R9NV23-F1.
\textbf{2nd}: AF-A0A0C9MS23-F1.
\textbf{3rd}: AF-A0A2G8SCS5-F1.
\textbf{4th}: AF-A0A8J1IQA3-F1.
\textbf{5th}: AF-A0A8C0RSU2-F1.
\textbf{6th}: AF-A0A8U0LVL0-F1.
\textbf{7th}: AF-A0A8S4DM67-F1.
\textbf{8th}: AF-A0A1G4I540-F1
\textbf{9th}: AF-A0A7L1PW44-F1.
\textbf{10th}: AF-A0A8S1RC22-F1.
\textbf{11th}: AF-A0AAI9VH58-F1.
\textbf{12th}: AF-A0A1D6GJQ9-F1.
}
\label{fig:AF2v6_largest_overlaps_CIFs}
\end{figure}

\begin{figure}[h!]
\includegraphics[width=\textwidth]{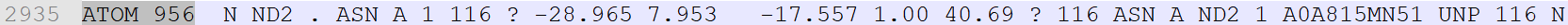}
\includegraphics[width=\textwidth]{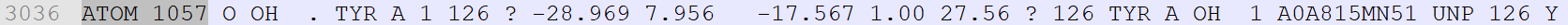}
\smallskip

\includegraphics[width=\textwidth]{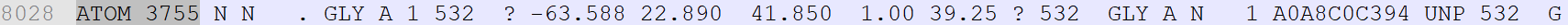}
\includegraphics[width=\textwidth]{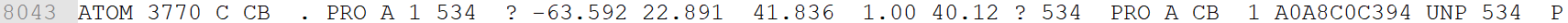}
\smallskip

\includegraphics[width=\textwidth]{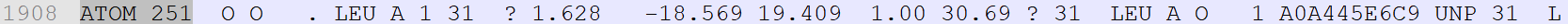}
\includegraphics[width=\textwidth]{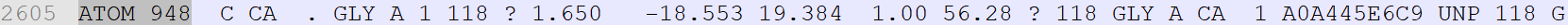}
\caption{
Screenshots from mmCIFs in AF2v6 show pairs of atoms at nearly identical positions, see Table~\ref{tab:AF2v6_smallest_distances}, Fig.~\ref{fig:AF2v6_smallest_distances}.
\textbf{1st}: AF-A0A815MN51-F1.
\textbf{2nd}: AF-A0A8C0C394-F1.
\textbf{3rd}: AF-A0A445E6C9-F1.
}
\label{fig:AF2v6_smallest_distances_CIFs}
\end{figure}

\begin{figure}[h!]
\includegraphics[height=38mm]{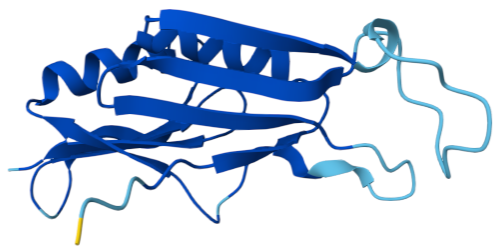}
\includegraphics[height=38mm]{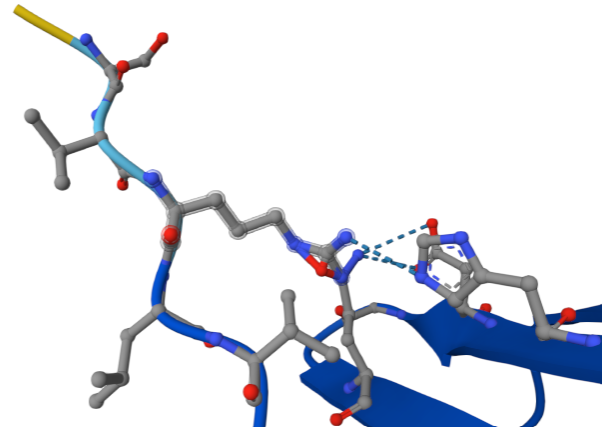}
\caption{Prediction AF-A0A2G5PG06-F1 (left) is highly confident but has a serious clash of two nitrogen atoms (NH2 in residue 4 and NE2 in residue 63) with an overlap $\ov\approx 1.56\ang$ (right). }
\label{fig:A0A2G5PG06}
\end{figure}

\section{(Un)fortunate events that have led to this work}
\label{sec:history}

The last author, Vitaliy Kurlin, is grateful to Andrew W Senior, the first author of the first AlphaFold \cite{senior2020improved}, for mentoring him in 2021-2023 during his Royal Academy of Engineering Industry Fellowship ``Data science for next generation engineering of solid crystalline materials'' at the Cambridge Crystallographic Data Center, UK.
\medskip

On 29th November 2023, Andrew emailed Vitaliy about the  Nature paper \cite{merchant2023scaling}, which reported the GNoME (Graph Networks for Materials Exploration) dataset.
Vitaliy asked his PhD student Daniel Widdowson to check the GNoME data by using the invariants from \cite{widdowson2022resolving}.
On 1st December, Daniel replied about ``3,704 (exact, within floating point) duplicates''.
On 3rd December, Andrew introduced Vitaliy by email to Ekin  Doğus Cubuk, the corresponding author of \cite{merchant2023scaling}.
Vitaliy referred to the invariants \cite{widdowson2022resolving} and invited Ekin Doğus Cubuk to talk at the MIF++ online seminar \cite{MIF++}.
Ekin Doğus Cubuk replied on 4th December: ``The work on crystal representations looks very interesting, I'll share the link with my team as I'm sure they'd find it useful too.''
\medskip

On the same day, Vitaliy referred to the abstract of \cite{merchant2023scaling} ``Of the stable structures, 736
have already been independently experimentally realized" and asked for 736 IDs in the ICSD (Inorganic Crystal Structure Database), repeated with Christmas wishes on 25th December.
There were no replies to these and further emails.
In December 2025, emails to cubuk@google.com were returned because ``the address couldn't be found''.
\medskip

Since the Periodic Labs, co-founded by Ekin Doğus Cubuk, ignored our submitted enquires several times, we have exhausted all private ways to offer collaboration.
\medskip

In the meantime, scientists raised concerns \cite{peplow2023robot} about ``the discovery of 2.2 million new crystals – equivalent to nearly 800 years’ worth of knowledge'',  quoted
from \cite{merchant2023millions}.
Following the chemists' reviews \cite{cheetham2024artificial,leeman2024challenges} and further investigation \cite{chawla2025duplicate} in December 2025, the experimental companion paper by Berkeley's A-lab \cite{szymanski2023autonomous} in the same issue of Nature was corrected in January 2026 by crossing out almost all the words ``novelty'' and ``discovery''.
The authors accepted in \cite{szymanski2026correction} that ``the original claims of material novelty were subject to misinterpretation - their intention was to indicate that the materials were new to the prediction platform, not necessarily new to science''.
\medskip

While Google didn’t respond to multiple requests for an interview on the previous story \cite{chawla2025duplicate}, a Google DeepMind spokesperson emailed back the following \cite{chawla2026google}: “We released the GNoME dataset openly to the research community so it could be studied, tested, and refined. We have always been transparent about the ongoing curation of this data, and all modifications have been openly documented on our public GitHub repository.” 
This response was crucial in motivating us to complete the current paper, because the claim that ``all modifications have been openly documented'' contradicts the real content of the GitHub repository \cite{gnome2023data}, as discussed in \cite[appendix B]{widdowson2026necessary}.
\medskip

The recent comments \cite{ghosh2026bust} say that ``DeepMind rejects the charge, saying it tested each compound for novelty. Dismissing a new structure for looking familiar misses the point, the company argues: swapping a single atom is how many of today's most useful materials arrived''.  
This denial reveals a basic confusion between ``artificial novelty'' and physical reality.  
In June 2024, \cite[Table~1]{anosova2024importance} counted thousands of exact symbol-by-symbol duplicates in the original GNoME dataset.
Furthermore, any replacement of atomic elements should change inter-atomic interactions and hence distances to atomic neighbours, under fixed ambient conditions, such as temperature and pressure.
\medskip

Hence, producing ``new'' CIFs without changing atomic geometry only creates new photograph-style representations, not really novel physical objects.
Even in the highly symmetric case of simple cubic crystals \ce{KBr} and \ce{RbCl}, where K and Br are replaced with heavier and lighter atoms of Rb and Cl, respectively, the smallest interatomic distance changes by $0.03 \ang$, detectable by modern instruments \cite[section~12.4]{anosova2025geometric}.
Many more thousands of near-duplicates at much lower thresholds were found within the GNoME and in comparisons with known datasets, including the ICSD  \cite{widdowson2026pointwise,anosova2026recognition,widdowson2027higher}.
\medskip  

Swapping a single atom is a well-known, not new heuristic used by chemists for many years.
However, they had experimentally tested the synthesisability and usefulness of these materials before announcing them as new.
In fact, DeepMind agreed this ``is how many of today's most useful materials arrived''.
If the authors of \cite{merchant2023scaling} indeed ``tested each compound for novelty'', they are invited to demonstrate this in a public debate without relying on chatbots, so  we invite them to the MIF++ seminar \cite{MIF++}.
\medskip

Whoever openly released data is expected to own this data without shifting responsibility for testing and refining unverified claims to the research community.

\end{document}